\documentclass[11pt,reqno]{amsart}

\usepackage[T1]{fontenc}
\usepackage{lmodern}
\usepackage[utf8]{inputenc}
\usepackage[english]{babel}
\usepackage{amsmath,amssymb,amsthm,mathtools}
\usepackage{microtype}
\microtypesetup{expansion=false}
\usepackage{xcolor}
\definecolor{revisionblue}{RGB}{0,65,160}
\newif\ifmarkchanges
\markchangesfalse % Set \markchangestrue here to mark changes in blue.

\usepackage[hidelinks]{hyperref}
\allowdisplaybreaks
\numberwithin{equation}{section}

\theoremstyle{plain}
\newtheorem{theorem}{Theorem}[section]
\newtheorem{lemma}[theorem]{Lemma}
\newtheorem{proposition}[theorem]{Proposition}
\newtheorem{corollary}[theorem]{Corollary}

\theoremstyle{definition}
\newtheorem{definition}[theorem]{Definition}

\theoremstyle{remark}
\newtheorem{remark}[theorem]{Remark}

\title[Threshold states for a two-boson lattice Hamiltonian]{Threshold States and Spectral Transitions for a Two-Boson Hamiltonian on the Square Lattice}

\author[S.~N.~Lakaev]{Saidakhmat N.~Lakaev}
\address[Saidakhmat Lakaev]{Samarkand State University, 140104 Samarkand, Uzbekistan; Samarkand Branch of the Institute of Mathematics, Academy of Sciences of Uzbekistan, Samarkand, Uzbekistan}
\email{slakaev@mail.ru}

\author[M.~O.~Akhmadova]{Mukhayyo O.~Akhmadova}
\address[Mukhayyo Akhmadova]{Samarkand State University, 140104 Samarkand, Uzbekistan; Samarkand Branch of the Institute of Mathematics, Academy of Sciences of Uzbekistan, Samarkand, Uzbekistan}
\email{mukhayyo.akhmadova@mail.ru}

\date{}
\begin{document}


\begin{abstract}
We study two identical spinless bosons on the square lattice \(\mathbb Z^2\)
with a pair potential supported on the graph-distance shells zero, one,
and two. In the even--even, coordinate-exchange-symmetric sector at zero
total quasi-momentum, the interaction has rank at most four. The leading
logarithmic coefficients \(Q^\pm\) of the Fredholm determinant define the
critical surfaces at the two band edges. The threshold solution space
with bounded Fourier coefficients is trivial off these surfaces and
one-dimensional at every nonzero critical coupling. At such a coupling,
when the corresponding finite threshold matrix is invertible, the edge is
a virtual level with a state given by a Dirac mass plus an \(L^2\) part
in momentum space. When this matrix is singular, the edge is a simple
eigenvalue. These exceptional couplings form two explicit hyperbolas in
parallel planes. Exactly four couplings give a threshold eigenvalue
at one edge and a virtual level at the other. For every nonzero
quasi-momentum on the symmetry diagonals, a virtual level or a threshold
eigenvalue at zero quasi-momentum yields at least one more eigenvalue
on its side of the band than at zero quasi-momentum. A scaling identity then identifies
the critical surfaces with the sets of couplings where the corresponding
off-band count at zero quasi-momentum fails to be locally constant.
In the larger class \(\bigcap_{s>1}H^{-s}\), by contrast, both edges
admit a threshold solution at every nonzero coupling, so this class
does not detect the critical surfaces.
\end{abstract}

\maketitle

\section{Introduction}
\label{sec:intro}

Discrete Schr\"odinger operators are a natural framework for few-particle
quantum systems in periodic media. They occur in solid-state models, quantum
optics, and ultracold gases in optical lattices. General aspects of the lattice
few-body problem were surveyed by Mattis \cite{Mattis:1986}, while rigorous
methods for multiparticle lattice Hamiltonians based on cluster spectra and
scattering channels were developed in
\cite{Mogilner:1989,Mogilner:1991,Minlos:1989}. The physical relevance of
bounded lattice bands is illustrated, in particular, by repulsively bound atom
pairs and related optical-lattice phenomena
\cite{Bloch:2005,Winkler:2006,Ospelkaus:2006,Lewenstein:2012}.

A basic difference from continuum Schr\"odinger operators is that lattice
dispersions are bounded. Hence a two-particle fiber has both a lower and an
upper band edge, and discrete eigenvalues may occur on either side of the
essential spectrum. Threshold effects and discrete-spectrum questions for
lattice Hamiltonians have been studied in
\cite{ALzM:2004,ALMM:2006,ALzM:2007,BdsPL:2017,FICarroll:2002,
ItoJensen:2015,Motovilov:2001,Yafaev2017,Lakaev:1992}.
For continuum Schr\"odinger operators, Jensen and Nenciu obtained
threshold resolvent expansions in dimensions one and two
\cite{JensenNenciu:2001}. The Banach-space framework of Boussa\"id and
Comech relates virtual states to the limiting absorption principle and
eigenvalue bifurcation \cite{BoussaidComech:2022}. In dimension two
the free lattice resolvent has logarithmic singularities at
nondegenerate band edges \cite{ItoJensen:2019}.
Hiroshima, Muminov and Kuljanov studied lower-threshold eigenvalues and
resonances for discrete Schr\"odinger operators with delta potentials on
\(\mathbb Z^n\) \cite{HMumK:2020}. Bound states of one-particle discrete
Schr\"odinger operators on one- and two-dimensional lattices, including
the weak-coupling regime, were studied in \cite{KhLA:2021,KhLA:2022};
for weakly coupled bound states of Schr\"odinger-type operators with
general kinetic energies, including lattice operators, see
\cite{HHRV:2023}.

We consider two identical spinless bosons on \(\mathbb Z^2\) interacting
through a translation-invariant pair potential supported at relative graph
distances zero, one, and two, with coupling parameters
\(\boldsymbol{\mu}=(\mu_1,\mu_2,\mu_3)\in\mathbb R^3\). After the Fourier
transform and Floquet--Bloch decomposition, the Hamiltonian is represented by
fibers \(H_{\boldsymbol{\mu}}(K)\), \(K\in\mathbb T^2\). At
\(K=\mathbf0\), the essential spectrum is \([0,16]\). Reflection and
coordinate-exchange symmetries yield an even--even,
coordinate-exchange-symmetric reducing sector, indicated by the superscript
\(\mathrm{ees}\), in which the interaction has rank at most four. Earlier work treats the two-coupling case
\(\mu_3=0\) \cite{LKhKhamidov:2021}, a one-dimensional analogue
\cite{LAkhmadova:2023}, and the off-band spectrum of the other two
symmetry sectors at \(K=\mathbf0\)
\cite{LSharipova:2024,LHAhmadova:2024}. For the sector studied here,
\cite[Lemma~4, Theorems~3 and~4, and Corollary~1]{LMA:2025} gives
the off-band classification at zero total quasi-momentum.
The leading logarithmic expansion of the determinant appears in
\cite[Lemma~7]{LMA:2025}; Section~\ref{subsec:eigenvalue_counting_regions}
compares its normalization and coefficients with ours.
Section~\ref{sec:critical_sets} derives the counts and the geometry
of the critical surfaces from the inertia of a finite Hermitian
matrix. We then classify the threshold states at both edges and
determine how they affect the off-band spectrum.

For \(H_{\boldsymbol{\mu}}^{\mathrm{ees}}(\mathbf0)\), the \(4\times4\)
Fredholm determinant has leading logarithmic coefficients \(Q^\pm\)
at the two band edges \(E_-=0\) and \(E_+=16\); throughout,
\(\sigma\in\{-,+\}\). Their zero sets
\(\Gamma^\pm=\{\boldsymbol{\mu}\in\mathbb R^3:Q^\pm(\boldsymbol{\mu})=0\}\)
satisfy \(\Gamma^+=-\Gamma^-\). Proposition~\ref{prop:bordered_matrix}
identifies the space of threshold solutions with bounded Fourier
coefficients with the kernel of an explicit \(5\times5\) bordered matrix
\(N_\sigma\). Its determinant vanishes precisely on \(\Gamma^\sigma\).

At every nonzero point of \(\Gamma^\sigma\) this solution space is
one-dimensional. The constant term \(Q_0^\sigma=\det M_\sigma\) of the
Fredholm determinant, where \(M_\sigma\) is the finite threshold matrix
of Section~\ref{sec:threshold}, determines its type
(Theorem~\ref{thm:threshold_classification}). If \(Q_0^\sigma\neq0\),
the band edge is a virtual level, also called a threshold resonance.
The corresponding threshold state is, in momentum space, a
Dirac mass at the band extremum plus an \(L^2\) part, and in lattice
coordinates a nondecaying Bloch mode plus an \(\ell^2\) part.
If \(Q_0^\sigma=0\), the band edge is a simple threshold eigenvalue. The
exceptional sets
\(\mathcal E^\sigma=\{Q^\sigma=Q_0^\sigma=0\}\) are explicit rectangular
hyperbolas in the parallel planes \(\mu_3=\mu_{3,*}\) and
\(\mu_3=-\mu_{3,*}\), \(\mu_{3,*}=3\pi/(27\pi-86)\)
(Subsection~\ref{subsec:exceptional_geometry}).

The classification concerns threshold solutions with bounded lattice
profiles, that is, with bounded Fourier coefficients. This is the class
used for zero-energy resonances of two-dimensional Schr\"odinger
operators in the continuum \cite{JensenNenciu:2001,ErdoganGreen:2013}.
In the form used in \cite{ErdoganGreen:2013}, a resonance is a bounded
solution of \(H\psi=0\) that is not square integrable, and the constant
function is the resonance of the free Laplacian. Here the free threshold
distribution \(\delta_{p_\sigma}\) plays this role: in lattice
coordinates it is the constant, respectively staggered, Bloch mode.
A weaker Sobolev condition does not detect the critical surfaces.
At every nonzero coupling both edges admit a solution in
\(\bigl(\bigcap_{s>1}H^{-s,\mathrm{ees}}\bigr)\setminus H^{-1,\mathrm{ees}}\).
Off \(\Gamma^\sigma\) this solution has a logarithmically growing
lattice profile, and at an exceptional coupling a solution with this
growth coexists with the threshold eigenfunction
(Corollary~\ref{cor:sobolev_solutions}). In the bounded class, by
contrast, a virtual level or a threshold eigenvalue at a nonzero
coupling occurs exactly on \(\Gamma^\sigma\). Theorem~\ref{thm:critical_characterization} shows
that these are also exactly the couplings at which the off-band
eigenvalue count changes.

At a generic transverse crossing of \(\Gamma^\sigma\), one simple
eigenvalue reaches the edge, with the asymptotic behavior stated in
Lemma~\ref{lem:local_unique_threshold_branch}, and the off-band
eigenvalue count on that side changes by one
(Proposition~\ref{prop:generic_transverse_crossing}).

We also analyze parameters that are critical at both edges. Both \(Q^-\)
and \(Q^+\) are affine in \(\mu_1\), and eliminating \(\mu_1\) from
\(Q^-=Q^+=0\) produces an explicit projected algebraic curve in the
\((\mu_2,\mu_3)\)-plane. Since elimination may introduce spurious points when
the coefficients of \(\mu_1\) vanish simultaneously, we retain the exact
compatibility condition for the original affine system and prove that no real
vertical component parallel to the \(\mu_1\)-axis occurs. Consequently,
\(\Gamma^-\cap\Gamma^+\) is the graph of a uniquely determined piecewise
rational lifting function over the admissible projected set.
At such a nonzero coupling, the reduced zero-momentum operator has either
virtual levels at both edges or a simple threshold eigenvalue at one
edge and a virtual level at the other. The second possibility
occurs at exactly four couplings, which are symmetric with respect to
\(\boldsymbol{\mu}\mapsto-\boldsymbol{\mu}\).

Finally, on the symmetry-diagonal set
\(\mathbb T^2_{\mathrm{diag}} = \{K=(K_1,K_2)\in\mathbb T^2:|K_1|=|K_2|\}\),
where the same sector still reduces \(H_{\boldsymbol{\mu}}(K)\),
exact shifted-dispersion identities and the min--max principle imply
\[
n_\pm\bigl(H_{\boldsymbol{\mu}}^{\mathrm{ees}}(K)\bigr)
\ge
n_\pm\bigl(H_{\boldsymbol{\mu}}^{\mathrm{ees}}(\mathbf0)\bigr),
\qquad K\in\mathbb T^2_{\mathrm{diag}},
\]
where \(n_-\) and \(n_+\) count the eigenvalues below and above the
essential spectrum. For the full fiber and all \(K\in\mathbb T^2\) the
corresponding inequality is known (\cite{LKhKhamidov:2021} for
\(\mu_3=0\), \cite[Theorem~2.2]{LMA:preprint} in general). The main
point here is the strict increase: for every
\(K\in\mathbb T^2_{\mathrm{diag}}\setminus\{\mathbf0\}\), the count on a given
side increases by at least one whenever the corresponding edge at
\(K=\mathbf0\) is a threshold eigenvalue or a virtual level. This is a
two-dimensional counterpart, at both band edges, of the threshold
mechanism found in \cite{ALMM:2006} on \(\mathbb Z^d\), \(d\ge3\). In the
virtual-level case, a logarithmic cutoff in lattice coordinates controls
the quadratic form on the negative subspace enlarged by a cut-off
virtual-level state. A scaling identity, together with
Proposition~\ref{prop:generic_transverse_crossing} at
\(\boldsymbol{\mu}=\mathbf0\), then shows that \(\Gamma^\sigma\) is
exactly the set where the corresponding off-band count at
\(K=\mathbf0\) fails to be locally constant, including the exceptional
couplings, where Lemma~\ref{lem:local_unique_threshold_branch} does not
apply (Corollary~\ref{cor:spectral_criticality_equivalence}).
Theorem~\ref{thm:critical_characterization} collects these results. For
\(\boldsymbol{\mu}\neq\mathbf0\), the following are equivalent: the
vanishing of \(Q^\sigma(\boldsymbol{\mu})\); the existence of a nonzero
bounded threshold solution at \(E_\sigma\); spectral criticality at
\(E_\sigma\); and a strict gain on the \(\sigma\)-side at every
\(K\in\mathbb T^2_{\mathrm{diag}}\setminus\{\mathbf0\}\). At a
nonzero coupling that is critical at both edges, the total number of
off-band eigenvalues at \(K=\mathbf0\) is at most two.

The paper is organized as follows. Section~\ref{sec:hamiltonian} introduces
the Hamiltonian and its symmetry reduction. Section~\ref{sec:auxiliary}
develops the finite-dimensional Fredholm formulation and the threshold
asymptotics. Section~\ref{sec:critical_sets} derives the
eigenvalue-counting regions and treats generic transverse crossings.
Section~\ref{sec:threshold} classifies virtual levels and threshold
eigenvalues. Section~\ref{sec:nonzero_quasimomentum} proves the
quasi-momentum comparison and the characterization of the critical
surfaces, and Section~\ref{sec:intersection} describes
simultaneous algebraic criticality at the two band edges.

\section{The Hamiltonian and its symmetry reduction}
\label{sec:hamiltonian}

\subsection{Position-space representation}
\label{subsec:position-space-representation}

Let
\(\mathbb Z^2:=\mathbb Z\times\mathbb Z\)
be the two-dimensional integer lattice, and let
\[
\ell^{2,\mathrm{s}}
\bigl(\mathbb Z^2\times\mathbb Z^2\bigr)
:=
\left\{
\widehat f\in
\ell^2\bigl(\mathbb Z^2\times\mathbb Z^2\bigr):
\widehat f(x,y)=\widehat f(y,x)
\right\}
\]
be the Hilbert space of two identical spinless bosons.

For
\(\boldsymbol{\mu}=(\mu_1,\mu_2,\mu_3)\in\mathbb R^3\),
consider the two-particle discrete Schr\"odinger operator
\begin{equation}
\label{eq:position_hamiltonian}
\widehat{\mathbb H}_{\boldsymbol{\mu}}
=
\widehat{\mathbb H}_0
+
\widehat{\mathbb V}_{\boldsymbol{\mu}}
\end{equation}
in
\(\ell^{2,\mathrm{s}}(\mathbb Z^2\times\mathbb Z^2)\).

Let \(\widehat h_0\) be the positive discrete Laplacian on
\(\ell^2(\mathbb Z^2)\),
\[
(\widehat h_0\widehat\varphi)(x)
=
4\widehat\varphi(x)
-
\sum_{\substack{s\in\mathbb Z^2\\ |s|_1=1}}
\widehat\varphi(x+s),
\qquad
|s|_1:=|s_1|+|s_2|.
\]
Then
\(\widehat{\mathbb H}_0 = \widehat h_0\otimes I + I\otimes\widehat h_0\),
or, equivalently,
\begin{equation}
\label{eq:position_free}
\begin{aligned}
(\widehat{\mathbb H}_0\widehat f)(x,y)
={}&
8\widehat f(x,y)
-
\sum_{\substack{s\in\mathbb Z^2\\ |s|_1=1}}
\widehat f(x+s,y)
\\
&-
\sum_{\substack{s\in\mathbb Z^2\\ |s|_1=1}}
\widehat f(x,y+s).
\end{aligned}
\end{equation}

The particles interact through a translation-invariant finite-range
pair potential depending only on the relative coordinate:
\begin{equation}
\label{eq:position_potential}
\widehat v_{\boldsymbol{\mu}}(r)
=
2\mu_1\mathbf 1_{\{|r|_1=0\}}
+
\mu_2\mathbf 1_{\{|r|_1=1\}}
+
\mu_3\mathbf 1_{\{|r|_1=2\}},
\qquad
r\in\mathbb Z^2.
\end{equation}
Here \(\mathbf 1_A\) denotes the indicator of \(A\).
Thus \(\mu_1\), \(\mu_2\), and \(\mu_3\) correspond, respectively, to
the graph-distance shells
\(|r|_1=0\), \(|r|_1=1\), \(|r|_1=2\).
The shell \(|r|_1=2\) consists of
\((\pm2,0)\), \((0,\pm2)\), \((\pm1,\pm1)\).
Hence the use of a single coupling constant \(\mu_3\) on that shell is
a graph-distance, rather than Euclidean-distance, convention.

The interaction operator is
\begin{equation}
\label{eq:position_interaction}
(\widehat{\mathbb V}_{\boldsymbol{\mu}}\widehat f)(x,y)
=
\widehat v_{\boldsymbol{\mu}}(x-y)\widehat f(x,y).
\end{equation}
The factor \(2\) in the on-site term of
\eqref{eq:position_potential} is a normalization convention chosen for
the reduced interaction introduced in
Subsection~\ref{subsec:ees-sector}.

Since \(\widehat h_0\) is bounded and self-adjoint and
\(\widehat v_{\boldsymbol{\mu}}\) is bounded and real-valued,
\(\widehat{\mathbb H}_{\boldsymbol{\mu}}\) is a bounded self-adjoint
operator. Moreover, it commutes with the simultaneous translations
\((\widehat U_a\widehat f)(x,y) = \widehat f(x-a,y-a)\), \(a\in\mathbb Z^2\),
and with the particle-exchange operator
\((\widehat P\widehat f)(x,y) = \widehat f(y,x)\),
because
\(\widehat v_{\boldsymbol{\mu}}(-r)
=\widehat v_{\boldsymbol{\mu}}(r)\).
Consequently,
\(\ell^{2,\mathrm{s}}(\mathbb Z^2\times\mathbb Z^2)\)
reduces \(\widehat{\mathbb H}_{\boldsymbol{\mu}}\).

The operator
\(\widehat{\mathbb V}_{\boldsymbol{\mu}}\)
is not finite rank in the full two-particle Hilbert space.
After the Floquet--Bloch decomposition, however, each fiber interaction
is finite rank. In the bosonic relative-momentum representation its
rank is at most seven, and in the even--even,
coordinate-exchange-symmetric sector considered below its rank is at
most four.

\subsection{Momentum representation and fiber decomposition}
\label{subsec:momentum-fiber-decomposition}

We identify
\(\mathbb T^2 = (\mathbb R/2\pi\mathbb Z)^2 \equiv (-\pi,\pi]^2\)
and use the Lebesgue measure \(dp=dp_1\,dp_2\).
The unitary Fourier transform
\(\mathcal F:\ell^2(\mathbb Z^2)\longrightarrow L^2(\mathbb T^2)\)
is defined by
\[
(\mathcal F\widehat f)(p)
=
\frac{1}{2\pi}
\sum_{x\in\mathbb Z^2}
\widehat f(x)e^{\mathrm i(p,x)},
\qquad
(p,x):=p_1x_1+p_2x_2,
\]
with inverse
\[
(\mathcal F^{-1}f)(x)
=
\frac{1}{2\pi}
\int_{\mathbb T^2}
f(p)e^{-\mathrm i(p,x)}\,dp.
\]

Under \(\mathcal F\), the one-particle free Hamiltonian is
multiplication by
\begin{equation}
\label{eq:one_particle_dispersion}
\varepsilon(p)
=
2\sum_{\alpha=1}^2(1-\cos p_\alpha),
\qquad
p\in\mathbb T^2.
\end{equation}

For later use, introduce the Fourier series of the finite-range pair
potential,
\begin{equation}
\label{eq:interaction_kernel}
\begin{aligned}
v_{\boldsymbol{\mu}}(p)
&:=
\sum_{r\in\mathbb Z^2}
\widehat v_{\boldsymbol{\mu}}(r)e^{\mathrm i(p,r)}
\\
&=
2\mu_1
+
2\mu_2(\cos p_1+\cos p_2)
\\
&\quad
+
2\mu_3
\bigl(
\cos2p_1+\cos2p_2+2\cos p_1\cos p_2
\bigr).
\end{aligned}
\end{equation}

Let
\[
L^{2,\mathrm s}(\mathbb T^2\times\mathbb T^2)
:=
\left\{
F\in L^2(\mathbb T^2\times\mathbb T^2):
F(p,q)=F(q,p)
\ \text{for a.e. }(p,q)
\right\}.
\]
The Floquet--Bloch decomposition with respect to the total
quasi-momentum \(K\in\mathbb T^2\), followed by the standard shift to
the centered relative quasi-momentum, gives
\begin{equation}
\label{eq:direct_integral}
L^{2,\mathrm s}(\mathbb T^2\times\mathbb T^2)
\simeq
\int_{\mathbb T^2}^{\oplus}
L^{2,\mathrm e}(\mathbb T^2)\,dK,
\qquad
\mathbb H_{\boldsymbol{\mu}}
\simeq
\int_{\mathbb T^2}^{\oplus}
H_{\boldsymbol{\mu}}(K)\,dK,
\end{equation}
where
\[
L^{2,\mathrm e}(\mathbb T^2)
:=
\left\{
f\in L^2(\mathbb T^2):
f(-p)=f(p)
\ \text{for a.e. }p
\right\}.
\]
Thus bosonic exchange symmetry becomes evenness in the centered
relative quasi-momentum.

For every \(K\in\mathbb T^2\),
\begin{equation}
\label{eq:fiber_hamiltonian}
H_{\boldsymbol{\mu}}(K)
=
H_0(K)+V_{\boldsymbol{\mu}}
\end{equation}
in \(L^{2,\mathrm e}(\mathbb T^2)\), where
\((H_0(K)f)(p) = \mathcal E_K(p)f(p)\)
and
\begin{equation}
\label{eq:fiber_dispersion}
\begin{aligned}
\mathcal E_K(p)
&=
\varepsilon\left(\frac K2+p\right)
+
\varepsilon\left(\frac K2-p\right)
\\
&=
4\sum_{\alpha=1}^2
\left(
1-\cos\frac{K_\alpha}{2}\cos p_\alpha
\right).
\end{aligned}
\end{equation}

The interaction is independent of \(K\). In the centered
relative-momentum representation,
\[
(V_{\boldsymbol{\mu}}f)(p)
=
\frac{1}{(2\pi)^2}
\int_{\mathbb T^2}
v_{\boldsymbol{\mu}}(p-q)f(q)\,dq.
\]
Using the evenness \(f(-q)=f(q)\), this becomes
\begin{align}
(V_{\boldsymbol{\mu}}f)(p)
={}&
\frac{\mu_1}{2\pi^2}
\int_{\mathbb T^2}f(q)\,dq
\nonumber\\
&+
\frac{\mu_2}{2\pi^2}
\sum_{\alpha=1}^2
\cos p_\alpha
\int_{\mathbb T^2}
\cos q_\alpha\,f(q)\,dq
\nonumber\\
&+
\frac{\mu_3}{2\pi^2}
\sum_{\alpha=1}^2
\cos2p_\alpha
\int_{\mathbb T^2}
\cos2q_\alpha\,f(q)\,dq
\nonumber\\
&+
\frac{\mu_3}{\pi^2}
\cos p_1\cos p_2
\int_{\mathbb T^2}
\cos q_1\cos q_2\,f(q)\,dq
\nonumber\\
&+
\frac{\mu_3}{\pi^2}
\sin p_1\sin p_2
\int_{\mathbb T^2}
\sin q_1\sin q_2\,f(q)\,dq.
\label{eq:fiber_interaction}
\end{align}
Indeed, the terms containing
\(\cos q_1\sin q_2\) or
\(\sin q_1\cos q_2\) vanish after integration against a globally even
function \(f\).

Hence
\[
\operatorname{Ran}V_{\boldsymbol{\mu}}
\subset
\operatorname{span}
\left\{
1,\,
\cos p_1,\cos p_2,\,
\cos2p_1,\cos2p_2,\,
\cos p_1\cos p_2,\,
\sin p_1\sin p_2
\right\},
\]
and therefore
\begin{equation}
\label{eq:rank_interaction_full_fiber}
\operatorname{rank}V_{\boldsymbol{\mu}}\le7.
\end{equation}
Since the seven displayed functions are mutually orthogonal and the
corresponding coefficients are nonzero precisely when the relevant
coupling is nonzero,
\[
\operatorname{rank}V_{\boldsymbol{\mu}}
=
\mathbf 1_{\{\mu_1\ne0\}}
+
2\mathbf 1_{\{\mu_2\ne0\}}
+
4\mathbf 1_{\{\mu_3\ne0\}}.
\]

\subsection{Essential spectrum}

For \(K\in\mathbb T^2\),
\(\cos(K_\alpha/2)\ge0\), \(\alpha=1,2\).
Hence the range of \(\mathcal E_K\) is
\(\mathcal E_K(\mathbb T^2) = [\mathcal E_{\min}(K),\mathcal E_{\max}(K)]\),
where
\begin{equation}
\label{eq:band_edges}
\begin{aligned}
\mathcal E_{\min}(K)
&=
4\sum_{\alpha=1}^2
\left(
1-\cos\frac{K_\alpha}{2}
\right),
\\
\mathcal E_{\max}(K)
&=
4\sum_{\alpha=1}^2
\left(
1+\cos\frac{K_\alpha}{2}
\right).
\end{aligned}
\end{equation}
Since \(H_0(K)\) is multiplication by \(\mathcal E_K\),
\begin{equation}
\label{eq:free_spectrum}
\sigma(H_0(K))
=
\sigma_{\mathrm{ess}}(H_0(K))
=
[\mathcal E_{\min}(K),\mathcal E_{\max}(K)].
\end{equation}
In particular,
\(\sigma(H_0(\mathbf0))=[0,16]\).

Because \(V_{\boldsymbol{\mu}}\) is finite rank, Weyl's theorem gives
\begin{equation}
\label{eq:essential_spectrum}
\sigma_{\mathrm{ess}}
\bigl(H_{\boldsymbol{\mu}}(K)\bigr)
=
[\mathcal E_{\min}(K),\mathcal E_{\max}(K)].
\end{equation}
Thus the spectrum of \(H_{\boldsymbol{\mu}}(K)\) outside this interval
consists of isolated eigenvalues of finite multiplicity.

Let \(n_-(H_{\boldsymbol{\mu}}(K))\) and
\(n_+(H_{\boldsymbol{\mu}}(K))\) denote the numbers of eigenvalues,
counted with multiplicity, below \(\mathcal E_{\min}(K)\) and above
\(\mathcal E_{\max}(K)\), respectively. For the finite-rank operator
\(V_{\boldsymbol{\mu}}\) and for Hermitian matrices \(X\), \(n_-(X)\) and
\(n_+(X)\) denote the numbers of negative and positive eigenvalues,
counted with multiplicity. By the min--max principle
\cite[\S~XIII.1]{RSimonIV:1978},
\[
n_-\bigl(H_{\boldsymbol{\mu}}(K)\bigr)
\le
n_-(V_{\boldsymbol{\mu}}),
\qquad
n_+\bigl(H_{\boldsymbol{\mu}}(K)\bigr)
\le
n_+(V_{\boldsymbol{\mu}}),
\]
and hence
\begin{equation}
\label{eq:rank_bound_full}
n_-\bigl(H_{\boldsymbol{\mu}}(K)\bigr)
+
n_+\bigl(H_{\boldsymbol{\mu}}(K)\bigr)
\le
\operatorname{rank}V_{\boldsymbol{\mu}}
\le7.
\end{equation}

\subsection{Symmetry decomposition at zero total quasi-momentum}
\label{subsec:symmetry-reduction}

At \(K=\mathbf0\),
\(\mathcal E_{\mathbf0}(p) = 4\bigl(2-\cos p_1-\cos p_2\bigr)\).
Both \(H_0(\mathbf0)\) and \(V_{\boldsymbol{\mu}}\) are invariant under
the coordinate reflections
\[
(p_1,p_2)\mapsto(-p_1,p_2),
\qquad
(p_1,p_2)\mapsto(p_1,-p_2),
\]
and under the coordinate interchange
\((p_1,p_2)\mapsto(p_2,p_1)\).
Therefore \(H_{\boldsymbol{\mu}}(\mathbf0)\) commutes with the
corresponding unitary involutions.

The globally even space admits the orthogonal decomposition
\begin{equation}
\label{eq:symmetry_decomposition}
L^{2,\mathrm e}(\mathbb T^2)
=
L^{2,\mathrm{ees}}(\mathbb T^2)
\oplus
L^{2,\mathrm{oos}}(\mathbb T^2)
\oplus
L^{2,\mathrm{ea}}(\mathbb T^2),
\end{equation}
where
\begin{align*}
L^{2,\mathrm{ees}}(\mathbb T^2)
:={}&
\left\{
f\in L^{2,\mathrm e}(\mathbb T^2):
\begin{array}{l}
f(-p_1,p_2)=f(p_1,p_2),\\
f(p_2,p_1)=f(p_1,p_2)
\end{array}
\right\},
\\
L^{2,\mathrm{oos}}(\mathbb T^2)
:={}&
\left\{
f\in L^{2,\mathrm e}(\mathbb T^2):
\begin{array}{l}
f(-p_1,p_2)=-f(p_1,p_2),\\
f(p_2,p_1)=f(p_1,p_2)
\end{array}
\right\},
\\
L^{2,\mathrm{ea}}(\mathbb T^2)
:={}&
\left\{
f\in L^{2,\mathrm e}(\mathbb T^2):
f(p_2,p_1)=-f(p_1,p_2)
\right\}.
\end{align*}
Because every \(f\in L^{2,\mathrm e}(\mathbb T^2)\) satisfies
\(f(-p_1,-p_2)=f(p_1,p_2)\), parity in the first coordinate determines
the same parity in the second coordinate. The decomposition
\eqref{eq:symmetry_decomposition} therefore follows from the commuting
reflection and coordinate-exchange involutions.

Each subspace in \eqref{eq:symmetry_decomposition} reduces
\(H_{\boldsymbol{\mu}}(\mathbf0)\), and hence
\begin{equation}
\label{eq:block_decomposition}
H_{\boldsymbol{\mu}}(\mathbf0)
=
H_{\boldsymbol{\mu}}^{\mathrm{ees}}(\mathbf0)
\oplus
H_{\boldsymbol{\mu}}^{\mathrm{oos}}(\mathbf0)
\oplus
H_{\boldsymbol{\mu}}^{\mathrm{ea}}(\mathbf0).
\end{equation}
Consequently,
\begin{equation}
\label{eq:spectrum_sector_union}
\begin{aligned}
\sigma\bigl(H_{\boldsymbol{\mu}}(\mathbf0)\bigr)
={}&
\sigma\bigl(H_{\boldsymbol{\mu}}^{\mathrm{ees}}(\mathbf0)\bigr)
\\
&\cup
\sigma\bigl(H_{\boldsymbol{\mu}}^{\mathrm{oos}}(\mathbf0)\bigr)
\cup
\sigma\bigl(H_{\boldsymbol{\mu}}^{\mathrm{ea}}(\mathbf0)\bigr).
\end{aligned}
\end{equation}

\subsection{The even--even, coordinate-exchange-symmetric sector}
\label{subsec:ees-sector}

We now restrict the zero-total-quasi-momentum fiber to
\(L^{2,\mathrm{ees}}(\mathbb T^2)\).
Introduce the real-valued form factors
\begin{equation}
\label{eq:ees_form_factors}
\begin{aligned}
\varphi_1(p)
&=
\frac{1}{2\pi},
&
\varphi_2(p)
&=
\frac{\cos p_1+\cos p_2}{2\pi},
\\
\varphi_3(p)
&=
\frac{\cos2p_1+\cos2p_2}{2\pi},
&
\varphi_4(p)
&=
\frac{\cos p_1\cos p_2}{\pi}.
\end{aligned}
\end{equation}
With respect to the inner product
\begin{equation}
\label{eq:inner_product_def}
(f,g)
:=
\int_{\mathbb T^2}
f(p)\overline{g(p)}\,dp,
\end{equation}
which is taken to be linear in the first argument, these functions are
orthonormal:
\((\varphi_i,\varphi_j)=\delta_{ij}\), \(i,j=1,\dots,4\).

Define, once and for all, the coupling matrix
\begin{equation}
\label{eq:lambda_matrix_def}
\Lambda(\boldsymbol{\mu})
:=
\operatorname{diag}
\bigl(2\mu_1,\mu_2,\mu_3,\mu_3\bigr).
\end{equation}
Then the restriction of the interaction to
\(L^{2,\mathrm{ees}}(\mathbb T^2)\) is
\begin{equation}
\label{eq:ees_interaction}
V_{\boldsymbol{\mu}}^{\mathrm{ees}}f
=
\sum_{j=1}^{4}
\Lambda_{jj}(\boldsymbol{\mu})
(f,\varphi_j)\varphi_j.
\end{equation}
Thus the nonzero eigenvalues of
\(V_{\boldsymbol{\mu}}^{\mathrm{ees}}\), counted with multiplicity,
are precisely the nonzero diagonal entries of
\(\Lambda(\boldsymbol{\mu})\). In particular,
\begin{equation}
\label{eq:finite_rank_interaction}
\begin{aligned}
\operatorname{rank}V_{\boldsymbol{\mu}}^{\mathrm{ees}}
&=
\operatorname{rank}\Lambda(\boldsymbol{\mu})
\\
&=
\mathbf 1_{\{\mu_1\ne0\}}
+
\mathbf 1_{\{\mu_2\ne0\}}
+
2\mathbf 1_{\{\mu_3\ne0\}}
\le4,
\end{aligned}
\end{equation}
and
\(n_\pm\bigl(V_{\boldsymbol{\mu}}^{\mathrm{ees}}\bigr) = n_\pm\bigl(\Lambda(\boldsymbol{\mu})\bigr)\).

The reduced zero-momentum Hamiltonian is
\begin{equation}
\label{eq:H_fiber_def}
H_{\boldsymbol{\mu}}^{\mathrm{ees}}(\mathbf0)
=
H_0^{\mathrm{ees}}(\mathbf0)
+
V_{\boldsymbol{\mu}}^{\mathrm{ees}}.
\end{equation}
Since the perturbation is finite rank,
\begin{equation}
\label{eq:ees_essential_spectrum}
\sigma_{\mathrm{ess}}
\bigl(H_{\boldsymbol{\mu}}^{\mathrm{ees}}(\mathbf0)\bigr)
=
[0,16].
\end{equation}

Let
\(n_-(H_{\boldsymbol{\mu}}^{\mathrm{ees}}(\mathbf0))\)
and
\(n_+(H_{\boldsymbol{\mu}}^{\mathrm{ees}}(\mathbf0))\)
denote, respectively, the numbers of discrete eigenvalues below \(0\)
and above \(16\), counted with multiplicity. Since
\(H_0^{\mathrm{ees}}(\mathbf0)\ge0\) and
\(H_0^{\mathrm{ees}}(\mathbf0)-16I\le0\), the min--max principle gives
\(n_-\bigl(H_{\boldsymbol{\mu}}^{\mathrm{ees}}(\mathbf0)\bigr) \le n_-\bigl(\Lambda(\boldsymbol{\mu})\bigr)\),
and
\(n_+\bigl(H_{\boldsymbol{\mu}}^{\mathrm{ees}}(\mathbf0)\bigr) \le n_+\bigl(\Lambda(\boldsymbol{\mu})\bigr)\).
Therefore
\begin{equation}
\label{eq:eigenvalue_bound_rank}
\begin{aligned}
&
n_-\bigl(H_{\boldsymbol{\mu}}^{\mathrm{ees}}(\mathbf0)\bigr)
+
n_+\bigl(H_{\boldsymbol{\mu}}^{\mathrm{ees}}(\mathbf0)\bigr)
\\
&\qquad\le
n_-\bigl(\Lambda(\boldsymbol{\mu})\bigr)
+
n_+\bigl(\Lambda(\boldsymbol{\mu})\bigr)
\\
&\qquad=
\operatorname{rank}\Lambda(\boldsymbol{\mu})
\le4.
\end{aligned}
\end{equation}

\section{Fredholm determinant and threshold asymptotics}
\label{sec:auxiliary}

Throughout this section we work in \(L^{2,\mathrm{ees}}(\mathbb T^2)\). Recall that the free zero-momentum fiber is multiplication by \(\mathcal E_{\mathbf0}\), its spectrum is \([0,16]\), and the interaction is represented by the form factors \(\varphi_1,\ldots,\varphi_4\) and the diagonal coupling matrix \(\Lambda(\boldsymbol{\mu})\) from Section~\ref{sec:hamiltonian}.

For \(z\in\mathbb C\setminus[0,16]\), let
\(R_0(z):=\bigl(H_0^{\mathrm{ees}}(\mathbf0)-z\bigr)^{-1}\).
Then
\((R_0(z)f)(p)=f(p)/(\mathcal E_{\mathbf0}(p)-z)\).
Define the \(4\times4\) resolvent matrix
\begin{equation}
\label{eq:A_matrix}
A(z):=\bigl(a_{ij}(z)\bigr)_{i,j=1}^4,
\end{equation}
where
\begin{equation}
\label{eq:aij_definition}
a_{ij}(z):=\bigl(R_0(z)\varphi_j,\varphi_i\bigr)
=\int_{\mathbb T^2}\frac{\varphi_i(p)\varphi_j(p)}{\mathcal E_{\mathbf0}(p)-z}\,dp.
\end{equation}
The matrix \(A(z)\) is symmetric, analytic on \(\mathbb C\setminus[0,16]\), and real-valued for real \(z\notin[0,16]\).

\subsection{Finite-dimensional Fredholm reduction}

For
\(z\in\mathbb C\setminus[0,16]\),
define
\begin{equation}
\label{eq:fredholm_determinant}
\Delta_{\boldsymbol{\mu}}^{\mathrm{ees}}(z)
:=
\det
\bigl[
I_4+A(z)\Lambda(\boldsymbol{\mu})
\bigr].
\end{equation}

\begin{theorem}[Finite-dimensional eigenvalue criterion]
\label{thm:finite_dimensional_reduction}

Let
\(z\in\mathbb R\setminus[0,16]\).
Then \(z\) is an eigenvalue of
\(H_{\boldsymbol{\mu}}^{\mathrm{ees}}(\mathbf0)\) if and only if
\begin{equation}
\label{eq:fredholm_zero_criterion}
\Delta_{\boldsymbol{\mu}}^{\mathrm{ees}}(z)=0.
\end{equation}
Moreover,
\begin{equation}
\label{eq:kernel_dimension_equality}
\dim\ker
\bigl(
H_{\boldsymbol{\mu}}^{\mathrm{ees}}(\mathbf0)-z
\bigr)
=
\dim\ker
\bigl[
I_4+A(z)\Lambda(\boldsymbol{\mu})
\bigr].
\end{equation}
In particular, the multiplicity of the eigenvalue \(z\) equals the
nullity of the finite matrix
\(I_4+A(z)\Lambda(\boldsymbol{\mu})\).
\end{theorem}

\begin{proof}
If \((H_{\boldsymbol{\mu}}^{\mathrm{ees}}(\mathbf0)-z)f=0\), then
\(f=-R_0(z)V_{\boldsymbol{\mu}}^{\mathrm{ees}}f\).
With \(x_j=(f,\varphi_j)\), \eqref{eq:ees_interaction} gives
\begin{equation}
\label{eq:finite_system}
\bigl[I_4+A(z)\Lambda(\boldsymbol{\mu})\bigr]x=0.
\end{equation}
Conversely, for a nonzero vector \(x\) satisfying \eqref{eq:finite_system}, set
\[
f:=-\sum_{j=1}^4\Lambda_{jj}(\boldsymbol{\mu})x_jR_0(z)\varphi_j.
\]
Then \((f,\varphi_i)=x_i\) for \(i=1,\ldots,4\), so \(f\neq0\), and direct substitution yields \((H_{\boldsymbol{\mu}}^{\mathrm{ees}}(\mathbf0)-z)f=0\). These two constructions are linear and inverse to one another, proving both the kernel-dimension identity and the determinant criterion.
\end{proof}

\subsection{Properties of the resolvent matrix}

\begin{proposition}
\label{prop:A_properties}

The matrix-valued function \(A(z)\) is analytic on
\(\mathbb C\setminus[0,16]\)
and real symmetric for
\(z\in\mathbb R\setminus[0,16]\).
Moreover:

\begin{enumerate}
\item[\rm (i)]
\(A(z)\) is positive definite for \(z<0\);

\item[\rm (ii)]
\(A(z)\) is negative definite for \(z>16\);

\item[\rm (iii)]
\(A'(z)\) is positive definite for every
\(z\in\mathbb R\setminus[0,16]\).
\end{enumerate}
\end{proposition}

\begin{proof}

For
\(\xi=(\xi_1,\ldots,\xi_4)^{\mathsf T} \in\mathbb C^4\),
we have
\[
\xi^*A(z)\xi
=
\int_{\mathbb T^2}
\frac{
\left|
\sum_{j=1}^4
\xi_j\varphi_j(p)
\right|^2
}{
\mathcal E_{\mathbf0}(p)-z
}\,dp.
\]
For \(z<0\), the denominator is strictly positive, whereas for
\(z>16\) it is strictly negative. Since the form factors
\(\varphi_1,\ldots,\varphi_4\) are linearly independent, the
numerator vanishes almost everywhere only when \(\xi=0\). This proves
\({\rm (i)}\) and \({\rm (ii)}\).

Differentiating under the integral sign gives
\[
\xi^*A'(z)\xi
=
\int_{\mathbb T^2}
\frac{
\left|
\sum_{j=1}^4
\xi_j\varphi_j(p)
\right|^2
}{
\bigl(
\mathcal E_{\mathbf0}(p)-z
\bigr)^2
}\,dp
>0
\]
for every \(\xi\neq0\), proving \({\rm (iii)}\).
\end{proof}

\subsection{Reflection symmetry}

To relate the lower and upper band edges, introduce
\begin{equation}
\label{eq:J_matrix}
J
:=
\operatorname{diag}(1,-1,1,1).
\end{equation}
The translation
\(p\longmapsto p+(\pi,\pi)\)
on \(\mathbb T^2\) satisfies
\begin{equation}
\label{eq:dispersion_reflection}
\mathcal E_{\mathbf0}
\bigl(
p+(\pi,\pi)
\bigr)
=
16-\mathcal E_{\mathbf0}(p),
\end{equation}
and, by \eqref{eq:ees_form_factors},
\begin{equation}
\label{eq:form_factor_reflection}
\begin{pmatrix}
\varphi_1(p+(\pi,\pi))
\\
\varphi_2(p+(\pi,\pi))
\\
\varphi_3(p+(\pi,\pi))
\\
\varphi_4(p+(\pi,\pi))
\end{pmatrix}
=
J
\begin{pmatrix}
\varphi_1(p)
\\
\varphi_2(p)
\\
\varphi_3(p)
\\
\varphi_4(p)
\end{pmatrix}.
\end{equation}
Changing variables in \eqref{eq:aij_definition} therefore gives
\begin{equation}
\label{eq:A_reflection_symmetry}
A(z)
=
-JA(16-z)J,
\qquad
z\in\mathbb C\setminus[0,16].
\end{equation}

\subsection{Threshold asymptotics of the finite resolvent matrix}\label{subsec:threshold_asymptotics}

The lower and upper edges
\(E_-=0\), \(E_+=16\)
are isolated nondegenerate extrema of
\(\mathcal E_{\mathbf0}\). Indeed,
\(\mathcal E_{\mathbf0}(p) = 2|p|^2+O(|p|^4)\), \(p\to(0,0)\),
whereas
\[
16-\mathcal E_{\mathbf0}(p)
=
2|p-(\pi,\pi)|^2
+
O\bigl(
|p-(\pi,\pi)|^4
\bigr).
\]
Consequently, the matrix elements of \(A(z)\) have logarithmic
singularities at both band edges.

Set
\(u_-:= (1,2,2,2)^{\mathsf T}\).
Then
\begin{equation}
\label{eq:b_rank_one}
b
=
\frac{1}{8\pi}
u_-u_-^{\mathsf T}
=
\begin{pmatrix}
\frac1{8\pi}
&
\frac1{4\pi}
&
\frac1{4\pi}
&
\frac1{4\pi}
\\[1mm]
\frac1{4\pi}
&
\frac1{2\pi}
&
\frac1{2\pi}
&
\frac1{2\pi}
\\[1mm]
\frac1{4\pi}
&
\frac1{2\pi}
&
\frac1{2\pi}
&
\frac1{2\pi}
\\[1mm]
\frac1{4\pi}
&
\frac1{2\pi}
&
\frac1{2\pi}
&
\frac1{2\pi}
\end{pmatrix}.
\end{equation}
In particular,
\begin{equation}
\label{eq:b_rank}
\operatorname{rank}b=1.
\end{equation}

\begin{proposition}[Threshold asymptotics of the resolvent matrix]
\label{prop:matrix_threshold_asymptotics}\label{prop:resolvent_asymptotics}

As \(z\nearrow0\),
\begin{equation}
\label{eq:lower_A_asymptotic}
A(z)
=
-b\ln(-z)
+
c
+
R_-(z),
\end{equation}
where
\begin{equation}
\label{eq:lower_A_remainder}
\|R_-(z)\|
=
O\bigl(
(-z)|\ln(-z)|
\bigr),
\qquad
z\nearrow0,
\end{equation}
and
\begin{equation}
\label{eq:c_matrix}
c
=
\begin{pmatrix}
\frac{6\ln2}{8\pi}
&
\frac{6\ln2-\pi}{4\pi}
&
\frac{6\ln2-4\pi+8}{4\pi}
&
\frac{6\ln2-4}{4\pi}
\\[1mm]
\frac{6\ln2-\pi}{4\pi}
&
\frac{6\ln2-\pi}{2\pi}
&
\frac{6\ln2-4\pi+8}{2\pi}
&
\frac{6\ln2-4}{2\pi}
\\[1mm]
\frac{6\ln2-4\pi+8}{4\pi}
&
\frac{6\ln2-4\pi+8}{2\pi}
&
\frac{6\ln2-20\pi+\frac{176}{3}}{2\pi}
&
\frac{6\ln2+4\pi-\frac{52}{3}}{2\pi}
\\[1mm]
\frac{6\ln2-4}{4\pi}
&
\frac{6\ln2-4}{2\pi}
&
\frac{6\ln2+4\pi-\frac{52}{3}}{2\pi}
&
\frac{6\ln2-2\pi+\frac83}{2\pi}
\end{pmatrix}.
\end{equation}

As \(z\searrow16\),
\begin{equation}
\label{eq:upper_A_asymptotic}
A(z)
=
JbJ\ln(z-16)
-
JcJ
+
R_+(z),
\end{equation}
where
\begin{equation}
\label{eq:upper_A_remainder}
\|R_+(z)\|
=
O\bigl(
(z-16)|\ln(z-16)|
\bigr),
\qquad
z\searrow16.
\end{equation}
\end{proposition}

\begin{proof}

Heuristically, the coefficient of the logarithmic singularity at the
lower edge can be read off from the local quadratic expansion of
\(\mathcal E_{\mathbf0}\). Since
\[
\varphi_j(p)
=
\varphi_j(0)+O(|p|^2),
\qquad
p\to0,
\]
one has
\[
\varphi_i(0)\varphi_j(0)
=
\frac{
(u_-)_i(u_-)_j
}{
4\pi^2
}.
\]
The singular part of
\[
\int
\frac{dp}{2|p|^2-z}
\]
is
\(-(\pi/2)\ln(-z)\), \(z\nearrow0\).
Hence the singular matrix should be
\[
-b\ln(-z),
\qquad
b=
\frac1{8\pi}u_-u_-^{\mathsf T}.
\]

\emph{Computation of \(c\)}, which also proves the form of the
singular part. For \(z<0\) and
\(n\in\mathbb Z^2\) put
\[
G(z;n):=\int_{\mathbb T^2}\frac{e^{\mathrm i(p,n)}}{\mathcal E_{\mathbf0}(p)-z}\,dp .
\]
The products \(\varphi_i\varphi_j\) are even trigonometric polynomials,
\[
\varphi_i\varphi_j=\sum_n\psi^{ij}_ne^{\mathrm i(p,n)},
\]
with
\(\psi^{ij}_n\neq0\) only for \(|n|_1\le4\), and
\(\sum_n\psi^{ij}_n=\varphi_i(0)\varphi_j(0)=(u_-)_i(u_-)_j/(4\pi^2)\).
Hence
\[
a_{ij}(z)=\frac{(u_-)_i(u_-)_j}{4\pi^2}\,G(z;0)
-\sum_{n\neq0}\psi^{ij}_n\bigl(G(z;0)-G(z;n)\bigr).
\]

(a) Since \(\mathcal E_{\mathbf0}(p)-z=(8-z)\bigl(1-\frac{4}{8-z}(\cos p_1+\cos p_2)\bigr)\),
the classical representation of the square-lattice Green function by the
complete elliptic integral \(\mathbf K\) of the first kind
\cite[Chapter~5]{Economou:2006} gives
\(G(z;0)=\frac{8\pi}{8-z}\mathbf K(k)\) with \(k=\frac{8}{8-z}\). The
expansion \(\mathbf K(k)=\ln(4/k')+O(k'^2|\ln k'|)\)
\cite[\S~19.12]{NIST:2010},
\(k'=\sqrt{1-k^2}=\frac{\sqrt{-z}}{2}(1+O(|z|))\), yields
\[
G(z;0)=\frac\pi2\bigl(6\ln2-\ln(-z)\bigr)+O\bigl(|z|\,|\ln(-z)|\bigr),
\qquad z\nearrow0 .
\]

(b) For \(n\neq0\),
\(G(z;0)-G(z;n)=\int(1-\cos(p,n))(\mathcal E_{\mathbf0}(p)-z)^{-1}dp\).
Since \(1-\cos(p,n)\le C|p|^2\) and \(\mathcal E_{\mathbf0}(p)\ge 8|p|^2/\pi^2\),
this converges, with an error \(O(|z|\,|\ln(-z)|)\), to
\[
\int_{\mathbb T^2}\frac{1-\cos(p,n)}{\mathcal E_{\mathbf0}(p)}\,dp
=\frac{\pi^2}{2}\,\mathfrak a(n),
\]
where
\[
\mathfrak a(n):=\frac{1}{(2\pi)^2}\int_{\mathbb T^2}
\frac{1-\cos(p,n)}{1-\frac12(\cos p_1+\cos p_2)}\,dp
\]
is the potential kernel of the simple random walk on
\(\mathbb Z^2\) \cite{Spitzer:1976}. It is invariant under the symmetries
of \(\mathbb Z^2\), \(\mathfrak a(0)=0\), and
\(\mathfrak a(n)-\frac14\sum_{|s|_1=1}\mathfrak a(n+s)=-\delta_{n,0}\).
Its diagonal values are
\(\mathfrak a(k,k)=\frac4\pi\sum_{j=1}^k\frac1{2j-1}\): in the variables
\(u=(p_1+p_2)/2\), \(v=(p_1-p_2)/2\) (so that \(dp=2\,du\,dv\), and
\((u,v)\in[-\pi,\pi]^2\) covers \(\mathbb T^2\) twice) the integration
over \(v\) gives
\(\int_{-\pi}^{\pi}dv/(1-\cos u\cos v)=2\pi/|\sin u|\), and
\(2\sin^2(ku)/\sin u=2\sum_{j=1}^k\sin((2j-1)u)\). The equations at
\((0,0)\), \((1,0)\), \((1,1)\), \((2,0)\), \((2,1)\) and \((3,0)\) then
determine successively
\[
\begin{gathered}
\mathfrak a(1,0)=1,\quad
\mathfrak a(1,1)=\tfrac4\pi,\quad
\mathfrak a(2,0)=4-\tfrac8\pi,\quad
\mathfrak a(2,1)=\tfrac8\pi-1,\\
\mathfrak a(2,2)=\tfrac{16}{3\pi},\quad
\mathfrak a(3,0)=17-\tfrac{48}\pi,\quad
\mathfrak a(3,1)=\tfrac{92}{3\pi}-8,\quad
\mathfrak a(4,0)=80-\tfrac{736}{3\pi}.
\end{gathered}
\]

(c) Consequently,
\[
c_{ij}=\frac{3\ln2}{4\pi}(u_-)_i(u_-)_j
-\frac{\pi^2}{2}\sum_{n\neq0}\psi^{ij}_n\,\mathfrak a(n),
\]
which gives \eqref{eq:c_matrix}. For instance,
\(\varphi_1\varphi_2=(\cos p_1+\cos p_2)/(4\pi^2)\) gives
\(c_{12}=\frac{6\ln2}{4\pi}-\frac14\). The remainder estimate
\eqref{eq:lower_A_remainder} follows from the error terms in (a) and (b).
In the normalization with band \([0,8]\) of
\cite[Proposition~6]{LMA:2025}, where the energy variable is halved
(see \eqref{eq:LMA_dictionary}), the lower-edge constant matrix is
\(c-b\ln2\), which amounts to replacing \(6\ln2\) by \(5\ln2\)
in \eqref{eq:c_matrix}. In \cite[formula~(33)]{LMA:2025} the \((3,2)\)
entry of this matrix is printed with the denominator \(4\pi\); by
symmetry it equals the \((2,3)\) entry \((5\ln2-4\pi+8)/(2\pi)\).
By \eqref{eq:A_reflection_symmetry}, the upper-edge matrices in that
normalization are \(JbJ\) and \(-J(c-b\ln2)J\), whereas
\cite[formula~(33)]{LMA:2025} has \(b\) and \(-(c-b\ln2)\); the
entries with exactly one index equal to \(2\) change sign. Since \(J\)
commutes with \(\Lambda(\boldsymbol{\mu})\), this does not affect the
Fredholm determinant.

The upper-threshold expansion follows immediately from
\eqref{eq:A_reflection_symmetry}. Indeed, if \(z>16\), then
\(16-z<0\), and
\(A(z) = -JA(16-z)J\).
Substituting \eqref{eq:lower_A_asymptotic} with \(16-z\nearrow0\)
gives \eqref{eq:upper_A_asymptotic} and
\eqref{eq:upper_A_remainder}.
\end{proof}

For later use, introduce the threshold points
\(p_-=(0,0)\), \(p_+=(\pi,\pi)\),
and the threshold-value vectors
\begin{equation}
\label{eq:v_vectors}
u_-=(1,2,2,2)^{\mathsf T},
\qquad
u_+=Ju_-=(1,-2,2,2)^{\mathsf T},
\qquad
v_\sigma:=\frac{1}{2\pi}u_\sigma.
\end{equation}
Set
\begin{equation}
\label{eq:b_sigma}
b_-:=b,
\qquad
b_+:=JbJ,
\qquad
b_\sigma=\frac{1}{8\pi}u_\sigma u_\sigma^{\mathsf T}
=\frac{\pi}{2}v_\sigma v_\sigma^{\mathsf T},
\end{equation}
and
\(\eta_-:=-1\), \(\eta_+:=1\).
Finally, define the finite threshold Green matrices by
\begin{equation}
\label{eq:C_sigma_definition}
C_-:=c,
\qquad
C_+:=-JcJ.
\end{equation}
Then the two threshold expansions can be written uniformly as
\begin{equation}
\label{eq:A_asymptotics_unified}
A(z)
=
\eta_\sigma b_\sigma\ln|z-E_\sigma|
+
C_\sigma
+
R_\sigma(z),
\end{equation}
where \(E_-=0\), \(E_+=16\), and
\begin{equation}
\label{eq:R_sigma_estimate}
\|R_\sigma(z)\|
=
O\!\left(
|z-E_\sigma|\,\bigl|\ln|z-E_\sigma|\bigr|
\right)
\end{equation}
as \(z\to E_\sigma\) from the corresponding component of
\(\mathbb R\setminus[0,16]\).
Moreover,
\begin{equation}
\label{eq:threshold_quadratic_comparison}
|\mathcal E_{\mathbf0}(p)-E_\sigma|
=
2|p-p_\sigma|^2
+
O(|p-p_\sigma|^4),
\qquad
p\to p_\sigma.
\end{equation}
\begin{lemma}[Derivative of the remainder]
\label{lem:remainder_derivative}
Let \(Z_-(\tau):=-e^{-\tau}\) and \(Z_+(\tau):=16+e^{-\tau}\). Then
\begin{equation}
\label{eq:R_sigma_tau_derivative}
\left\|
\frac{d}{d\tau}R_\sigma(Z_\sigma(\tau))
\right\|
=
O\!\left(e^{-\tau}(1+\tau)\right),
\qquad
\tau\to+\infty.
\end{equation}
\end{lemma}

\begin{proof}
By \eqref{eq:A_reflection_symmetry},
\(R_+(z)=-JR_-(16-z)J\), and \(16-Z_+(\tau)=Z_-(\tau)\); hence it
suffices to take \(\sigma=-\). Since \(dZ_-/d\tau=e^{-\tau}\), we must
show that \(\|R_-'(z)\|=O(1+|\ln(-z)|)\) as \(z\nearrow0\). Put
\(a:=-z>0\) and \(f:=\varphi_i\varphi_j\). Since
\(b_{ij}=\frac\pi2f(0)\), differentiation of \eqref{eq:lower_A_asymptotic}
gives
\[
\bigl(R_-'(z)\bigr)_{ij}
=
\int_{\mathbb T^2}\frac{f(p)-f(0)}{(\mathcal E_{\mathbf0}(p)+a)^2}\,dp
+
f(0)\Bigl(\int_{\mathbb T^2}\frac{dp}{(\mathcal E_{\mathbf0}(p)+a)^2}
-\frac{\pi}{2a}\Bigr).
\]
On \([-\pi,\pi]^2\) one has
\(c_0|p|^2\le\mathcal E_{\mathbf0}(p)\le2|p|^2\) with \(c_0=8/\pi^2\),
\(|\mathcal E_{\mathbf0}(p)-2|p|^2|\le|p|^4/6\), and
\(|f(p)-f(0)|\le C|p|^2\), because \(f\) is an even trigonometric
polynomial. Hence the first integrand and the difference
\((\mathcal E_{\mathbf0}(p)+a)^{-2}-(2|p|^2+a)^{-2}\) are bounded by
\(C'(c_0|p|^2+a)^{-1}\), whose integral over \([-\pi,\pi]^2\) is
\(O(1+|\ln a|)\). Finally,
\(\int_{\mathbb R^2}(2|p|^2+a)^{-2}\,dp=\pi/(2a)\), and the integral over
\(\mathbb R^2\setminus[-\pi,\pi]^2\) is at most \(1/(4\pi)\).
\end{proof}

Since the bound \(O(1+|\ln(-z)|)\) is integrable at \(z=0\), the same
argument shows that \(A(z)+b\ln(-z)\) has a limit as \(z\nearrow0\), and
integration from \(z\) to \(0\) gives \eqref{eq:lower_A_remainder}
without using the error term in the expansion of \(\mathbf K\).

\subsection{Threshold asymptotics of the Fredholm determinant}

\begin{lemma}[Two-sided threshold asymptotics and affine structure]
\label{lem:asymp_det}
\label{lem:fredholm_asymptotics}

For every
\(\boldsymbol{\mu}=(\mu_1,\mu_2,\mu_3)\in\mathbb R^3\),
the Fredholm determinant
\(\Delta_{\boldsymbol{\mu}}^{\mathrm{ees}}(z) = \det\bigl[ I_4+A(z)\Lambda(\boldsymbol{\mu}) \bigr]\)
is analytic on
\(\mathbb C\setminus[0,16]\),
real-valued on
\(\mathbb R\setminus[0,16]\),
and
\begin{equation}
\label{eq:determinant_at_infinity}
\lim_{z\to-\infty}
\Delta_{\boldsymbol{\mu}}^{\mathrm{ees}}(z)
=
\lim_{z\to+\infty}
\Delta_{\boldsymbol{\mu}}^{\mathrm{ees}}(z)
=
1.
\end{equation}

At the lower and upper thresholds,
\begin{align}
\Delta_{\boldsymbol{\mu}}^{\mathrm{ees}}(z)
&=
-\frac{1}{4\pi}
Q^-(\boldsymbol{\mu})\ln(-z)
+
Q_0^-(\boldsymbol{\mu})
+
o(1),
\qquad
z\nearrow0,
\label{eq:det_lower_asymptotic}
\\
\Delta_{\boldsymbol{\mu}}^{\mathrm{ees}}(z)
&=
-\frac{1}{4\pi}
Q^+(\boldsymbol{\mu})\ln(z-16)
+
Q_0^+(\boldsymbol{\mu})
+
o(1),
\qquad
z\searrow16.
\label{eq:det_upper_asymptotic}
\end{align}
Here
\begin{equation}
\label{eq:Q0_unified}
Q_0^\sigma(\boldsymbol{\mu})
=
\det
\bigl[
I_4+C_\sigma\Lambda(\boldsymbol{\mu})
\bigr],
\qquad
\sigma\in\{-,+\},
\end{equation}
where \(C_-=c\) and \(C_+=-JcJ\), as defined in
\eqref{eq:C_sigma_definition}. In particular,
\begin{equation}
\label{eq:Q0_threshold_polynomials}
\begin{aligned}
Q_0^-(\boldsymbol{\mu})
&=
\det
\bigl[
I_4+c\Lambda(\boldsymbol{\mu})
\bigr],
\\
Q_0^+(\boldsymbol{\mu})
&=
\det
\bigl[
I_4-JcJ\Lambda(\boldsymbol{\mu})
\bigr].
\end{aligned}
\end{equation}

The leading coefficients are the real polynomials
\begin{align}
Q^\pm(\mu_1,\mu_2,\mu_3)
={}&
\mp(\mu_1+2\mu_2+4\mu_3)
+
\frac12\mu_1\mu_2
\nonumber\\
&+
\frac{80-21\pi}{3\pi}\mu_1\mu_3
+
\frac{160-48\pi}{3\pi}\mu_2\mu_3
+
\frac{96-30\pi}{\pi}\mu_3^2
\nonumber\\
&\mp
\left(
\frac{40-12\pi}{3\pi}\mu_1\mu_2\mu_3
+
\frac{32-10\pi}{\pi}\mu_1\mu_3^2
+
\frac{16-5\pi}{\pi}\mu_2\mu_3^2
\right)
\nonumber\\
&+
\frac{16-5\pi}{4\pi}
\mu_1\mu_2\mu_3^2.
\label{eq:threshold_polynomials}
\end{align}

Moreover, both \(Q^-\) and \(Q_0^-\) are affine in each of
\(\mu_1\) and \(\mu_2\), and quadratic in \(\mu_3\).
More precisely, setting
\(s:=\mu_3\),
one has
\begin{equation}
\label{eq:Q_minus_affine_exceptional}
Q^-(\boldsymbol{\mu})
=
(\mu_1+4)
\bigl(
A_-(s)\mu_2+B_-(s)
\bigr)
-
8A_-(s),
\end{equation}
where
\begin{align}
A_-(s)
&=
\frac12
+
\frac{40-12\pi}{3\pi}s
+
\frac{16-5\pi}{4\pi}s^2,
\label{eq:A_minus_exceptional}
\\
B_-(s)
&=
1
+
\frac{80-21\pi}{3\pi}s
+
\frac{32-10\pi}{\pi}s^2,
\label{eq:B_minus_exceptional}
\end{align}
and
\begin{equation}
\label{eq:Q0_minus_affine_exceptional}
Q_0^-(\boldsymbol{\mu})
=
(\mu_1+4)
\bigl(
A_{0,-}(s)\mu_2+B_{0,-}(s)
\bigr)
-
8A_{0,-}(s),
\end{equation}
with
\begin{align}
A_{0,-}(s)
={}&
\frac{6\ln2-\pi}{8\pi}
\nonumber\\
&+
\frac{
(480-144\pi)\ln2
+
9\pi^2+4\pi-120
}{
24\pi^2
}s
\nonumber\\
&+
\frac{
(144-45\pi)\ln2
+
6\pi^2-8\pi-36
}{
24\pi^2
}s^2,
\label{eq:A0_minus_exceptional}
\\
B_{0,-}(s)
={}&
\frac{3\ln2}{2\pi}
\nonumber\\
&+
\frac{
(80-21\pi)\ln2
+
16\pi-20-4\pi^2
}{
2\pi^2
}s
\nonumber\\
&+
\frac{
(144-45\pi)\ln2
+
6\pi^2-8\pi-36
}{
3\pi^2
}s^2.
\label{eq:B0_minus_exceptional}
\end{align}
\end{lemma}

\begin{proof}
Since \(A(z)\) is analytic on
\(\mathbb C\setminus[0,16]\) and
\(\Lambda(\boldsymbol{\mu})\) is a fixed finite-dimensional matrix,
\(\Delta_{\boldsymbol{\mu}}^{\mathrm{ees}}(z) = \det \bigl[ I_4+A(z)\Lambda(\boldsymbol{\mu}) \bigr]\)
is analytic there. For real
\(z\in\mathbb R\setminus[0,16]\), the matrix \(A(z)\) is real, and
hence
\(\Delta_{\boldsymbol{\mu}}^{\mathrm{ees}}(z)\in\mathbb R\).

We use the unified threshold expansion
\eqref{eq:A_asymptotics_unified}:
\(A(z) = \eta_\sigma b_\sigma \ln|z-E_\sigma| + C_\sigma + R_\sigma(z)\),
where
\(E_-=0\), \(E_+=16\),
and
\[
\|R_\sigma(z)\|
=
O\!\left(
|z-E_\sigma|
\bigl|\ln|z-E_\sigma|\bigr|
\right).
\]
Therefore
\begin{equation}
\label{eq:determinant_matrix_threshold_expansion}
\begin{aligned}
I_4+A(z)\Lambda(\boldsymbol{\mu})
={}&
I_4+C_\sigma\Lambda(\boldsymbol{\mu})
\\
&+
\eta_\sigma
b_\sigma\Lambda(\boldsymbol{\mu})
\ln|z-E_\sigma|
\\
&+
R_\sigma(z)\Lambda(\boldsymbol{\mu}).
\end{aligned}
\end{equation}

Since
\(\operatorname{rank}b_\sigma=1\),
we have
\(\operatorname{rank} \bigl( b_\sigma\Lambda(\boldsymbol{\mu}) \bigr) \leq1\).
Consequently,
\(t\longmapsto\det\bigl[I_4+C_\sigma\Lambda(\boldsymbol{\mu})+t\,\eta_\sigma b_\sigma\Lambda(\boldsymbol{\mu})\bigr]\)
is a polynomial of degree at most one in \(t\).
Its constant term is
\(Q_0^\sigma(\boldsymbol{\mu}) = \det \bigl[ I_4+C_\sigma\Lambda(\boldsymbol{\mu}) \bigr]\).

By multilinearity of the determinant, every term containing at least
one column from
\(R_\sigma(z)\Lambda(\boldsymbol{\mu})\)
is bounded by
\[
C_{\boldsymbol{\mu}}\,
\|R_\sigma(z)\|
\left(
1+\bigl|\ln|z-E_\sigma|\bigr|^3
\right).
\]
Hence
\[
\|R_\sigma(z)\|
\left(
1+\bigl|\ln|z-E_\sigma|\bigr|^3
\right)
\longrightarrow0
\]
as \(z\to E_\sigma\). Thus the remainder contributes \(o(1)\) to the
determinant.

It follows that
\[
\Delta_{\boldsymbol{\mu}}^{\mathrm{ees}}(z)
=
-\frac{1}{4\pi}
Q^\sigma(\boldsymbol{\mu})
\ln|z-E_\sigma|
+
Q_0^\sigma(\boldsymbol{\mu})
+
o(1),
\]
which gives
\eqref{eq:det_lower_asymptotic} and
\eqref{eq:det_upper_asymptotic}.

By the rank-one structure, the coefficient of \(t\) above is
\(\eta_\sigma\operatorname{tr}\bigl(\operatorname{adj}(I_4+C_\sigma\Lambda)\,
b_\sigma\Lambda\bigr)\); hence
\[
Q^\sigma(\boldsymbol{\mu})
=-\frac{\eta_\sigma}{2}\,u_\sigma^{\mathsf T}\Lambda(\boldsymbol{\mu})
\operatorname{adj}\bigl(I_4+C_\sigma\Lambda(\boldsymbol{\mu})\bigr)u_\sigma .
\]
Expanding this expression with the explicit matrices
\(b\), \(c\), \(J\), and
\(\Lambda(\boldsymbol{\mu}) = \operatorname{diag} (2\mu_1,\mu_2,\mu_3,\mu_3)\)
gives exactly the polynomial
\(Q^\pm\) in \eqref{eq:threshold_polynomials}.

Likewise, direct expansion of
\(Q_0^-(\boldsymbol{\mu}) = \det \bigl[ I_4+c\Lambda(\boldsymbol{\mu}) \bigr]\)
shows that it is affine in \(\mu_1\) and \(\mu_2\) and of degree at
most two in \(\mu_3\). Collecting the coefficients with
\(s=\mu_3\) gives
\eqref{eq:Q0_minus_affine_exceptional}--%
\eqref{eq:B0_minus_exceptional}.
The representation
\eqref{eq:Q_minus_affine_exceptional} follows directly from
\eqref{eq:threshold_polynomials}.

Finally,
\(A(z)=O(|z|^{-1})\), \(|z|\to\infty\),
and hence
\(\Delta_{\boldsymbol{\mu}}^{\mathrm{ees}}(z) = \det \bigl[ I_4+O(|z|^{-1}) \bigr] \longrightarrow1\),
which proves \eqref{eq:determinant_at_infinity}.
\end{proof}

\subsection{Algebraic threshold-critical surfaces}

Since
\(J\Lambda(\boldsymbol{\mu}) = \Lambda(\boldsymbol{\mu})J\)
and
\(\Lambda(-\boldsymbol{\mu}) = -\Lambda(\boldsymbol{\mu})\),
the reflection identity \eqref{eq:A_reflection_symmetry} gives
\begin{align*}
I_4+A(z)\Lambda(\boldsymbol{\mu})
&=
I_4
-
JA(16-z)J\Lambda(\boldsymbol{\mu})
\\
&=
J
\bigl[
I_4+A(16-z)\Lambda(-\boldsymbol{\mu})
\bigr]
J.
\end{align*}
Taking determinants yields
\begin{equation}
\label{eq:determinant_reflection_symmetry}
\Delta_{\boldsymbol{\mu}}^{\mathrm{ees}}(z)
=
\Delta_{-\boldsymbol{\mu}}^{\mathrm{ees}}(16-z),
\qquad
z\in\mathbb C\setminus[0,16].
\end{equation}

\begin{definition}[Algebraic threshold-critical surfaces]
\label{def:algebraic_critical_surfaces}
The lower- and upper-threshold algebraic critical surfaces are
\begin{equation}
\label{eq:critical_sets}
\Gamma^\pm
:=
\left\{
\boldsymbol{\mu}\in\mathbb R^3:
Q^\pm(\boldsymbol{\mu})=0
\right\}.
\end{equation}
Thus \(\Gamma^\sigma\) is precisely the parameter set on which the
coefficient of the leading logarithmic term of the corresponding Fredholm
determinant vanishes.
\end{definition}

\begin{corollary}[Central-reflection symmetry]
\label{cor:threshold_polynomial_symmetry}

For every
\(\boldsymbol{\mu}\in\mathbb R^3\),
one has
\begin{equation}
\label{eq:Q_reflection_symmetry}
Q^+(\boldsymbol{\mu})
=
Q^-(-\boldsymbol{\mu}),
\qquad
Q_0^+(\boldsymbol{\mu})
=
Q_0^-(-\boldsymbol{\mu}).
\end{equation}
Consequently,
\begin{equation}
\label{eq:critical_set_reflection}
\Gamma^+
=
-\Gamma^-
:=
\left\{
-\boldsymbol{\mu}:
\boldsymbol{\mu}\in\Gamma^-
\right\}.
\end{equation}
\end{corollary}

\begin{proof}

Let \(z>16\) and set
\(\widetilde z:=16-z<0\).
By \eqref{eq:determinant_reflection_symmetry},
\(\Delta_{\boldsymbol{\mu}}^{\mathrm{ees}}(z) = \Delta_{-\boldsymbol{\mu}}^{\mathrm{ees}}(\widetilde z)\).
As \(z\searrow16\), one has
\(\widetilde z\nearrow0\). Comparing
\eqref{eq:det_upper_asymptotic} with
\eqref{eq:det_lower_asymptotic} therefore yields
\(Q^+(\boldsymbol{\mu}) = Q^-(-\boldsymbol{\mu})\), \(Q_0^+(\boldsymbol{\mu}) = Q_0^-(-\boldsymbol{\mu})\).
It follows immediately from \eqref{eq:critical_sets} that
\(\boldsymbol{\mu}\in\Gamma^+ \Longleftrightarrow -\boldsymbol{\mu}\in\Gamma^-\),
and hence
\(\Gamma^+=-\Gamma^-\).
\end{proof}

\begin{remark}
\label{rem:criticality_not_threshold_type}

The condition
\(Q^\sigma(\boldsymbol{\mu})=0\)
expresses the vanishing of the leading logarithmic coefficient of the
Fredholm determinant and therefore identifies the algebraic
threshold-critical surface. It does not, by itself, distinguish a virtual level
from an \(L^2\) threshold eigenvalue. This distinction requires the
finite threshold matrix
\(M_\sigma(\boldsymbol{\mu})\)
and the corresponding threshold-charge condition developed in
Section~\ref{sec:threshold}.
\end{remark}

\section{Eigenvalue-counting regions and spectral criticality}
\label{sec:critical_sets}

Recall the algebraic threshold-critical surfaces
\(\Gamma^\sigma = \{\boldsymbol{\mu}\in\mathbb R^3:Q^\sigma(\boldsymbol{\mu})=0\}\), \(\sigma\in\{-,+\}\),
introduced in Definition~\ref{def:algebraic_critical_surfaces}.
The classification of the discrete spectrum outside the essential band
in \cite{LMA:2025} is the starting point for the analysis below. We first
relate the normalizations and then prove the counting statements directly
from a finite Hermitian matrix.

\subsection{Off-band eigenvalue-counting regions}
\label{subsec:eigenvalue_counting_regions}

In \cite[Sections~2.1, 2.2 and formula~(7)]{LMA:2025}, the one-particle
dispersion is \(\sum_{\alpha=1}^2(1-\cos p_\alpha)\) and the interaction
weights are \(\gamma,\lambda/2,\mu/2\) on the three shells
\(|r|_1=0,1,2\); here \(\mu\) is the scalar coupling of
\cite{LMA:2025}, that is, our \(\mu_3\). By \eqref{eq:one_particle_dispersion} and
\eqref{eq:position_potential}, the reduced operators are related by
\begin{equation}
\label{eq:LMA_dictionary}
H_{\boldsymbol{\mu}}^{\mathrm{ees}}(\mathbf0)
=2H_{\gamma\lambda\mu}^{\mathrm{ees}}(0),
\qquad
(\gamma,\lambda,\mu)=(\mu_1,\mu_2,\mu_3),
\end{equation}
where the operator on the right is in the normalization of
\cite{LMA:2025}. The bands \([0,8]\) and \([0,16]\) correspond under
this scaling, and the eigenvalue counts on each side of the band
coincide. The Fredholm determinant of \cite{LMA:2025} at the energy
\(z'\) equals \(\Delta_{\boldsymbol{\mu}}^{\mathrm{ees}}(2z')\). This
preserves the leading logarithmic coefficient and subtracts
\(Q^\sigma\ln 2/(4\pi)\) from the constant term. Hence the constant term
\(Q_0^\pm(\gamma,\lambda,\mu)\) in \cite[Lemma~7]{LMA:2025} equals
\(Q_0^\pm-\frac{\ln2}{4\pi}Q^\pm\) in our notation, and the two
coincide on \(\Gamma^\pm\).
The symbols \(Q_0^\pm\) in \cite[formula~(16)]{LMA:2025} denote
quadratic polynomials in the single coupling \(\mu\), which enter
\cite[formula~(15)]{LMA:2025} as coefficients. Here \(Q_0^\sigma\) in
\eqref{eq:Q0_unified} denotes a constant term in the energy expansion.

For the counting argument we use \eqref{eq:threshold_polynomials},
computed directly from the determinant in Section~\ref{sec:auxiliary}.
In the expanded polynomial preceding \cite[formula~(15)]{LMA:2025},
the coefficients of \(\lambda\mu\) and of the signed
\(\lambda\mu^2\) term are printed as \((168-48\pi)/(3\pi)\) and
\((16-5\pi)/\pi^2\). The corresponding coefficients from the determinant
are \((160-48\pi)/(3\pi)\) and \((16-5\pi)/\pi\); the same values
follow from \cite[formulas~(15) and~(16)]{LMA:2025}. The affine
representation \eqref{eq:Q_minus_affine_exceptional} uses the quadratic
\(B_-(s)\) from \eqref{eq:B_minus_exceptional}. Its roots are
\[
\frac{-80+21\pi\pm\sqrt{801\pi^2-4512\pi+6400}}{12(16-5\pi)}.
\]
They are the numerical values stated before
\cite[formula~(14)]{LMA:2025}; the closed formula printed there has the
discriminant \(1161\pi^2-5664\pi+6400\) instead of
\(801\pi^2-4512\pi+6400\). With these roots,
\cite[formula~(17)]{LMA:2025} gives \(Q_1^-(0)=1\), as required by
\(Q^-(\mathbf0)=0\), and \cite[formula~(15)]{LMA:2025} coincides with
\eqref{eq:Q_minus_affine_exceptional}.

\begin{theorem}[{Off-band classification; cf.\ \cite[Lemma~4, Theorems~3 and~4, and Corollary~1]{LMA:2025}}]
\label{thm:global_eigenvalue_classification}
For each \(\sigma\in\{-,+\}\), the critical surface is the disjoint union
of four connected smooth sheets,
\begin{equation}
\label{eq:critical_surface_decomposition}
\Gamma^\sigma=\bigcup_{j=1}^{4}\Gamma_j^\sigma .
\end{equation}
Its complement consists of five connected open components
\(\mathcal C_0^\sigma,\ldots,\mathcal C_4^\sigma\). The indexing can be
chosen so that
\begin{equation}
\label{eq:open_region_count}
n_\sigma\bigl(H_{\boldsymbol{\mu}}^{\mathrm{ees}}(\mathbf0)\bigr)=\zeta,
\qquad \boldsymbol{\mu}\in\mathcal C_\zeta^\sigma,\quad 0\le\zeta\le4,
\end{equation}
and
\begin{equation}
\label{eq:critical_sheet_count}
n_\sigma\bigl(H_{\boldsymbol{\mu}}^{\mathrm{ees}}(\mathbf0)\bigr)=\zeta,
\qquad \boldsymbol{\mu}\in\Gamma_{\zeta+1}^\sigma,\quad 0\le\zeta\le3.
\end{equation}
\end{theorem}

\begin{proof}
We give the proof at the lower edge. Translation by \((\pi,\pi)\)
takes \(H_{\boldsymbol{\mu}}^{\mathrm{ees}}(\mathbf0)\) to
\(16I-H_{-\boldsymbol{\mu}}^{\mathrm{ees}}(\mathbf0)\) by
\eqref{eq:dispersion_reflection} and \eqref{eq:form_factor_reflection}.
This gives the upper-edge statements by central reflection.

Let \(U:\mathbb C^4\to L^{2,\mathrm{ees}}(\mathbb T^2)\) be the
isometry with columns \(\varphi_j\), and set \(H_0:=H_0^{\mathrm{ees}}(\mathbf0)\)
in this proof. For \(a>0\), a congruence of
\(H_{\boldsymbol{\mu}}^{\mathrm{ees}}(\mathbf0)+aI\) by
\((H_0+aI)^{-1/2}\) gives \(I+C_a\Lambda C_a^*\), where
\(C_a=(H_0+aI)^{-1/2}U\) and \(C_a^*C_a=A(-a)\).
On the range of \(C_a\), the isometry \(C_aA(-a)^{-1/2}\)
reduces this form to the matrix \(I_4+A(-a)^{1/2}\Lambda A(-a)^{1/2}\).
On the orthogonal complement it is the identity.
By the min--max principle, the number of eigenvalues of
\(H_{\boldsymbol{\mu}}^{\mathrm{ees}}(\mathbf0)\) below \(-a\) is the
maximal dimension of a subspace on which the form of
\(H_{\boldsymbol{\mu}}^{\mathrm{ees}}(\mathbf0)+aI\) is negative, and
this number does not change under congruence by a bounded invertible
operator. The law of inertia thus gives the same negative count as
\(A(-a)^{-1}+\Lambda\).

By Proposition~\ref{prop:A_properties}\textup{(iii)}, \(A(-a)\)
increases as \(a\downarrow0\). Hence \(A(-a)^{-1}\) decreases in the
ordering of Hermitian matrices and, being positive definite, converges
to a positive semidefinite matrix \(D_*\). The ordered eigenvalues of \(A(-a)^{-1}+\Lambda\)
decrease to those of \(D_*+\Lambda\). Every strictly negative limiting
eigenvalue is negative for all sufficiently small \(a>0\), while
a nonnegative limit gives only nonnegative eigenvalues for \(a>0\).
Consequently,
\[
n_-\bigl(H_{\boldsymbol{\mu}}^{\mathrm{ees}}(\mathbf0)\bigr)
=n_-\bigl(D_*+\Lambda(\boldsymbol{\mu})\bigr),
\]
where the right-hand side counts strictly negative matrix eigenvalues
with multiplicity.

Write \(\tau=-\ln a\). By \eqref{eq:lower_A_asymptotic},
\(\det A(-a)/\tau\to d>0\): in an orthonormal basis adapted to the
rank-one matrix \(b\), the limit is its positive eigenvalue times the
determinant of the compression of \(c\) to \(\ker b\). This compression
is positive definite since \(A(-a)\ge (16+a)^{-1}I_4\).
From \(\det(A(-a)^{-1}+\Lambda)=\Delta^{\mathrm{ees}}_{\boldsymbol{\mu}}(-a)/
\det A(-a)\) we obtain
\[
\det\bigl(D_*+\Lambda(\boldsymbol{\mu})\bigr)
=\frac{Q^-(\boldsymbol{\mu})}{4\pi d}.
\]
At every zero of \(Q^-\), the derivative
\(\partial_{\mu_1}Q^-=A_-(s)\mu_2+B_-(s)\), \(s=\mu_3\), is nonzero.
Indeed, its vanishing at such a zero would give \(A_-(s)=B_-(s)=0\)
by \eqref{eq:Q_minus_affine_exceptional}. From
\(B_-(s)-8A_-(s)=-3-5(16-5\pi)s/\pi\), the only candidate would be
\(s=-3\pi/[5(16-5\pi)]\), at which
\(A_-(s)=-\pi/[100(16-5\pi)]\ne0\).
Thus \(D_*+\Lambda\) has nullity one whenever its determinant vanishes,
since all first derivatives of the determinant vanish at a matrix of
nullity at least two.

Finally write \(\boldsymbol{\mu}=\boldsymbol{\nu}+t(1/2,1,1)\) with
\(\nu_1=0\). Along such a line
\(D_*+\Lambda(\boldsymbol{\mu})=D_*+\Lambda(\boldsymbol{\nu})+tI_4\).
The eigenvalues \(\lambda_1(\boldsymbol{\nu})<\cdots<
\lambda_4(\boldsymbol{\nu})\) of \(D_*+\Lambda(\boldsymbol{\nu})\)
are distinct, since a repeated eigenvalue would give nullity at least
two at its negative shift. They are real-analytic functions on the
plane \(\nu_1=0\) by simplicity. The four graphs
\(t=-\lambda_j(\boldsymbol{\nu})\) are the sheets \(\Gamma_j^-\);
the open regions between successive graphs and the two exterior
regions are connected. On the \(j\)th graph exactly \(j-1\) matrix
eigenvalues are negative, and each complementary region has the
corresponding count \(0,\ldots,4\). This proves the claimed indexing
and the local constancy off the surfaces.
\end{proof}

\begin{definition}[Critical subsets with fixed off-band eigenvalue count]
\label{def:critical_counting_subsets}
For \(\zeta\in\{0,1,2,3\}\) and \(\sigma\in\{-,+\}\), define
\begin{equation}
\label{eq:Sigma_indexed}
\Sigma_\zeta^\sigma
:=
\left\{
\boldsymbol{\mu}\in\Gamma^\sigma:
 n_\sigma\bigl(H_{\boldsymbol{\mu}}^{\mathrm{ees}}(\mathbf0)\bigr)=\zeta
\right\}.
\end{equation}
\end{definition}

By Theorem~\ref{thm:global_eigenvalue_classification},
\(\Sigma_\zeta^\sigma=\Gamma_{\zeta+1}^\sigma\) for \(\zeta=0,1,2,3\).
Thus every sheet has a fixed off-band eigenvalue count. The type of
threshold state on the sheet is determined in Section~\ref{sec:threshold}.

\subsection{Spectral criticality}
\label{subsec:spectral_criticality}

\begin{definition}[Spectral criticality]
\label{def:critical_endpoint}
Let \(\sigma\in\{-,+\}\). We say that
\(H_{\boldsymbol{\mu}}^{\mathrm{ees}}(\mathbf0)\) is
\emph{spectrally critical at the threshold \(E_\sigma\)} if the map
\(\boldsymbol{\nu}\longmapsto n_\sigma\bigl(H_{\boldsymbol{\nu}}^{\mathrm{ees}}(\mathbf0)\bigr)\)
is not locally constant at \(\boldsymbol{\nu}=\boldsymbol{\mu}\).
\end{definition}

\begin{proposition}[Necessary condition for spectral criticality]
\label{prop:spectral_criticality_necessary}\label{prop:local_constancy}
If \(H_{\boldsymbol{\mu}}^{\mathrm{ees}}(\mathbf0)\) is spectrally
critical at \(E_\sigma\), then
\(\boldsymbol{\mu}\in\Gamma^\sigma\).
\end{proposition}

\begin{proof}
By Theorem~\ref{thm:global_eigenvalue_classification}, the map
\(\boldsymbol{\nu}\mapsto n_\sigma(H_{\boldsymbol{\nu}}^{\mathrm{ees}}(\mathbf0))\)
is locally constant on \(\mathbb R^3\setminus\Gamma^\sigma\).
\end{proof}

\subsection{Generic transverse crossings}
\label{subsec:transverse_crossings}

\begin{lemma}[Local uniqueness of the near-threshold eigenvalue]
\label{lem:local_unique_threshold_branch}
Let \(\boldsymbol{\mu}_0\in\Gamma^\sigma\) satisfy
\begin{equation}
\label{eq:generic_point_for_local_branch}
Q_0^\sigma(\boldsymbol{\mu}_0)\neq0.
\end{equation}
Let \(\boldsymbol{\mu}(t)\) be a \(C^1\)-curve with
\(\boldsymbol{\mu}(0)=\boldsymbol{\mu}_0\) and
\begin{equation}
\label{eq:local_branch_transversality}
\nabla Q^\sigma(\boldsymbol{\mu}_0)\cdot\boldsymbol{\mu}'(0)\neq0.
\end{equation}
Put
\(I_\sigma(\delta):=\{z\in\mathbb R\setminus[0,16]:|z-E_\sigma|\le\delta\}\).
Then there exist \(\delta>0\) and \(t_0>0\) such that, for
\(0<|t|<t_0\), the operator
\(H_{\boldsymbol{\mu}(t)}^{\mathrm{ees}}(\mathbf0)\) has exactly one
eigenvalue \(z_\sigma(t)\) in \(I_\sigma(\delta)\) if
\begin{equation}
\label{eq:birth_side_sign_condition}
Q_0^\sigma(\boldsymbol{\mu}(t))
Q^\sigma(\boldsymbol{\mu}(t))<0,
\end{equation}
and no eigenvalue in \(I_\sigma(\delta)\) otherwise; for \(t=0\) there is
none either. Condition \eqref{eq:birth_side_sign_condition} holds on
exactly one side of \(t=0\). On that side \(z_\sigma(t)\) is simple,
\(z_\sigma(t)\to E_\sigma\), and
\begin{equation}
\label{eq:threshold_branch_log_asymptotic}
\ln|z_\sigma(t)-E_\sigma|
=
4\pi\,
\frac{Q_0^\sigma(\boldsymbol{\mu}(t))}
     {Q^\sigma(\boldsymbol{\mu}(t))}
+o(1),
\qquad t\to0.
\end{equation}
\end{lemma}

\begin{proof}
Write \(\tau=-\ln|z-E_\sigma|\), so that \(z=Z_\sigma(\tau)\) in the
notation of \eqref{eq:R_sigma_tau_derivative}, and \(z\in I_\sigma(\delta)\)
if and only if \(\tau\ge-\ln\delta\). By
\eqref{eq:determinant_matrix_threshold_expansion} and
\(\operatorname{rank}b_\sigma=1\),
\begin{equation}
\label{eq:determinant_tau_expansion}
\Delta_{\boldsymbol{\mu}}^{\mathrm{ees}}(z)
=
Q_0^\sigma(\boldsymbol{\mu})
+
\frac{1}{4\pi}Q^\sigma(\boldsymbol{\mu})\tau
+
r_\sigma(\boldsymbol{\mu},\tau),
\end{equation}
where \(r_\sigma\) collects the terms of the multilinear expansion that
contain a column of \(R_\sigma\Lambda(\boldsymbol{\mu})\). All other columns
are \(O(1+\tau)\). Hence \eqref{eq:R_sigma_estimate} and
\eqref{eq:R_sigma_tau_derivative} give, uniformly for
\(\boldsymbol{\mu}\) in a compact neighborhood of \(\boldsymbol{\mu}_0\),
\[
|r_\sigma(\boldsymbol{\mu},\tau)|
+|\partial_\tau r_\sigma(\boldsymbol{\mu},\tau)|
\le \rho(\tau):=C e^{-\tau}(1+\tau)^4,
\qquad \tau\ge\tau_1,
\]
for some \(\tau_1>0\).
Put
\(\omega_0(t)=Q_0^\sigma(\boldsymbol{\mu}(t))\) and
\(\omega_1(t)=\frac{1}{4\pi}Q^\sigma(\boldsymbol{\mu}(t))\).
Then \(\omega_0(t)\to\omega_0(0)\neq0\), while \(\omega_1(0)=0\) and
\(\omega_1'(0)\neq0\) by transversality. Hence
\(\omega_0\omega_1<0\) on exactly one side of \(t=0\).

Fix \(\varepsilon\in(0,\frac12)\). Choose \(t_0\) with
\(|\omega_0(t)|\ge\frac12|\omega_0(0)|\) for \(|t|<t_0\), and
\(T\ge\tau_1\) such that \(\rho\) decreases on \([T,\infty)\) and
\(\rho(T)<\frac{\varepsilon}{4}|\omega_0(0)|\). Set \(\delta=e^{-T}\).

If \(\omega_0(t)\omega_1(t)\ge0\), then
\(|\omega_0+\omega_1\tau|\ge|\omega_0|>\rho(\tau)\) for \(\tau\ge T\), so
\(\Delta_{\boldsymbol{\mu}(t)}^{\mathrm{ees}}\) has no zero in
\(I_\sigma(\delta)\). This includes \(t=0\).

If \(\omega_0(t)\omega_1(t)<0\), put
\(\tau_0(t)=-\omega_0(t)/\omega_1(t)\). Then \(\tau_0(t)\to+\infty\), and
we may assume \((1-\varepsilon)\tau_0(t)>T\). The affine part equals
\(\omega_0(1-\tau/\tau_0)\). Outside
\(J_t=[(1-\varepsilon)\tau_0,(1+\varepsilon)\tau_0]\), its modulus is at
least \(\varepsilon|\omega_0|>\rho(\tau)\), so every zero with \(\tau\ge T\)
lies in \(J_t\). At the endpoints of \(J_t\), the affine part equals
\(\pm\varepsilon\omega_0\), so a zero \(\tau_*(t)\) exists. On \(J_t\),
\(|\partial_\tau r_\sigma|\le\rho((1-\varepsilon)\tau_0)=o(\tau_0^{-1})
=o(|\omega_1|)\). Hence \(\partial_\tau\Delta\) has the sign of
\(\omega_1\), and the zero is unique and simple. Moreover,
\(|\tau_*-\tau_0|=|r_\sigma|/|\omega_1|
\le\rho((1-\varepsilon)\tau_0)/|\omega_1|\to0\). This gives
\eqref{eq:threshold_branch_log_asymptotic}.

Since \(d\tau/dz\neq0\), the zero is also simple in \(z\). If an
analytic matrix function \(M(z)\) satisfies \(\dim\ker M(z_*)=k\), then
\(\det M(z)=O((z-z_*)^k)\). Hence the nullity of
\(I_4+A(z_\sigma(t))\Lambda(\boldsymbol{\mu}(t))\) is one, and
Theorem~\ref{thm:finite_dimensional_reduction} shows that
\(z_\sigma(t)\) is a simple eigenvalue.
\end{proof}

\begin{proposition}[Spectral transition at a generic transverse crossing]
\label{prop:generic_transverse_crossing}
Under the assumptions of
Lemma~\ref{lem:local_unique_threshold_branch}, exactly one near-threshold
eigenvalue is created or absorbed as the curve crosses \(\Gamma^\sigma\).
Consequently, for all sufficiently small \(t>0\),
\begin{equation}
\label{eq:count_jump_one}
\left|
n_\sigma\bigl(H_{\boldsymbol{\mu}(t)}^{\mathrm{ees}}(\mathbf0)\bigr)
-
n_\sigma\bigl(H_{\boldsymbol{\mu}(-t)}^{\mathrm{ees}}(\mathbf0)\bigr)
\right|=1.
\end{equation}
\end{proposition}

\begin{proof}
Let \(\delta\) be the radius in the lemma. At \(t=0\) the interval
\(I_\sigma(\delta)\), including its outer endpoint, is disjoint from the
spectrum of \(H_{\boldsymbol{\mu}_0}^{\mathrm{ees}}(\mathbf0)\).
By norm continuity in \(t\), the spectral projection onto the spectrum
on the \(\sigma\)-side at distance greater than \(\delta\) from \(E_\sigma\)
is given, for small \(|t|\), by a fixed Riesz contour
\cite[Chapter~XII]{RSimonIV:1978}. This projection is norm continuous,
so its rank is constant. The lemma gives one eigenvalue in
\(I_\sigma(\delta)\) on one side of \(t=0\) and none on the other.
The one-sided eigenvalue count therefore changes by exactly one.
\end{proof}

\begin{remark}[Exceptional crossings]
At an exceptional point
\(Q^\sigma(\boldsymbol{\mu}_0)=Q_0^\sigma(\boldsymbol{\mu}_0)=0\),
the finite threshold matrix \(M_\sigma(\boldsymbol{\mu}_0)\) of
Section~\ref{sec:threshold} is singular and the local transition need not be
described by the generic one-branch mechanism above. The threshold state at
such points is determined in Section~\ref{sec:threshold}, and
Corollary~\ref{cor:spectral_criticality_equivalence} shows that they are
also spectrally critical.
\end{remark}

\section{Finite threshold matrices and threshold states}
\label{sec:threshold}

We now analyze the threshold states of
\(H_{\boldsymbol{\mu}}^{\mathrm{ees}}(\mathbf0)\)
at the lower and upper edges
\(E_-=0\), \(E_+=16\)
of its essential spectrum
\(\sigma_{\mathrm{ess}} \bigl( H_{\boldsymbol{\mu}}^{\mathrm{ees}}(\mathbf0) \bigr) = [0,16]\).
Throughout this section,
\(\sigma\in\{-,+\}\).

\subsection{Finite threshold matrices}
\label{subsec:finite_threshold_matrices}

Recall from
Subsection~\ref{subsec:threshold_asymptotics}
the threshold-value vectors \(v_\sigma\), the rank-one matrices
\(b_\sigma\), the signs \(\eta_\sigma\), and the finite threshold
Green matrices \(C_\sigma\).

We define the finite threshold matrix by
\begin{equation}
\label{eq:finite_threshold_matrices}
M_\sigma(\boldsymbol{\mu})
:=
I_4
+
C_\sigma\Lambda(\boldsymbol{\mu}),
\qquad
\sigma\in\{-,+\}.
\end{equation}
By Lemma~\ref{lem:fredholm_asymptotics},
the constant term in the threshold expansion of the Fredholm
determinant is
\begin{equation}
\label{eq:Q0_as_determinant}
Q_0^\sigma(\boldsymbol{\mu})
=
\det M_\sigma(\boldsymbol{\mu}).
\end{equation}

We also introduce the singular coefficient matrix
\begin{equation}
\label{eq:B_sigma_rank_one}
\begin{aligned}
B_\sigma(\boldsymbol{\mu})
&:=
\eta_\sigma
b_\sigma\Lambda(\boldsymbol{\mu})
\\
&=
\eta_\sigma
\frac{\pi}{2}
v_\sigma v_\sigma^{\mathsf T}
\Lambda(\boldsymbol{\mu}),
\qquad
\sigma\in\{-,+\}.
\end{aligned}
\end{equation}
Since \(b_\sigma\) has rank one,
\begin{equation}
\label{eq:B_sigma_rank_bound}
\operatorname{rank}
B_\sigma(\boldsymbol{\mu})
\leq1.
\end{equation}

Set
\begin{equation}
\label{eq:t_sigma_threshold}
t_\sigma(z)
:=
\ln|z-E_\sigma|.
\end{equation}
Then
\(t_\sigma(z)\longrightarrow-\infty\) as \(z\to E_\sigma\)
from the corresponding component of
\(\mathbb R\setminus[0,16]\).

By the threshold resolvent asymptotics
\eqref{eq:A_asymptotics_unified},
\begin{equation}
\label{eq:threshold_matrix_pencil_asymptotic}
I_4
+
A(z)\Lambda(\boldsymbol{\mu})
=
M_\sigma(\boldsymbol{\mu})
+
t_\sigma(z)B_\sigma(\boldsymbol{\mu})
+
\mathcal R_\sigma(z;\boldsymbol{\mu}),
\end{equation}
where
\begin{equation}
\label{eq:threshold_matrix_remainder_definition}
\mathcal R_\sigma(z;\boldsymbol{\mu})
:=
R_\sigma(z)\Lambda(\boldsymbol{\mu}).
\end{equation}
For every fixed \(\boldsymbol{\mu}\in\mathbb R^3\),
\begin{equation}
\label{eq:threshold_matrix_remainder_estimate}
\|
\mathcal R_\sigma(z;\boldsymbol{\mu})
\|
=
O\!\left(
|z-E_\sigma|
\bigl|\ln|z-E_\sigma|\bigr|
\right),
\qquad
z\to E_\sigma.
\end{equation}

Because
\(\operatorname{rank}B_\sigma(\boldsymbol{\mu})\leq1\),
the function
\(t\longmapsto\det\bigl[M_\sigma(\boldsymbol{\mu})+tB_\sigma(\boldsymbol{\mu})\bigr]\)
is a polynomial of degree at most one. More precisely, for any
square matrix \(M\) and any matrix \(B\) of rank at most one,
\begin{equation}
\label{eq:rank_one_adjugate_formula}
\det(M+tB)
=
\det M
+
t\,
\operatorname{tr}
\bigl(
\operatorname{adj}(M)B
\bigr).
\end{equation}
This identity remains valid even when \(M\) is singular.

Applying \eqref{eq:rank_one_adjugate_formula} with
\(M=M_\sigma(\boldsymbol{\mu})\), \(B=B_\sigma(\boldsymbol{\mu})\),
and comparing with the threshold determinant asymptotics from
Lemma~\ref{lem:fredholm_asymptotics}, we obtain
\begin{equation}
\label{eq:Q_sigma_adjugate_identity}
Q^\sigma(\boldsymbol{\mu})
=
-4\pi\,
\operatorname{tr}
\left[
\operatorname{adj}
M_\sigma(\boldsymbol{\mu})
B_\sigma(\boldsymbol{\mu})
\right].
\end{equation}
Consequently,
\begin{equation}
\label{eq:threshold_pencil_determinant}
\det
\left[
M_\sigma(\boldsymbol{\mu})
+
tB_\sigma(\boldsymbol{\mu})
\right]
=
Q_0^\sigma(\boldsymbol{\mu})
-
\frac{t}{4\pi}
Q^\sigma(\boldsymbol{\mu}),
\qquad
t\in\mathbb R.
\end{equation}

\begin{proposition}[Threshold-charge identity]
\label{prop:threshold_charge_identity}

Suppose that
\(Q_0^\sigma(\boldsymbol{\mu})\neq0\).
Then \(M_\sigma(\boldsymbol{\mu})\) is invertible and
\begin{equation}
\label{eq:Q_charge_identity}
Q^\sigma(\boldsymbol{\mu})
=
-2\pi^2\eta_\sigma
Q_0^\sigma(\boldsymbol{\mu})
v_\sigma^{\mathsf T}
\Lambda(\boldsymbol{\mu})
M_\sigma(\boldsymbol{\mu})^{-1}
v_\sigma.
\end{equation}
Consequently,
\begin{equation}
\label{eq:critical_charge_cancellation}
Q^\sigma(\boldsymbol{\mu})=0
\quad\Longleftrightarrow\quad
v_\sigma^{\mathsf T}
\Lambda(\boldsymbol{\mu})
M_\sigma(\boldsymbol{\mu})^{-1}
v_\sigma
=
0.
\end{equation}
\end{proposition}

\begin{proof}

Since \(M_\sigma\) is invertible, the matrix determinant lemma and
\eqref{eq:B_sigma_rank_one} give
\[
\begin{aligned}
\det(M_\sigma+tB_\sigma)
&=
\det M_\sigma
\det
\left[
I_4+
tM_\sigma^{-1}B_\sigma
\right]
\\
&=
Q_0^\sigma(\boldsymbol{\mu})
\left[
1+
t\eta_\sigma\frac{\pi}{2}
v_\sigma^{\mathsf T}
\Lambda(\boldsymbol{\mu})
M_\sigma^{-1}
v_\sigma
\right].
\end{aligned}
\]
Comparing the coefficient of \(t\) with
\eqref{eq:threshold_pencil_determinant} proves
\eqref{eq:Q_charge_identity}. The equivalence
\eqref{eq:critical_charge_cancellation} follows immediately.
\end{proof}

\begin{proposition}[Inverse Fredholm matrix at a generic critical point]
\label{prop:resonant_matrix_growth}

Let
\(\boldsymbol{\mu}\in\Gamma^\sigma\), \(Q_0^\sigma(\boldsymbol{\mu})\neq0\).
Then
\begin{equation}
\label{eq:inverse_threshold_pencil}
\bigl[
M_\sigma+tB_\sigma
\bigr]^{-1}
=
M_\sigma^{-1}
-
tM_\sigma^{-1}
B_\sigma
M_\sigma^{-1}.
\end{equation}
Moreover,
\begin{equation}
\label{eq:full_inverse_threshold_asymptotic}
\begin{aligned}
\bigl[
I_4+A(z)\Lambda(\boldsymbol{\mu})
\bigr]^{-1}
={}&
M_\sigma^{-1}
\\
&-
t_\sigma(z)
M_\sigma^{-1}
B_\sigma
M_\sigma^{-1}
+
o(1)
\end{aligned}
\end{equation}
as \(z\to E_\sigma\) from outside the essential band.
In particular,
\[
\left\|
\bigl[
I_4+A(z)\Lambda(\boldsymbol{\mu})
\bigr]^{-1}
\right\|
=
O\left(
\left|
\ln|z-E_\sigma|
\right|
\right).
\]
If, in addition, \(\boldsymbol{\mu}\neq\mathbf0\), then
\[
\left\|
\bigl[
I_4+A(z)\Lambda(\boldsymbol{\mu})
\bigr]^{-1}
\right\|
\asymp
\left|
\ln|z-E_\sigma|
\right|
\]
as \(z\to E_\sigma\) from outside the band.
\end{proposition}

\begin{proof}

Since
\(Q^\sigma(\boldsymbol{\mu})=0\),
Proposition~\ref{prop:threshold_charge_identity} gives
\(\operatorname{tr} \bigl( M_\sigma^{-1}B_\sigma \bigr) = 0\).
Because \(M_\sigma^{-1}B_\sigma\) has rank at most one,
\(\bigl( M_\sigma^{-1}B_\sigma \bigr)^2 = 0\).
Therefore,
\[
\bigl[
I_4+tM_\sigma^{-1}B_\sigma
\bigr]^{-1}
=
I_4-tM_\sigma^{-1}B_\sigma,
\]
which proves \eqref{eq:inverse_threshold_pencil}.

The full asymptotic formula follows from
\eqref{eq:threshold_matrix_pencil_asymptotic}, because
\(t_\sigma(z)^2\) grows only logarithmically, so that
\(t_\sigma(z)^2\,\|\mathcal R_\sigma(z;\boldsymbol{\mu})\|\to0\) as
\(z\to E_\sigma\) by \eqref{eq:threshold_matrix_remainder_estimate}.
If \(\boldsymbol{\mu}\neq\mathbf0\), then
\(B_\sigma(\boldsymbol{\mu})\neq0\). Since \(M_\sigma\) is
invertible,
\(M_\sigma^{-1}B_\sigma M_\sigma^{-1}\neq0\).
Therefore the coefficient of \(t_\sigma(z)\) in
\eqref{eq:full_inverse_threshold_asymptotic} is nonzero, which gives
the stated two-sided logarithmic estimate.
\end{proof}

\subsection{Threshold states}

For
\(x=(x_1,x_2,x_3,x_4)^{\mathsf T}\in\mathbb C^4\),
define
\begin{equation}
\label{eq:threshold_numerator}
\Phi_{\boldsymbol{\mu},x}(p)
:=
2\mu_1x_1\varphi_1(p)
+
\mu_2x_2\varphi_2(p)
+
\mu_3x_3\varphi_3(p)
+
\mu_3x_4\varphi_4(p).
\end{equation}
Equivalently,
\[
\Phi_{\boldsymbol{\mu},x}
=
\sum_{j=1}^4
\Lambda_{jj}(\boldsymbol{\mu})
x_j\varphi_j.
\]
Its value at the threshold is
\begin{equation}
\label{eq:threshold_charge}
\Phi_{\boldsymbol{\mu},x}(p_\sigma)
=
v_\sigma^{\mathsf T}
\Lambda(\boldsymbol{\mu})x
=
\frac{1}{2\pi}
u_\sigma^{\mathsf T}
\Lambda(\boldsymbol{\mu})x.
\end{equation}
We define the threshold-charge functional by
\begin{equation}
\label{eq:threshold_charge_functional}
\ell_\sigma(x;\boldsymbol{\mu})
:=
v_\sigma^{\mathsf T}
\Lambda(\boldsymbol{\mu})x.
\end{equation}
We call \(\ell_\sigma(x;\boldsymbol{\mu})\) the \emph{threshold charge associated with the channel vector \(x\)}.

\paragraph{Admissible distributions and the threshold equation.}
We use the space of test functions \(C^\infty(\mathbb T^2)\), consisting of
smooth \(2\pi\)-periodic functions with the topology of uniform convergence of
all derivatives, and the space \(\mathcal D'(\mathbb T^2)\) of distributions,
that is, continuous linear functionals on \(C^\infty(\mathbb T^2)\). For a
distribution \(f\) and a test function \(\psi\) we write
\(\langle f,\psi\rangle\) for the value of \(f\) at \(\psi\); this pairing is
bilinear, and \(\langle f,\psi\rangle=\int_{\mathbb T^2}f\psi\,dp\) for
integrable \(f\). Let \(\mathcal D'_{\mathrm{ees}}(\mathbb T^2)\) consist of the
distributions with \(\langle f,\psi\circ R\rangle=\langle f,\psi\rangle\) for
every test function \(\psi\), where \(R\) runs through the coordinate
reflections and the coordinate interchange; the test functions themselves are
not required to be symmetric. The Fourier coefficients
\[
\widehat f(n):=\frac1{2\pi}\langle f,e^{-\mathrm i(\cdot,n)}\rangle,
\qquad n\in\mathbb Z^2,
\]
coincide with \(\mathcal F^{-1}f\) for \(f\in L^2\), grow at most polynomially
by the continuity of \(f\), and for \(f\in\mathcal D'_{\mathrm{ees}}\) are
invariant under \((n_1,n_2)\mapsto(-n_1,n_2)\) and
\((n_1,n_2)\mapsto(n_2,n_1)\). The Fourier coefficients \(\psi_n\) of a test
function \(\psi=\sum_n\psi_ne^{-\mathrm i(\cdot,n)}\) decay faster than any
power, and the series converges in \(C^\infty(\mathbb T^2)\); hence
\begin{equation}
\label{eq:distribution_pairing}
\langle f,\psi\rangle=2\pi\sum_{n\in\mathbb Z^2}\psi_n\widehat f(n),
\qquad f\in\mathcal D'(\mathbb T^2),
\end{equation}
and \(f\) is determined by \(\widehat f\). Put
\[
\mathcal B^{\mathrm{ees}}(\mathbb T^2):=\Bigl\{f\in\mathcal D'_{\mathrm{ees}}(\mathbb T^2):
\sup_{n\in\mathbb Z^2}|\widehat f(n)|<\infty\Bigr\}.
\]
Conversely, every bounded sequence with the above symmetries is the coefficient
sequence of a unique \(f\in\mathcal B^{\mathrm{ees}}(\mathbb T^2)\), given by
\eqref{eq:distribution_pairing}; this functional is continuous, since
\(\sum_n|\psi_n|\le C\max_{|\alpha|\le3}\|\partial^\alpha\psi\|_\infty\). By
Parseval's identity \(L^{2,\mathrm{ees}}(\mathbb T^2)\subset\mathcal
B^{\mathrm{ees}}(\mathbb T^2)\).
More generally, every polynomially bounded sequence with the above
symmetries defines in the same way a unique element of
\(\mathcal D'_{\mathrm{ees}}(\mathbb T^2)\), since
\(\sum_n\langle n\rangle^k|\psi_n|\le C_k\max_{|\alpha|\le k+3}\|\partial^\alpha\psi\|_\infty\), where
\(\langle n\rangle:=(1+|n|^2)^{1/2}\).

On \(\mathcal D'_{\mathrm{ees}}(\mathbb T^2)\) we extend the operator by
\begin{equation}
\label{eq:distributional_operator_action}
H_{\boldsymbol{\mu}}^{\mathrm{ees}}(\mathbf0)f
:=\mathcal E_{\mathbf0}f+
\sum_{j=1}^4\Lambda_{jj}(\boldsymbol{\mu})
\langle f,\varphi_j\rangle\varphi_j,
\end{equation}
where \(\langle\mathcal E_{\mathbf0}f,\psi\rangle
:=\langle f,\mathcal E_{\mathbf0}\psi\rangle\). Since the form factors are
real-valued, \(\langle f,\varphi_j\rangle=(f,\varphi_j)\) for \(f\in L^2\), so
this is an extension of the original operator. From
\(\mathcal E_{\mathbf0}(p)=8-2\sum_{|s|_1=1}e^{\mathrm i(p,s)}\) it follows that
the Fourier coefficients of \(\mathcal E_{\mathbf0}f\) are
\(8\widehat f(n)-2\sum_{|s|_1=1}\widehat f(n+s)\). The interaction term depends
linearly on the finitely many coefficients \(\widehat f(r)\), \(|r|_1\le2\), and
every symmetric choice of them is realized by a trigonometric polynomial in
\(L^{2,\mathrm{ees}}(\mathbb T^2)\). For such \(f\) the Fourier coefficients of
the interaction term are \(\widehat v_{\boldsymbol{\mu}}(n)\widehat f(n)\) by
\eqref{eq:position_potential} and the \(\mathrm{ees}\) symmetry; hence the same holds on
\(\mathcal D'_{\mathrm{ees}}(\mathbb T^2)\). Consequently, the \(n\)th Fourier
coefficient of \((H_{\boldsymbol{\mu}}^{\mathrm{ees}}(\mathbf0)-E_\sigma)f\) is
the left-hand side of
\begin{equation}
\label{eq:coordinate_threshold_equation}
(8-E_\sigma)\widehat f(n)
-2\sum_{|s|_1=1}\widehat f(n+s)
+\widehat v_{\boldsymbol{\mu}}(n)\widehat f(n)=0,
\qquad n\in\mathbb Z^2.
\end{equation}
Its terms map bounded sequences to bounded sequences, so the operator preserves
\(\mathcal B^{\mathrm{ees}}(\mathbb T^2)\); and since a distribution is
determined by its Fourier coefficients, the distributional threshold equation
is equivalent to \eqref{eq:coordinate_threshold_equation}.

Let \(\delta_{p_\sigma}\) denote the Dirac distribution concentrated at
\(p_\sigma\), normalized by
\(\langle \delta_{p_\sigma},\psi \rangle = \psi(p_\sigma)\), \(\psi\in C^\infty(\mathbb T^2)\).
The distribution \(\delta_{p_\sigma}\) belongs to
\(\mathcal B^{\mathrm{ees}}\), and the operator acts on it by
\eqref{eq:distributional_operator_action}.

\begin{definition}[Threshold resonance and threshold eigenvalue]
\label{def:threshold_resonance}
Let \(\sigma\in\{-,+\}\) and \(\boldsymbol{\mu}\neq\mathbf0\).
An admissible threshold solution is a nonzero
\(f_\sigma\in\mathcal B^{\mathrm{ees}}(\mathbb T^2)\) satisfying
\begin{equation}
\label{eq:threshold_distributional_equation}
\bigl(H_{\boldsymbol{\mu}}^{\mathrm{ees}}(\mathbf0)-E_\sigma\bigr)f_\sigma=0
\end{equation}
in \(\mathcal D'_{\mathrm{ees}}(\mathbb T^2)\), with the operator
action \eqref{eq:distributional_operator_action}. Such a solution is
called a \emph{threshold resonance function}, or \emph{virtual-level
state}, if
\begin{equation}
\label{eq:threshold_resonance_space}
f_\sigma\in\mathcal B^{\mathrm{ees}}(\mathbb T^2)
\setminus L^{2,\mathrm{ees}}(\mathbb T^2).
\end{equation}
Equivalently, its inverse Fourier transform is a bounded,
non-square-summable symmetric solution of
\eqref{eq:coordinate_threshold_equation}. If such a
solution exists, \(E_\sigma\) is called a \emph{threshold resonance},
or \emph{virtual level}. If an admissible threshold solution belongs to
\(L^{2,\mathrm{ees}}(\mathbb T^2)\), it is a threshold eigenfunction,
and \(E_\sigma\) is a \emph{threshold eigenvalue}.
\end{definition}

\begin{remark}
\label{rem:sobolev_not_sufficient}%
The exclusion of \(\boldsymbol{\mu}=\mathbf0\) in the definition of a
virtual level removes the trivial free threshold distribution
\(\delta_{p_\sigma}\). Thus the term \emph{virtual level} refers to a
nontrivial threshold state associated with the interaction.

For \(s\in\mathbb R\), let \(H^{s,\mathrm{ees}}(\mathbb T^2)\) denote the
even--even, coordinate-exchange-symmetric subspace of the Sobolev space
\(H^s(\mathbb T^2)\) of distributions \(f\) with
\(\sum_n\langle n\rangle^{2s}|\widehat f(n)|^2<\infty\). Since
\(\sum_n\langle n\rangle^{-2s}<\infty\) for \(s>1\), one has
\(\mathcal B^{\mathrm{ees}}(\mathbb T^2)\subset
\bigcap_{s>1}H^{-s,\mathrm{ees}}(\mathbb T^2)\). The condition of bounded
Fourier coefficients in \eqref{eq:threshold_resonance_space} cannot,
however, be replaced by the weaker Sobolev condition
\(f_\sigma\in\bigcap_{s>1}H^{-s,\mathrm{ees}}(\mathbb T^2)\setminus
H^{-1,\mathrm{ees}}(\mathbb T^2)\). Let
\(\boldsymbol{\mu}=(\mu_1,0,0)\) with \(\mu_1\neq0\). By
\eqref{eq:threshold_polynomials}, \(Q^-(\boldsymbol{\mu})=\mu_1\neq0\),
so \(\boldsymbol{\mu}\notin\Gamma^-\), and by
Theorem~\ref{thm:global_eigenvalue_classification} the count
\(n_-\) is locally constant near \(\boldsymbol{\mu}\). The distributional equation is equivalent to
\eqref{eq:coordinate_threshold_equation} at \(E_-=0\). Let
\(\mathfrak a\) be the potential kernel from the proof of
Proposition~\ref{prop:matrix_threshold_asymptotics}. Then
\(\mathfrak a(0)=0\),
\(\mathfrak a(n)-\frac14\sum_{|s|_1=1}\mathfrak a(n+s)=-\delta_{n,0}\), and
\(\mathfrak a(n)=(2/\pi)\ln|n|+O(1)\) as \(|n|\to\infty\)
\cite{Spitzer:1976}. Hence \(\widehat f=1+\mu_1\mathfrak a/4\) satisfies the
pointwise equation for every \(\mu_1\neq0\): the free part gives
\(-2\mu_1\delta_{n,0}\), and
\(\widehat v_{\boldsymbol{\mu}}\widehat f=2\mu_1\delta_{n,0}\). The
function \(\widehat f\) is invariant under reflections and the
coordinate interchange, and it grows logarithmically. It is the
zero-energy scattering solution of the on-site problem; the same
logarithmic growth of the zero-energy two-body scattering state of a
two-dimensional lattice model with on-site interaction appears in
\cite[Sec.~III.B]{WernerCastin:2012}. The corresponding
distribution therefore solves \eqref{eq:threshold_distributional_equation}
and lies in
\(\bigcap_{s>1}H^{-s,\mathrm{ees}}(\mathbb T^2)\setminus
H^{-1,\mathrm{ees}}(\mathbb T^2)\), even though the coupling
is off \(\Gamma^-\) and the lower off-band eigenvalue count is locally
constant. Similarly,
\(\widehat f(n)=(-1)^{n_1+n_2}(1-\mu_1\mathfrak a(n)/4)\) is a logarithmically
growing solution at \(E_+\), while \(Q^+(\boldsymbol{\mu})=-\mu_1\neq0\).
The Fourier transform of this logarithmically growing
sequence belongs to the same displayed Sobolev class as
\(\delta_{p_\sigma}\). Membership in that class therefore does not
imply the boundedness required in Definition~\ref{def:threshold_resonance}.
Corollary~\ref{cor:sobolev_solutions} determines the Sobolev solution
space at every nonzero coupling.

The bounded class of Definition~\ref{def:threshold_resonance} is the
lattice counterpart of the class \(L^\infty\setminus L^2\) used for
zero-energy resonances of two-dimensional Schr\"odinger operators in the
continuum \cite{JensenNenciu:2001,ErdoganGreen:2013}.
Theorem~\ref{thm:critical_characterization} shows that in the present
model this class detects exactly the couplings at which the off-band
eigenvalue count changes, whereas the Sobolev class contains a solution
at every nonzero coupling.
\end{remark}

\subsection{The space of threshold solutions}
\label{subsec:threshold_solution_space}

We first describe all threshold solutions with bounded Fourier
coefficients; the resonance and eigenvalue criteria will follow from
this common representation. For
\(\sigma\in\{-,+\}\) and \(\boldsymbol{\mu}\in\mathbb R^3\) define the
bordered \(5\times5\) matrix
\begin{equation}
\label{eq:bordered_matrix}
N_\sigma(\boldsymbol{\mu})
:=
\begin{pmatrix}
M_\sigma(\boldsymbol{\mu}) & -v_\sigma\\[1mm]
v_\sigma^{\mathsf T}\Lambda(\boldsymbol{\mu}) & 0
\end{pmatrix}.
\end{equation}
Thus
\[
N_\sigma(\boldsymbol{\mu})
\begin{pmatrix}x\\ \alpha\end{pmatrix}
=
\begin{pmatrix}
M_\sigma(\boldsymbol{\mu})x-\alpha v_\sigma\\[1mm]
\ell_\sigma(x;\boldsymbol{\mu})
\end{pmatrix}.
\]

\begin{proposition}[Threshold solutions and the bordered matrix]
\label{prop:bordered_matrix}
Let \(\sigma\in\{-,+\}\) and \(\boldsymbol{\mu}\in\mathbb R^3\).
\begin{enumerate}
\item[\rm (i)] The map
\[
(x,\alpha)\longmapsto
\alpha\delta_{p_\sigma}
-\frac{\Phi_{\boldsymbol{\mu},x}}{\mathcal E_{\mathbf0}-E_\sigma}
\]
is a linear isomorphism of \(\ker N_\sigma(\boldsymbol{\mu})\) onto the
space of solutions \(f\in\mathcal B^{\mathrm{ees}}(\mathbb T^2)\) of
\eqref{eq:threshold_distributional_equation}. Such a solution belongs to
\(L^{2,\mathrm{ees}}(\mathbb T^2)\) if and only if \(\alpha=0\).
\item[\rm (ii)]
\(Q^\sigma(\boldsymbol{\mu})
=-2\pi^2\eta_\sigma\det N_\sigma(\boldsymbol{\mu})\).
\item[\rm (iii)] The threshold eigenspace is isomorphic to
\begin{equation}
\label{eq:threshold_eigenspace_kernel}
\mathcal K_\sigma(\boldsymbol{\mu})
:=\ker M_\sigma(\boldsymbol{\mu})\cap\ker\ell_\sigma(\cdot;\boldsymbol{\mu}),
\end{equation}
and
\begin{equation}
\label{eq:threshold_eigenvalue_multiplicity}
\dim\ker\bigl(H_{\boldsymbol{\mu}}^{\mathrm{ees}}(\mathbf0)-E_\sigma\bigr)
=\dim\mathcal K_\sigma(\boldsymbol{\mu}).
\end{equation}
\end{enumerate}
Consequently, \eqref{eq:threshold_distributional_equation} has a nonzero
solution in \(\mathcal B^{\mathrm{ees}}(\mathbb T^2)\) if and only if
\(\boldsymbol{\mu}\in\Gamma^\sigma\).
\end{proposition}

\begin{proof}
Let \(f\in\mathcal B^{\mathrm{ees}}(\mathbb T^2)\) satisfy the
threshold equation. The following argument includes both \(L^2\)
and non-\(L^2\) solutions.
Write \(D_\sigma=\mathcal E_{\mathbf0}-E_\sigma\) and
\(x_j=\langle f,\varphi_j\rangle\). Then
\(V_{\boldsymbol{\mu}}^{\mathrm{ees}}f=\Phi_{\boldsymbol{\mu},x}\), and
\eqref{eq:threshold_distributional_equation} reads
\(D_\sigma f=-\Phi_{\boldsymbol{\mu},x}\). By
\eqref{eq:distribution_pairing}, every test function
\(\psi=\sum_n\psi_ne^{-\mathrm i(\cdot,n)}\) satisfies
\begin{equation}
\label{eq:converse_pairing_bound}
|\langle f,\psi\rangle|
\le 2\pi\sup_n|\widehat f(n)|\sum_n|\psi_n| .
\end{equation}

\emph{Step 1: \(\ell_\sigma(x;\boldsymbol{\mu})=0\).} Suppose that
\(\Phi_{\boldsymbol{\mu},x}(p_\sigma)\neq0\). Choose \(r\in(0,1)\) with
\(|\Phi_{\boldsymbol{\mu},x}(p)-\Phi_{\boldsymbol{\mu},x}(p_\sigma)|
\le|\Phi_{\boldsymbol{\mu},x}(p_\sigma)|/2\) on \(B(p_\sigma,2r)\). Let
\(\zeta\in C_c^\infty(\mathbb R^2)\) be radial and non-increasing in \(|y|\), with \(\zeta=1\) on
\(\{|y|\le1\}\) and \(\zeta=0\) on \(\{|y|\ge2\}\), and for
\(0<\varepsilon<r/2\) put
\(\rho_\varepsilon(p)=\zeta((p-p_\sigma)/r)-\zeta((p-p_\sigma)/\varepsilon)\).
The cutoffs are defined in a local coordinate chart centered at
\(p_\sigma\) and extended by zero to the torus. The Fourier coefficients
of \(\zeta((\cdot-p_\sigma)/\varepsilon)\) are
\((2\pi)^{-2}\varepsilon^2e^{\mathrm i(p_\sigma,n)}\widetilde\zeta(\varepsilon n)\),
where \(\widetilde\zeta(\xi)=\int\zeta(y)e^{\mathrm i(y,\xi)}dy\) is a
Schwartz function; hence \(\sum_n|(\rho_\varepsilon)_n|\le C\) uniformly
in \(\varepsilon\). The function \(\theta_\varepsilon=\rho_\varepsilon/D_\sigma\)
is smooth, and
\(\langle f,\rho_\varepsilon\rangle=\langle D_\sigma f,\theta_\varepsilon\rangle
=-\int\Phi_{\boldsymbol{\mu},x}\rho_\varepsilon/D_\sigma\,dp\). Since
\(D_\sigma\) has constant sign and \(|D_\sigma(p)|\le 2|p-p_\sigma|^2\) by
\(1-\cos x\le x^2/2\) and \eqref{eq:dispersion_reflection}, taking the real
part after multiplication by
\(\overline{\Phi_{\boldsymbol{\mu},x}(p_\sigma)}/
|\Phi_{\boldsymbol{\mu},x}(p_\sigma)|\) gives
\[
\Bigl|\int_{\mathbb T^2}\frac{\Phi_{\boldsymbol{\mu},x}\rho_\varepsilon}{D_\sigma}\,dp\Bigr|
\ge\frac{|\Phi_{\boldsymbol{\mu},x}(p_\sigma)|}{2}
\int_{2\varepsilon\le|p-p_\sigma|\le r}\frac{dp}{2|p-p_\sigma|^2}
\longrightarrow\infty
\qquad(\varepsilon\downarrow0),
\]
which contradicts \eqref{eq:converse_pairing_bound}. Hence
\(\ell_\sigma(x;\boldsymbol{\mu})=\Phi_{\boldsymbol{\mu},x}(p_\sigma)=0\)
by \eqref{eq:threshold_charge}.

\emph{Step 2: the form of \(f\).} All form factors are even with respect
to \(p-p_\sigma\), so Step~1 gives
\(\Phi_{\boldsymbol{\mu},x}(p)=O(|p-p_\sigma|^2)\), and
\(g=-\Phi_{\boldsymbol{\mu},x}/D_\sigma\) is bounded; thus
\(g\in L^{2,\mathrm{ees}}(\mathbb T^2)\) and \(D_\sigma g=-\Phi_{\boldsymbol{\mu},x}\).
The distribution \(T=f-g\) satisfies \(D_\sigma T=0\). If \(\theta\) is
smooth and vanishes near \(p_\sigma\), then
\(\langle T,\theta\rangle=\langle D_\sigma T,\theta/D_\sigma\rangle=0\);
hence \(T\) is supported in \(\{p_\sigma\}\) and is a finite combination
of derivatives of \(\delta_{p_\sigma}\) \cite[Section~2.3]{Hormander:1990}.
Its Fourier coefficients are therefore \(P(n)e^{-\mathrm i(p_\sigma,n)}\)
with a polynomial \(P\). They are bounded, since those of \(f\) and \(g\)
are, so \(P\) is constant and \(T=\alpha\delta_{p_\sigma}\). Here \(\alpha\) may vanish; since \(g\in L^2\) and
\(\delta_{p_\sigma}\notin L^2\), one has \(f\in L^2\) if and only if
\(\alpha=0\).

\emph{Step 3: \(M_\sigma x=\alpha v_\sigma\).} By Step~2 and
\eqref{eq:v_vectors},
\(x_i=\alpha\varphi_i(p_\sigma)+(g,\varphi_i)
=\alpha(v_\sigma)_i-\int\varphi_i\Phi_{\boldsymbol{\mu},x}/D_\sigma\,dp\).
For \(z\) outside \([0,16]\) on the side of \(E_\sigma\),
\[
\bigl(A(z)\Lambda(\boldsymbol{\mu})x\bigr)_i
=\int_{\mathbb T^2}
\frac{\varphi_i\Phi_{\boldsymbol{\mu},x}}{\mathcal E_{\mathbf0}-z}\,dp .
\]
Since \(|\mathcal E_{\mathbf0}-z|\ge|D_\sigma|\) there and
\(\Phi_{\boldsymbol{\mu},x}/D_\sigma\) is bounded, dominated convergence
gives the limit \(\int\varphi_i\Phi_{\boldsymbol{\mu},x}/D_\sigma\,dp\) as
\(z\to E_\sigma\). On the other hand,
\(b_\sigma\Lambda(\boldsymbol{\mu})x
=\frac\pi2v_\sigma\,\ell_\sigma(x;\boldsymbol{\mu})=0\), so
\eqref{eq:A_asymptotics_unified} gives the limit
\((C_\sigma\Lambda(\boldsymbol{\mu})x)_i\). Hence
\(x=\alpha v_\sigma-C_\sigma\Lambda(\boldsymbol{\mu})x\), i.e.\
\(M_\sigma(\boldsymbol{\mu})x=\alpha v_\sigma\).

\emph{Step 4: the converse map and the eigenspace.}
Conversely, let \((x,\alpha)\in\ker N_\sigma(\boldsymbol{\mu})\), and
put \(g:=-\Phi_{\boldsymbol{\mu},x}/D_\sigma\) and
\(f:=\alpha\delta_{p_\sigma}+g\). The zero charge and the evenness of the
form factors give \(\Phi_{\boldsymbol{\mu},x}(p)=O(|p-p_\sigma|^2)\).
Thus \(g\) is bounded by the quadratic estimate for \(D_\sigma\), and
\(f\in\mathcal B^{\mathrm{ees}}(\mathbb T^2)\). The moment computation in Step~3 gives
\((g,\varphi_i)=-(C_\sigma\Lambda(\boldsymbol{\mu})x)_i\), and therefore
\(\langle f,\varphi_i\rangle
=\alpha(v_\sigma)_i-(C_\sigma\Lambda(\boldsymbol{\mu})x)_i=x_i\) by
\(M_\sigma(\boldsymbol{\mu})x=\alpha v_\sigma\). Hence
\(V_{\boldsymbol{\mu}}^{\mathrm{ees}}f=\Phi_{\boldsymbol{\mu},x}\), while
\((\mathcal E_{\mathbf0}-E_\sigma)f=-\Phi_{\boldsymbol{\mu},x}\), so \(f\)
solves \eqref{eq:threshold_distributional_equation}. The two maps are
inverse to each other: \(x\) is recovered from the moments
\(\langle f,\varphi_j\rangle\), and \(\alpha\) is uniquely determined,
because \(\delta_{p_\sigma}\notin L^2\) while \(g\in L^2\). The same fact
shows that \(f\in L^2\) if and only if \(\alpha=0\).

Restricting this isomorphism to \(\alpha=0\) gives (iii).

\emph{Step 5: the determinant identity.} For every square matrix \(M\) and all vectors \(y,w\),
\[
\det\begin{pmatrix}M&y\\ w^{\mathsf T}&0\end{pmatrix}
=-w^{\mathsf T}\operatorname{adj}(M)\,y .
\]
With \(M=M_\sigma(\boldsymbol{\mu})\), \(y=-v_\sigma\) and
\(w=\Lambda(\boldsymbol{\mu})v_\sigma\) this gives
\(\det N_\sigma(\boldsymbol{\mu})
=v_\sigma^{\mathsf T}\Lambda(\boldsymbol{\mu})
\operatorname{adj}(M_\sigma(\boldsymbol{\mu}))v_\sigma\). Equations \eqref{eq:Q_sigma_adjugate_identity} and
\eqref{eq:B_sigma_rank_one} identify this expression with
\(-Q^\sigma(\boldsymbol{\mu})/(2\pi^2\eta_\sigma)\), proving (ii).

The last assertion follows from (i) and (ii), since
\(\ker N_\sigma(\boldsymbol{\mu})\neq\{0\}\) if and only if
\(\det N_\sigma(\boldsymbol{\mu})=0\).
\end{proof}

\subsection{Generic virtual levels}

\begin{theorem}[Generic threshold resonance]
\label{thm:generic_threshold_resonance}
Let \(\boldsymbol{\mu}\in\Gamma^\sigma\setminus\{\mathbf0\}\) satisfy
\(Q_0^\sigma(\boldsymbol{\mu})\ne0\), and set
\begin{equation}
\label{eq:generic_resonance_vector}
x_\sigma:=M_\sigma(\boldsymbol{\mu})^{-1}v_\sigma.
\end{equation}
Then
\begin{equation}
\label{eq:generic_threshold_charge_zero}
\Phi_{\boldsymbol{\mu},x_\sigma}(p_\sigma)=0,
\qquad \nabla\Phi_{\boldsymbol{\mu},x_\sigma}(p_\sigma)=0,
\end{equation}
and the regular part
\begin{equation}
\label{eq:regular_threshold_part}
g_\sigma(p):=-\frac{\Phi_{\boldsymbol{\mu},x_\sigma}(p)}
                    {\mathcal E_{\mathbf0}(p)-E_\sigma}
\end{equation}
belongs to \(L^{2,\mathrm{ees}}(\mathbb T^2)\). The distribution
\begin{equation}
\label{eq:generic_virtual_state}
f_\sigma:=\delta_{p_\sigma}+g_\sigma
\end{equation}
solves the threshold equation \eqref{eq:threshold_distributional_equation}
with the action \eqref{eq:distributional_operator_action}. Its lattice
profile belongs to \(\ell^\infty(\mathbb Z^2)\setminus\ell^2(\mathbb Z^2)\).
Thus \(E_\sigma\) is a threshold resonance. The \(L^2\) threshold
eigenspace in this sector is trivial.
\end{theorem}

\begin{proof}
Proposition~\ref{prop:threshold_charge_identity} gives
\(\Phi_{\boldsymbol{\mu},x_\sigma}(p_\sigma)
=\ell_\sigma(x_\sigma;\boldsymbol{\mu})=0\).
All form factors have zero gradient at \(p_\sigma\), so the numerator
in \eqref{eq:regular_threshold_part} is \(O(|p-p_\sigma|^2)\).
Since the denominator has a nondegenerate quadratic zero there,
\(g_\sigma\) is bounded near \(p_\sigma\) and belongs to
\(L^{2,\mathrm{ees}}(\mathbb T^2)\).
The identities \(M_\sigma x_\sigma=v_\sigma\) and
\(\ell_\sigma(x_\sigma;\boldsymbol{\mu})=0\) give
\((x_\sigma,1)\in\ker N_\sigma\). Proposition~\ref{prop:bordered_matrix}(i)
therefore identifies \(f_\sigma\) as a threshold solution in
\(\mathcal B^{\mathrm{ees}}(\mathbb T^2)\).

By Plancherel, \(\widehat g_\sigma\in\ell^2(\mathbb Z^2)\), so
\(\widehat g_\sigma(n)\to0\) as \(|n|\to\infty\).
The Fourier coefficients of \(\delta_{p_\sigma}\) have constant modulus
\(1/(2\pi)\). Hence \(|\widehat f_\sigma(n)|\to1/(2\pi)\), which gives
the resonance criterion in Definition~\ref{def:threshold_resonance}.
Finally, any \(L^2\) threshold solution corresponds to a pair
\((x,0)\in\ker N_\sigma\) by Proposition~\ref{prop:bordered_matrix}(i).
Then \(M_\sigma x=0\), and invertibility of \(M_\sigma\) gives \(x=0\).
\end{proof}

\begin{corollary}[Coordinate-space form of a virtual level]
\label{cor:coordinate_virtual_level}
The lattice profile of the state \(f_\sigma\) in
Theorem~\ref{thm:generic_threshold_resonance} satisfies
\begin{equation}
\label{eq:coordinate_virtual_level}
\widehat f_\sigma(n)
=\frac{1}{2\pi}e^{-\mathrm i(p_\sigma,n)}+\widehat g_\sigma(n),
\qquad \widehat g_\sigma\in\ell^2(\mathbb Z^2).
\end{equation}
In particular,
\begin{equation}
\label{eq:coordinate_virtual_asymptotic}
\widehat f_\sigma(n)
=\frac{1}{2\pi}e^{-\mathrm i(p_\sigma,n)}+o(1),
\qquad |n|\to\infty.
\end{equation}
\end{corollary}

\begin{proof}
Take the inverse Fourier transform in \eqref{eq:generic_virtual_state}.
With the normalization of Subsection~\ref{subsec:momentum-fiber-decomposition},
\(\mathcal F^{-1}\delta_{p_\sigma}(n)=(2\pi)^{-1}e^{-\mathrm i(p_\sigma,n)}\).
The asymptotic follows from \(\widehat g_\sigma(n)\to0\).
\end{proof}

\begin{remark}[Lower- and upper-threshold profiles]
\label{rem:lower_upper_virtual_profiles}

At the lower threshold,
\(e^{-\mathrm i(p_-,n)}=1\),
so the leading coordinate-space profile of the virtual level is a
nonoscillating constant mode.

At the upper threshold,
\(e^{-\mathrm i(p_+,n)} = (-1)^{n_1+n_2}\),
so the leading profile is the staggered Bloch mode associated with the
upper band extremum.
\end{remark}

\begin{remark}[Fredholm growth and the spatial resonance profile]
\label{rem:fredholm_growth_vs_profile}
At a generic critical point \(Q^\sigma=0\), \(Q_0^\sigma\neq0\),
Proposition~\ref{prop:resonant_matrix_growth} shows that
\((M_\sigma+tB_\sigma)^{-1}\) has a term linear in
\(t=\ln|z-E_\sigma|\). This logarithmic growth concerns the finite
resolvent matrix. The threshold state instead has the form
\(\delta_{p_\sigma}+g_\sigma\), with \(g_\sigma\in L^2\), and its
coordinate-space profile is the bounded Bloch mode of
Corollary~\ref{cor:coordinate_virtual_level} plus an \(\ell^2\) remainder.
Corollary~\ref{cor:sobolev_solutions} shows that a logarithmically growing
coordinate-space solution occurs at every coupling off \(\Gamma^\sigma\)
and at each exceptional point. At a generic critical point even the
larger Sobolev solution space is spanned by the bounded-profile state.
\end{remark}

\subsection{Geometry of the exceptional sets}
\label{subsec:exceptional_geometry}

Consider first the lower threshold and define
\(\mathcal E^-:=\{\boldsymbol{\mu}\in\mathbb R^3:Q^-(\boldsymbol{\mu})=Q_0^-(\boldsymbol{\mu})=0\}\).
Set
\(s:=\mu_3\).
By
\eqref{eq:Q_minus_affine_exceptional} and
\eqref{eq:Q0_minus_affine_exceptional},
the condition
\(\boldsymbol{\mu}\in\mathcal E^-\)
is equivalent to the system
\begin{align}
(\mu_1+4)
\bigl(A_-(s)\mu_2+B_-(s)\bigr)
&=
8A_-(s),
\label{eq:exceptional_system_first}
\\
(\mu_1+4)
\bigl(A_{0,-}(s)\mu_2+B_{0,-}(s)\bigr)
&=
8A_{0,-}(s).
\label{eq:exceptional_system_second}
\end{align}

Eliminating the terms containing \(\mu_2\) from
\eqref{eq:exceptional_system_first} and
\eqref{eq:exceptional_system_second} gives
\[
(\mu_1+4)
\bigl[
A_-(s)B_{0,-}(s)
-
A_{0,-}(s)B_-(s)
\bigr]
=
0.
\]
A direct calculation yields
\begin{equation}
\label{eq:exceptional_compatibility_identity}
A_-(s)B_{0,-}(s)
-
A_{0,-}(s)B_-(s)
=
\frac{
\bigl((27\pi-86)s-3\pi\bigr)^2
}{
72\pi^2
}.
\end{equation}

We first note that
\(\mu_1+4\neq0\)
for every
\(\boldsymbol{\mu}\in\mathcal E^-\).
Indeed, if \(\mu_1=-4\), then
\eqref{eq:exceptional_system_first} and
\eqref{eq:exceptional_system_second} imply
\(A_-(s)=A_{0,-}(s)=0\).
Hence the left-hand side of
\eqref{eq:exceptional_compatibility_identity} vanishes, so necessarily
\(s=3\pi/(27\pi-86)\).
However, at this value
\[
A_-(s)
=
\frac{
3(39\pi^2-232\pi+344)
}{
4(27\pi-86)^2
}
\neq0,
\]
which is a contradiction.

Therefore
\eqref{eq:exceptional_compatibility_identity} implies that every point
of \(\mathcal E^-\) satisfies
\begin{equation}
\label{eq:mu3_exceptional_exact}
\mu_3
=
\mu_{3,*}
:=
\frac{3\pi}{27\pi-86}
=
-8.007469115\ldots
\end{equation}

Since
\(A_-(\mu_{3,*})\neq0\),
we may divide
\eqref{eq:exceptional_system_first} by
\(A_-(\mu_{3,*})\).
Define
\begin{equation}
\label{eq:beta_exceptional}
\begin{aligned}
\beta_*
&:=
\frac{B_-(\mu_{3,*})}{A_-(\mu_{3,*})}
\\
&=
\frac{
8(12\pi^2-65\pi+86)
}{
39\pi^2-232\pi+344
}
=
28.487343458\ldots
\end{aligned}
\end{equation}
Then
\eqref{eq:exceptional_system_first} reduces to
\((\mu_1+4)(\mu_2+\beta_*)=8\).
Conversely, for
\(\mu_3=\mu_{3,*}\)
the compatibility identity
\eqref{eq:exceptional_compatibility_identity} and \(A_-(\mu_{3,*})\ne0\)
give \(B_{0,-}(\mu_{3,*})=\beta_* A_{0,-}(\mu_{3,*})\). Hence
\eqref{eq:exceptional_system_first} reduces to
\((\mu_1+4)(\mu_2+\beta_*)=8\), which also implies
\eqref{eq:exceptional_system_second}. Therefore
\begin{equation}
\label{eq:lower_exceptional_set}
\mathcal E^-
=
\left\{
\boldsymbol{\mu}\in\mathbb R^3:
\mu_3=\mu_{3,*},
\quad
(\mu_1+4)(\mu_2+\beta_*)=8
\right\}.
\end{equation}

Define similarly
\(\mathcal E^+:=\{\boldsymbol{\mu}\in\mathbb R^3:Q^+(\boldsymbol{\mu})=Q_0^+(\boldsymbol{\mu})=0\}\).
By the central-reflection identities
\(Q^+(\boldsymbol{\mu}) = Q^-(-\boldsymbol{\mu})\), \(Q_0^+(\boldsymbol{\mu}) = Q_0^-(-\boldsymbol{\mu})\),
one has
\(\mathcal E^+ = -\mathcal E^-\).
Therefore
\begin{equation}
\label{eq:upper_exceptional_set}
\mathcal E^+
=
\left\{
\boldsymbol{\mu}\in\mathbb R^3:
\mu_3=-\mu_{3,*},
\quad
(\mu_1-4)(\mu_2-\beta_*)=8
\right\}.
\end{equation}

Thus \(\mathcal E^-\) and \(\mathcal E^+\) are rectangular hyperbolas
contained, respectively, in the parallel planes
\(\mu_3=\mu_{3,*}\) and \(\mu_3=-\mu_{3,*}\),
and they are mapped onto each other by the central reflection
\(\boldsymbol{\mu}\longmapsto-\boldsymbol{\mu}\).

Since \(\mu_{3,*}\neq0\), the two planes are disjoint:
\begin{equation}
\label{eq:exceptional_sets_disjoint}
\mathcal E^-\cap\mathcal E^+=\varnothing.
\end{equation}

\begin{lemma}[The coefficients on the plane \(\mu_3=\mu_{3,*}\)]
\label{lem:exceptional_plane_values}
Put \(q:=39\pi^2-232\pi+344\) and \(D:=27\pi-86\), so that
\(\mu_{3,*}=3\pi/D\). Then
\begin{equation}
\label{eq:A_values_exceptional_plane}
A_-(\mu_{3,*})=\frac{3q}{4D^2},
\qquad
A_{0,-}(\mu_{3,*})=\frac{3q\,(3\ln2+10-4\pi)}{8\pi D^2}.
\end{equation}
Moreover, \(q>0\) and \(3\ln2+10-4\pi<0\). In particular,
\(A_-(\mu_{3,*})>0\), \(A_{0,-}(\mu_{3,*})<0\), and
\begin{equation}
\label{eq:kappa_closed_form}
\kappa_*:=\frac{A_{0,-}(\mu_{3,*})}{A_-(\mu_{3,*})}
=\frac{3\ln2+10-4\pi}{2\pi}<0 .
\end{equation}
\end{lemma}

\begin{proof}
Substituting \(s=3\pi/D\) into \eqref{eq:A_minus_exceptional} gives
\(4D^2A_-(\mu_{3,*})=2D^2+4(40-12\pi)D+9\pi(16-5\pi)=3q\). Substituting
it into \eqref{eq:A0_minus_exceptional} and multiplying by \(8\pi D^2\)
gives
\[
\begin{aligned}
8\pi D^2A_{0,-}(\mu_{3,*})
={}&(6\ln2-\pi)D^2
+\bigl((480-144\pi)\ln2+9\pi^2+4\pi-120\bigr)D\\
&+3\pi\bigl((144-45\pi)\ln2+6\pi^2-8\pi-36\bigr).
\end{aligned}
\]
The coefficient of \(\ln2\) is
\(6D^2+(480-144\pi)D+3\pi(144-45\pi)=351\pi^2-2088\pi+3096=9q\), and
the remaining terms equal
\(-\pi D^2+(9\pi^2+4\pi-120)D+3\pi(6\pi^2-8\pi-36)
=-6(78\pi^3-659\pi^2+1848\pi-1720)=-6(2\pi-5)q\). Hence
\(8\pi D^2A_{0,-}(\mu_{3,*})=9q\ln2-6(2\pi-5)q
=3q(3\ln2+10-4\pi)\).

We use only Archimedes' bound \(\pi>223/71>3.14\) and the bound
\(\ln2<0.7\), which follows from
\(e^{0.7}>1+0.7+\frac{0.7^2}{2}+\frac{0.7^3}{6}>2\). The zeros of
\(39x^2-232x+344\) are \((116\pm2\sqrt{10})/39\). Since
\(\sqrt{10}<3.165\), one has \((116+2\sqrt{10})/39<122.33/39<3.137<\pi\);
hence \(q>0\). Moreover, \(3\ln2+10<12.1<12.56<4\pi\). The
remaining assertions follow from \eqref{eq:A_values_exceptional_plane}.
\end{proof}

\begin{lemma}[Rank of the threshold matrix on the exceptional sets]
\label{lem:exceptional_rank}
Let \(\sigma\in\{-,+\}\) and \(\boldsymbol{\mu}\in\mathcal E^\sigma\). Then
\(\boldsymbol{\mu}\neq\mathbf0\) and
\(\operatorname{rank}M_\sigma(\boldsymbol{\mu})=3\).
\end{lemma}

\begin{proof}
The first assertion holds because \(\mu_3=\pm\mu_{3,*}\neq0\) on
\(\mathcal E^\pm\). Consider the lower edge and write
\(M=M_-(\boldsymbol{\mu})\). By \eqref{eq:Q0_minus_affine_exceptional},
on \(\mathcal E^-\) we have
\begin{equation}
\label{eq:exceptional_rank_derivative}
\partial_{\mu_2}\det M
=(\mu_1+4)A_{0,-}(\mu_{3,*})\ne0 .
\end{equation}
Indeed, \((\mu_1+4)(\mu_2+\beta_*)=8\) by
\eqref{eq:lower_exceptional_set}, and
Lemma~\ref{lem:exceptional_plane_values} gives \(A_{0,-}(\mu_{3,*})\ne0\).
The entries of \(M\) are affine in \(\mu_2\), so
\(\partial_{\mu_2}\det M\) is a linear combination of the cofactors of
\(M\). If \(M\) had rank at most two, every cofactor of this
\(4\times4\) matrix would vanish, and so would
\eqref{eq:exceptional_rank_derivative}. Since
\(\det M=Q_0^-(\boldsymbol{\mu})=0\) on \(\mathcal E^-\), the rank of
\(M\) is three.

For the upper edge we use \(J^2=I_4\), \(J\Lambda=\Lambda J\),
\(\Lambda(-\boldsymbol{\mu})=-\Lambda(\boldsymbol{\mu})\) and
\(C_+=-JcJ\). They give
\begin{equation}
\label{eq:M_plus_reflection}
M_+(\boldsymbol{\mu})=JM_-(-\boldsymbol{\mu})J,
\qquad
v_+=Jv_-,
\end{equation}
and \(\mathcal E^+=-\mathcal E^-\). Hence
\(\operatorname{rank}M_+(\boldsymbol{\mu})
=\operatorname{rank}M_-(-\boldsymbol{\mu})=3\).
\end{proof}

\subsection{Threshold eigenvalues}
\label{subsec:threshold_eigenvalues}

Recall the threshold numerator \(\Phi_{\boldsymbol{\mu},x}\) from
\eqref{eq:threshold_numerator} and the threshold-charge functional
\(\ell_\sigma(x;\boldsymbol{\mu})\) from
\eqref{eq:threshold_charge_functional}.

\begin{theorem}[Threshold eigenvalues on the exceptional sets]
\label{thm:threshold_eigenvalue}

Let \(\sigma\in\{-,+\}\) and \(\boldsymbol{\mu}\in\mathcal E^\sigma\), and let
\(0\neq x_\sigma \in \ker M_\sigma(\boldsymbol{\mu})\).
Then
\begin{equation}
\label{eq:threshold_charge_vanishes}
v_\sigma^{\mathsf T}
\Lambda(\boldsymbol{\mu})x_\sigma
=
0.
\end{equation}
Moreover, the function
\begin{equation}
\label{eq:threshold_eigenfunction}
f_{\sigma,x_\sigma}(p)
:=
-
\frac{
\Phi_{\boldsymbol{\mu},x_\sigma}(p)
}{
\mathcal E_{\mathbf0}(p)-E_\sigma
}
\end{equation}
belongs to
\(L^{2,\mathrm{ees}}(\mathbb T^2)\)
and is a nonzero eigenfunction of
\(H_{\boldsymbol{\mu}}^{\mathrm{ees}}(\mathbf0)\)
corresponding to the threshold energy \(E_\sigma\).

Consequently, \(E_\sigma\) is a simple threshold eigenvalue of
\(H_{\boldsymbol{\mu}}^{\mathrm{ees}}(\mathbf0)\).
\end{theorem}

\begin{proof}
By Lemma~\ref{lem:exceptional_rank},
\(\operatorname{rank}M_\sigma(\boldsymbol{\mu})=3\), so
the kernel of \(M_\sigma(\boldsymbol{\mu})\) is one-dimensional.
Moreover,
\(M_\sigma(\boldsymbol{\mu}) = I_4+C_\sigma\Lambda(\boldsymbol{\mu})\),
and \(C_\sigma\) is symmetric. Hence
\(M_\sigma(\boldsymbol{\mu})^{\mathsf T} \Lambda(\boldsymbol{\mu})x_\sigma = \Lambda(\boldsymbol{\mu}) M_\sigma(\boldsymbol{\mu})x_\sigma = 0\).
Notice that
\(\Lambda(\boldsymbol{\mu})x_\sigma\neq0\),
because otherwise
\(M_\sigma(\boldsymbol{\mu})x_\sigma=x_\sigma=0\).

Therefore,
\(\ker M_\sigma(\boldsymbol{\mu}) = \operatorname{span}\{x_\sigma\}\),
and
\(\ker M_\sigma(\boldsymbol{\mu})^{\mathsf T} = \operatorname{span} \{\Lambda(\boldsymbol{\mu})x_\sigma\}\).
It follows that
\begin{equation}
\label{eq:adjugate_simple_exceptional}
\operatorname{adj}M_\sigma(\boldsymbol{\mu})
=
\gamma_\sigma
x_\sigma
\bigl(
\Lambda(\boldsymbol{\mu})x_\sigma
\bigr)^{\mathsf T}
\end{equation}
for some
\(\gamma_\sigma\neq0\).

By
\eqref{eq:B_sigma_rank_one},
\(B_\sigma(\boldsymbol{\mu})=\eta_\sigma(\pi/2)v_\sigma v_\sigma^{\mathsf T}\Lambda(\boldsymbol{\mu})\).
Hence
\begin{align*}
&
\operatorname{tr}
\left[
\operatorname{adj}M_\sigma(\boldsymbol{\mu})
B_\sigma(\boldsymbol{\mu})
\right]
\\
&\qquad=
\gamma_\sigma\eta_\sigma\frac{\pi}{2}
\left(
v_\sigma^{\mathsf T}
\Lambda(\boldsymbol{\mu})x_\sigma
\right)^2.
\end{align*}
On the other hand,
\eqref{eq:Q_sigma_adjugate_identity} gives
\[
Q^\sigma(\boldsymbol{\mu})
=
-4\pi\,
\operatorname{tr}
\left[
\operatorname{adj}M_\sigma(\boldsymbol{\mu})
B_\sigma(\boldsymbol{\mu})
\right].
\]
Since
\(Q^\sigma(\boldsymbol{\mu})=0\),
we obtain
\(v_\sigma^{\mathsf T} \Lambda(\boldsymbol{\mu})x_\sigma=0\).

Since \(M_\sigma x_\sigma=0\) and
\(\ell_\sigma(x_\sigma;\boldsymbol{\mu})=0\), the vector
\((x_\sigma,0)\) belongs to \(\ker N_\sigma\).
Proposition~\ref{prop:bordered_matrix}\textup{(i)} identifies it with
the nonzero \(L^2\) eigenfunction \eqref{eq:threshold_eigenfunction}.
Part \textup{(iii)} of that proposition identifies the entire eigenspace
with \(\mathcal K_\sigma\). The one-dimensional kernel of \(M_\sigma\)
is annihilated by \(\ell_\sigma\), so the eigenvalue is simple.
\end{proof}

\begin{proposition}[Charge of the solutions of \(M_\sigma x=v_\sigma\)]
\label{prop:exceptional_set_structure}
Let \(\sigma\in\{-,+\}\) and \(\boldsymbol{\mu}\in\mathcal E^\sigma\). The
equation \(M_\sigma(\boldsymbol{\mu})x=v_\sigma\) is solvable, and every
solution satisfies
\[
\ell_\sigma(x;\boldsymbol{\mu})
=-\frac{1}{2\pi^2\eta_\sigma\kappa_*}
=-\frac{\eta_\sigma}{\pi\,(3\ln2+10-4\pi)}\neq0,
\]
with \(\kappa_*\) from \eqref{eq:kappa_closed_form}. In particular, the
value does not depend on the point of \(\mathcal E^\sigma\).
\end{proposition}

\begin{proof}
Consider first the lower edge and write \(M=M_-(\boldsymbol{\mu})\).
On the plane \(\mu_3=\mu_{3,*}\) one has
\(B_-/A_-=B_{0,-}/A_{0,-}=\beta_*\), so
\eqref{eq:Q_minus_affine_exceptional} and
\eqref{eq:Q0_minus_affine_exceptional} give
\[
Q^-=A_-(\mu_{3,*})\bigl[(\mu_1+4)(\mu_2+\beta_*)-8\bigr],
\qquad
Q_0^-=\kappa_*\,Q^-
\]
identically in \((\mu_1,\mu_2)\). Let
\(\boldsymbol{\mu}(\varepsilon)=\boldsymbol{\mu}+\varepsilon e_1\). Then
\(Q^-(\boldsymbol{\mu}(\varepsilon))
=8\varepsilon A_-(\mu_{3,*})/(\mu_1+4)\), which is nonzero for
\(\varepsilon\neq0\) by Lemma~\ref{lem:exceptional_plane_values}. Since
also \(\kappa_*\neq0\), the matrix
\(M(\varepsilon):=M_-(\boldsymbol{\mu}(\varepsilon))\) is invertible for
small \(\varepsilon\neq0\), and
Proposition~\ref{prop:threshold_charge_identity} gives, for
\(x(\varepsilon):=M(\varepsilon)^{-1}v_-\),
\[
\ell_-\bigl(x(\varepsilon);\boldsymbol{\mu}(\varepsilon)\bigr)
=-\frac{Q^-(\boldsymbol{\mu}(\varepsilon))}
{2\pi^2\eta_-Q_0^-(\boldsymbol{\mu}(\varepsilon))}
=\frac{1}{2\pi^2\kappa_*}.
\]
Let \(y\) span \(\ker M\). By Lemma~\ref{lem:exceptional_rank} and
\eqref{eq:adjugate_simple_exceptional},
\(\operatorname{adj}M=\gamma\,y\,(\Lambda(\boldsymbol{\mu})y)^{\mathsf T}\)
with \(\gamma\neq0\), and \(\ell_-(y;\boldsymbol{\mu})=0\) by
Theorem~\ref{thm:threshold_eigenvalue}. Hence
\(\operatorname{adj}(M)v_-=\gamma\,y\,\ell_-(y;\boldsymbol{\mu})=0\). Since
\(\operatorname{adj}M(\varepsilon)\) is a polynomial in \(\varepsilon\) and
\(\det M(\varepsilon)=\kappa_* Q^-(\boldsymbol{\mu}(\varepsilon))\) is a
nonzero multiple of \(\varepsilon\), the vectors
\(x(\varepsilon)=\operatorname{adj}(M(\varepsilon))v_-/\det M(\varepsilon)\)
stay bounded as \(\varepsilon\to0\). Every limit point \(\bar x\) satisfies
\(M\bar x=v_-\) and \(\ell_-(\bar x;\boldsymbol{\mu})=1/(2\pi^2\kappa_*)\).
Every other solution of \(Mx=v_-\) differs from \(\bar x\) by a multiple of
\(y\), on which \(\ell_-\) vanishes. By
\eqref{eq:kappa_closed_form},
\(1/(2\pi^2\kappa_*)=1/(\pi(3\ln2+10-4\pi))\), which proves the assertion for
\(\sigma=-\), since \(\eta_-=-1\).

For \(\sigma=+\) we have \(-\boldsymbol{\mu}\in\mathcal E^-\), and
\eqref{eq:M_plus_reflection} shows that
\(M_+(\boldsymbol{\mu})x=v_+\) if and only if
\(M_-(-\boldsymbol{\mu})Jx=v_-\). In that case
\(\ell_+(x;\boldsymbol{\mu})=v_-^{\mathsf T}J\Lambda(\boldsymbol{\mu})x
=-v_-^{\mathsf T}\Lambda(-\boldsymbol{\mu})Jx
=-\ell_-(Jx;-\boldsymbol{\mu})\), which is the asserted value, since
\(\eta_+=1\).
\end{proof}

\subsection[Complete threshold classification]{Complete threshold classification}
\label{subsec:threshold_classification}
\begin{theorem}[Complete classification of threshold solutions]
\label{thm:threshold_classification}
Let \(\boldsymbol{\mu}\in\mathbb R^3\setminus\{\mathbf0\}\) and
\(\sigma\in\{-,+\}\). The following statements concern
\(H_{\boldsymbol{\mu}}^{\mathrm{ees}}(\mathbf0)\) and solutions in
\(\mathcal B^{\mathrm{ees}}(\mathbb T^2)\).
\begin{enumerate}
\item[\rm (i)] If \(\boldsymbol{\mu}\notin\Gamma^\sigma\), then
\eqref{eq:threshold_distributional_equation} has no nonzero solution in
\(\mathcal B^{\mathrm{ees}}(\mathbb T^2)\); thus \(E_\sigma\) is neither a
threshold resonance nor a threshold eigenvalue.
\item[\rm (ii)] If \(\boldsymbol{\mu}\in\Gamma^\sigma\) and
\(Q_0^\sigma(\boldsymbol{\mu})\neq0\), the solutions form the
one-dimensional space spanned by the virtual-level state \(f_\sigma\) of
Theorem~\ref{thm:generic_threshold_resonance}; \(E_\sigma\) is a threshold
resonance and not a threshold eigenvalue.
\item[\rm (iii)] If \(\boldsymbol{\mu}\in\Gamma^\sigma\) and
\(Q_0^\sigma(\boldsymbol{\mu})=0\), i.e.\
\(\boldsymbol{\mu}\in\mathcal E^\sigma\), the solutions form the
one-dimensional space spanned by the eigenfunction of
Theorem~\ref{thm:threshold_eigenvalue}; \(E_\sigma\) is a simple threshold
eigenvalue and not a threshold resonance.
\end{enumerate}
Thus, within the bounded-profile class of
Definition~\ref{def:threshold_resonance}, a virtual level and a threshold
eigenvalue cannot coexist at the same edge.
\end{theorem}

\begin{proof}
Part (i) is Proposition~\ref{prop:bordered_matrix}. In (ii),
\(M_\sigma(\boldsymbol{\mu})\) is invertible, so
\(N_\sigma(\boldsymbol{\mu})(x,\alpha)^{\mathsf T}=0\) forces
\(x=\alpha M_\sigma(\boldsymbol{\mu})^{-1}v_\sigma=\alpha x_\sigma\), with
\(x_\sigma\) from \eqref{eq:generic_resonance_vector}; the remaining
condition \(\ell_\sigma(x_\sigma;\boldsymbol{\mu})=0\) holds by
Proposition~\ref{prop:threshold_charge_identity}. Hence
\(\ker N_\sigma(\boldsymbol{\mu})=\mathbb C(x_\sigma,1)\), which corresponds
to \(f_\sigma\). In (iii), if
\((x,\alpha)\in\ker N_\sigma(\boldsymbol{\mu})\) with \(\alpha\neq0\), then
\(x/\alpha\) solves \(M_\sigma(\boldsymbol{\mu})x=v_\sigma\) with zero
charge, which contradicts
Proposition~\ref{prop:exceptional_set_structure}. Hence
\(\alpha=0\) and \(x\in\ker M_\sigma(\boldsymbol{\mu})\), which is
one-dimensional by Lemma~\ref{lem:exceptional_rank}
and on which \(\ell_\sigma\) vanishes by
Theorem~\ref{thm:threshold_eigenvalue}. Proposition~\ref{prop:bordered_matrix}\textup{(i)}
translates these statements into the asserted ones.
\end{proof}

The uniqueness at an exceptional point in
Theorem~\ref{thm:threshold_classification}(iii) concerns bounded lattice
profiles in the present symmetry sector. A three-dimensional lattice
model with both a virtual level and an eigenvalue at its lower edge is
given in \cite[Appendix~B]{ALMM:2006}. For the present two-dimensional
model we can also determine the full solution space under the weaker
Sobolev condition of Remark~\ref{rem:sobolev_not_sufficient}.

\begin{corollary}[Threshold solutions in the larger Sobolev class]
\label{cor:sobolev_solutions}
Let \(\boldsymbol{\mu}\ne\mathbf0\), fix \(\sigma\in\{-,+\}\), and put
\(\mathcal W^{\mathrm{ees}}=\bigcap_{s>1}H^{-s,\mathrm{ees}}(\mathbb T^2)\).
For \(H_{\boldsymbol{\mu}}^{\mathrm{ees}}(\mathbf0)\) at \(E_\sigma\),
the space of solutions of \eqref{eq:threshold_distributional_equation}
in \(\mathcal W^{\mathrm{ees}}\) has the following form.
\begin{enumerate}
\item[\rm (i)] If \(Q^\sigma\ne0\), it is one-dimensional, spanned by a
solution whose lattice profile grows logarithmically in absolute value.
\item[\rm (ii)] If \(Q^\sigma=0\) and \(Q_0^\sigma\ne0\), it is
one-dimensional, spanned by the bounded-profile virtual-level state of
Theorem~\ref{thm:generic_threshold_resonance}.
\item[\rm (iii)] If \(Q^\sigma=Q_0^\sigma=0\), it is two-dimensional,
spanned by the threshold eigenfunction and a solution whose lattice
profile grows logarithmically in absolute value.
\end{enumerate}
Consequently, for every nonzero coupling and at both edges there exists
a solution in \(\mathcal W^{\mathrm{ees}}\setminus H^{-1,\mathrm{ees}}(\mathbb T^2)\).
\end{corollary}

\begin{proof}
Write \(D_\sigma=\mathcal E_{\mathbf0}-E_\sigma\). Define a distribution
\(\mathcal G_\sigma\) on smooth test functions \(h\) by
\[
 \langle\mathcal G_\sigma,h\rangle
 =\int_{\mathbb T^2}\frac{h(p)-h(p_\sigma)}{D_\sigma(p)}\,dp
      +d_\sigma h(p_\sigma),
 \qquad d_-=-d_+=3\pi\ln2 .
\]
The integrand is \(O(|p-p_\sigma|^{-1})\) locally, and
\(D_\sigma\mathcal G_\sigma=1\). The constants \(d_\sigma\) are the finite
terms of the scalar free resolvent integral, as computed for \(G(z;0)\)
in Proposition~\ref{prop:matrix_threshold_asymptotics} and transferred to
the upper edge by reflection. Subtracting
\(\varphi_i(p_\sigma)\varphi_j(p_\sigma)\) in that same integral with
numerator \(\varphi_i\varphi_j\) and applying dominated convergence gives
\(\langle\mathcal G_\sigma,\varphi_i\varphi_j\rangle=(C_\sigma)_{ij}\).
With our Fourier convention, the potential-kernel identity in that
proposition and reflection give
\[
 \widehat{\mathcal G}_-(n)
 =\frac{1}{2\pi}\left(d_--\frac{\pi^2}{2}\mathfrak a(n)\right),
 \qquad
 \widehat{\mathcal G}_+(n)=-(-1)^{n_1+n_2}\widehat{\mathcal G}_-(n).
\]
In particular \(\mathcal G_\sigma\in\mathcal W^{\mathrm{ees}}\), since
\(\mathfrak a(n)=(2/\pi)\ln|n|+O(1)\) by Remark~\ref{rem:sobolev_not_sufficient}.

We claim that all solutions in \(\mathcal W^{\mathrm{ees}}\) are
parametrized bijectively by
\[
 M_\sigma x=\alpha v_\sigma,\qquad
 f=\alpha\delta_{p_\sigma}-\Phi_{\boldsymbol{\mu},x}\mathcal G_\sigma .
\]
Indeed, for any solution \(f\) take \(x_j=\langle f,\varphi_j\rangle\).
Then \(D_\sigma(f+\Phi_{\boldsymbol{\mu},x}\mathcal G_\sigma)=0\).
Write \(\Phi=\Phi_{\boldsymbol{\mu},x}\) and \(q=\Phi(p_\sigma)=\ell_\sigma(x;\boldsymbol{\mu})\).
Since \(\nabla\Phi(p_\sigma)=0\), the identity
\(\Phi\mathcal G_\sigma=q\mathcal G_\sigma+(\Phi-q)/D_\sigma\) has a
bounded last term. Thus \(f+\Phi\mathcal G_\sigma\) belongs to
\(\mathcal W^{\mathrm{ees}}\) and is supported at \(p_\sigma\).
As in the proof of Proposition~\ref{prop:bordered_matrix}, its Fourier
coefficients are a polynomial in \(n\) times \(e^{-\mathrm i(p_\sigma,n)}\).
Membership in \(H^{-2}\) forces this polynomial to be constant: a
nonconstant polynomial of degree \(m\) has magnitude at least
\(c|n|^m\) in some open cone for large \(|n|\), and the weighted
square sum with weight \(\langle n\rangle^{-4}\) diverges there.
Hence \(f+\Phi\mathcal G_\sigma=\alpha\delta_{p_\sigma}\).
Taking its four moments gives \(x=\alpha v_\sigma-C_\sigma\Lambda x\).
Conversely, if \(M_\sigma x=\alpha v_\sigma\), the displayed formula
for \(f\) has moments \(x\) and satisfies \(D_\sigma f=-\Phi\).
The moments recover \(x\), and the coefficient of the remaining Dirac
mass then recovers \(\alpha\). When \(q\ne0\), the two Fourier formulas give
\[
 |\widehat f(n)|=\tfrac12|q|\ln|n|+O(1)
 \qquad (|n|\to\infty).
\]
Such a solution lies in every \(H^{-s}\) with \(s>1\) and outside \(H^{-1}\).

If \(Q^\sigma\ne0\), Proposition~\ref{prop:bordered_matrix}(ii) makes
\(N_\sigma\) invertible. For each \(q\in\mathbb C\) there is exactly
one pair satisfying
\(N_\sigma(x,\alpha)^{\mathsf T}=(0,0,0,0,q)^{\mathsf T}\).
The first four equations are \(M_\sigma x=\alpha v_\sigma\) and
the fifth prescribes the charge, proving \textup{(i)}.
In \textup{(ii)}, \(M_\sigma\) is invertible, so
\(x=\alpha M_\sigma^{-1}v_\sigma\), and the charge vanishes by
Proposition~\ref{prop:threshold_charge_identity}. The resulting state
for \(\alpha=1\) is \(\delta_{p_\sigma}+g_\sigma\), \(g_\sigma\in L^2\).
The Dirac mass lies in every \(H^{-s}\) for \(s>1\) and outside \(H^{-1}\).
In \textup{(iii)}, Lemma~\ref{lem:exceptional_rank} gives
\(\dim\ker M_\sigma=1\), and
Proposition~\ref{prop:exceptional_set_structure} gives a solution \(y\)
of \(M_\sigma y=v_\sigma\) with nonzero charge. The pairs \((x_0,0)\)
and \((y,1)\), where \(x_0\) spans \(\ker M_\sigma\), form a basis.
The former gives the eigenfunction by
Theorem~\ref{thm:threshold_classification}(iii), and the latter gives
the logarithmically growing solution.
\end{proof}

\begin{remark}[Choice of the class of threshold solutions]
\label{rem:choice_of_class}
We comment on the bounded class used in
Definition~\ref{def:threshold_resonance}.

\emph{Lattice form.} By Proposition~\ref{prop:bordered_matrix}, every
solution of \eqref{eq:threshold_distributional_equation} in
\(\mathcal B^{\mathrm{ees}}(\mathbb T^2)\) has the form
\(\alpha\delta_{p_\sigma}+g\) with
\(g\in L^{2,\mathrm{ees}}(\mathbb T^2)\). In lattice coordinates this reads
\[
\widehat f(n)=\frac{\alpha}{2\pi}\,e^{-\mathrm i(p_\sigma,n)}+\widehat g(n),
\qquad
\widehat g\in\ell^2(\mathbb Z^2),
\]
that is, a bounded symmetric solution of
\eqref{eq:coordinate_threshold_equation}. It is not square summable
exactly when \(\alpha\neq0\), and then its profile approaches the
constant mode at \(E_-\) and the staggered mode \((-1)^{n_1+n_2}\) at
\(E_+\) (Remark~\ref{rem:lower_upper_virtual_profiles}).

\emph{Comparison with the continuum.} For Schr\"odinger operators on
\(\mathbb R^2\), a zero-energy resonance is a bounded solution of
\(H\psi=0\) that is not square integrable
\cite{JensenNenciu:2001,ErdoganGreen:2013}. One distinguishes s-wave
resonances, which do not decay at infinity, from p-wave resonances,
which decay but are not square integrable; the constant function is the
s-wave resonance of the free Laplacian. By the preceding paragraph,
every virtual-level state in the present sector has a nonzero Bloch
component. Hence only the analogue of the s-wave type occurs, and the
free threshold distribution \(\delta_{p_\sigma}\) plays the role of the
constant function.

\emph{Why a weighted Sobolev condition is not enough.} By
Corollary~\ref{cor:coordinate_virtual_level}, the Fourier coefficients of
a virtual-level state \(f_\sigma\) tend in modulus to \(1/(2\pi)\), so
\(\sum_n\langle n\rangle^{-2s}|\widehat f_\sigma(n)|^2<\infty\) exactly for
\(s>1\). Coefficients with \(|\widehat f(n)|=c\ln|n|+O(1)\), \(c>0\), have
the same property, since
\(\sum_n\langle n\rangle^{-2s}\ln^2(2+|n|)<\infty\) for every \(s>1\).
Both therefore lie in every \(H^{-s}\) with \(s>1\) and outside
\(H^{-1}\), and no power weight separates a bounded profile from a
logarithmically growing one. By
Corollary~\ref{cor:sobolev_solutions}, for every nonzero coupling both
edges admit a nonzero solution in this class, and its growth depends on
the threshold type. Off \(\Gamma^\sigma\) the solution space is spanned
by a solution with logarithmically growing profile, such as the
zero-energy scattering solution of
Remark~\ref{rem:sobolev_not_sufficient}. On
\(\Gamma^\sigma\setminus\mathcal E^\sigma\) it is spanned by the bounded
virtual-level state, and on \(\mathcal E^\sigma\) a logarithmically
growing solution accompanies the threshold eigenfunction. The Sobolev
condition thus imposes no restriction on \(\boldsymbol{\mu}\).
Boundedness of the Fourier coefficients excludes the logarithmically
growing solutions and retains exactly the states described in
Theorem~\ref{thm:threshold_classification}.

\emph{Spectral meaning.} By Theorem~\ref{thm:critical_characterization},
for \(\boldsymbol{\mu}\neq\mathbf0\) a nonzero bounded threshold solution
exists if and only if the off-band count at \(K=\mathbf0\) is not locally
constant at \(\boldsymbol{\mu}\), and if and only if every
\(K\in\mathbb T^2_{\mathrm{diag}}\setminus\{\mathbf0\}\) carries at least
one more eigenvalue on the \(\sigma\)-side. Boundedness is also what the
proof of Theorem~\ref{thm:K_vs_0} uses in the virtual-level case. For a
bounded state \(u\), the cut-off state \(u_R=\chi_Ru\) satisfies
\((Su_R,u_R)\to0\) by \eqref{eq:logarithmic_cutoff_energy} and
\eqref{eq:logarithmic_cutoff_form}. If only
\(|u(n)|=O(\ln(2+|n|))\) is known, the same two formulas bound
\(|(Su_R,u_R)|\) merely by \(O(\ln R)\), and this estimate no longer
yields convergence to zero. This is consistent with
Theorem~\ref{thm:critical_characterization}: off \(\Gamma^\sigma\), where
the Sobolev solutions grow logarithmically, statement \textup{(d)}
fails, while at the exceptional couplings the strict gain comes from the
threshold eigenfunction.
\end{remark}

\section{Spectral comparison at nonzero total quasi-momentum}
\label{sec:nonzero_quasimomentum}

Because the essential spectral band depends on the total
quasi-momentum \(K\), all comparisons are made relative to the moving
band edges
\(E_-(K):=\mathcal E_{\min}(K)\), \(E_+(K):=\mathcal E_{\max}(K)\).

The free dispersion
\[
\mathcal E_K(p)
=
4\sum_{\alpha=1}^2
\left(
1-\cos\frac{K_\alpha}{2}\cos p_\alpha
\right)
\]
is invariant under the coordinate interchange
\((p_1,p_2)\longmapsto(p_2,p_1)\)
if and only if
\(\cos(K_1/2)=\cos(K_2/2)\).
For \(K_1,K_2\in(-\pi,\pi]\), this is equivalent to
\(|K_1|=|K_2|\).
Accordingly, introduce the symmetry-diagonal set
\begin{equation}
\label{eq:symmetry_diagonal_set}
\mathbb T^2_{\mathrm{diag}}
:=
\left\{
K=(K_1,K_2)\in\mathbb T^2:
|K_1|=|K_2|
\right\}.
\end{equation}

For every \(K\in\mathbb T^2_{\mathrm{diag}}\), the subspace
\(L^{2,\mathrm{ees}}(\mathbb T^2)\)
reduces \(H_{\boldsymbol{\mu}}(K)\). We denote the corresponding
restriction by
\(H_{\boldsymbol{\mu}}^{\mathrm{ees}}(K)\).

Set
\begin{equation}
\label{eq:kappa_definition}
\kappa(K)
:=
\cos\frac{|K_1|}{2}
=
\cos\frac{|K_2|}{2},
\qquad
K\in\mathbb T^2_{\mathrm{diag}}.
\end{equation}
Then
\(0\leq\kappa(K)\leq1\),
and
\(\kappa(K)<1\) whenever \(K\neq\mathbf0\).

At \(K=(\pi,\pi)\) on the torus, \(\kappa(K)=0\) and the free band collapses to a single point. The comparison identities below remain valid, with \(n_-\) and \(n_+\) interpreted relative to this common band edge.

It is convenient to introduce the shifted operators
\begin{align}
T_-(K)
&:=
H_{\boldsymbol{\mu}}^{\mathrm{ees}}(K)-E_-(K),
\label{eq:T_minus_K}
\\
T_+(K)
&:=
E_+(K)-H_{\boldsymbol{\mu}}^{\mathrm{ees}}(K),
\label{eq:T_plus_K}
\end{align}
and the nonnegative free operators
\begin{align}
F_-
&:=
H_0^{\mathrm{ees}}(\mathbf0),
\label{eq:F_minus}
\\
F_+
&:=
E_+(\mathbf0)-H_0^{\mathrm{ees}}(\mathbf0).
\label{eq:F_plus}
\end{align}
For every nonzero
\(f\in L^{2,\mathrm{ees}}(\mathbb T^2)\),
\((F_\sigma f,f)>0\), \(\sigma\in\{-,+\}\),
because the corresponding multiplier vanishes only at the single band
extremum \(p_\sigma\), which is a set of Lebesgue measure zero.

For the two-coupling case \(\mu_3=0\),
\cite{LKhKhamidov:2021} bounds the off-band eigenvalue counts of the
full fiber at general \(K\) from below by the corresponding counts at
\(K=\mathbf0\). For the three-coupling full fiber
\(H_{\boldsymbol{\mu}}(K)\) on \(L^{2,\mathrm e}(\mathbb T^2)\),
the inequality
\(n_\pm(H_{\boldsymbol{\mu}}(K))\ge n_\pm(H_{\boldsymbol{\mu}}(\mathbf0))\)
for all \(K\in\mathbb T^2\) is stated in
\cite[Theorem~2.2]{LMA:preprint}, in the normalization of
\eqref{eq:LMA_dictionary}. It also follows directly from
\eqref{eq:fiber_dispersion} and \eqref{eq:band_edges}: since
\(0\le\cos(K_\alpha/2)\le1\),
\[
\begin{aligned}
\mathcal E_K(p)-\mathcal E_{\min}(K)
&=4\sum_{\alpha=1}^2\cos\frac{K_\alpha}{2}\,(1-\cos p_\alpha)
\le\mathcal E_{\mathbf0}(p),\\
\mathcal E_{\max}(K)-\mathcal E_K(p)
&=4\sum_{\alpha=1}^2\cos\frac{K_\alpha}{2}\,(1+\cos p_\alpha)
\le16-\mathcal E_{\mathbf0}(p),
\end{aligned}
\]
and \(V_{\boldsymbol{\mu}}\) does not depend on \(K\), so the min--max
principle applies. The comparison below concerns the
ees sector on \(\mathbb T^2_{\mathrm{diag}}\). Its proof gives the
operator identity \eqref{eq:unified_shifted_operator_identity} used
to obtain the strict inequality at critical couplings.

\begin{theorem}[Comparison principle along the symmetry diagonals]
\label{thm:K_vs_0}
For every
\(\boldsymbol{\mu}\in\mathbb R^3\)
and every
\(K\in\mathbb T^2_{\mathrm{diag}}\),
one has
\begin{equation}
\label{eq:eigenvalue_monotonicity_K}
n_\pm
\bigl(
H_{\boldsymbol{\mu}}^{\mathrm{ees}}(K)
\bigr)
\geq
n_\pm
\bigl(
H_{\boldsymbol{\mu}}^{\mathrm{ees}}(\mathbf0)
\bigr).
\end{equation}

Fix \(\sigma\in\{-,+\}\) and suppose that \(\boldsymbol{\mu}\ne\mathbf0\)
and \(E_\sigma(\mathbf0)\) is a threshold eigenvalue or a virtual level of
\(H_{\boldsymbol{\mu}}^{\mathrm{ees}}(\mathbf0)\). Then, for every
\(K\in\mathbb T^2_{\mathrm{diag}}\setminus\{\mathbf0\}\),
\begin{equation}
\label{eq:strict_eigenvalue_monotonicity_K}
n_\sigma
\bigl(
H_{\boldsymbol{\mu}}^{\mathrm{ees}}(K)
\bigr)
\geq
n_\sigma
\bigl(
H_{\boldsymbol{\mu}}^{\mathrm{ees}}(\mathbf0)
\bigr)
+1.
\end{equation}
\end{theorem}

\begin{proof}
For \(K\in\mathbb T^2_{\mathrm{diag}}\), the definition of \(\kappa(K)\) gives the
exact identities
\begin{align}
\mathcal E_K(p)-E_-(K)
&=
\kappa(K)\mathcal E_{\mathbf0}(p),
\label{eq:lower_shifted_dispersion_identity}
\\
E_+(K)-\mathcal E_K(p)
&=
\kappa(K)
\bigl(
E_+(\mathbf0)-\mathcal E_{\mathbf0}(p)
\bigr).
\label{eq:upper_shifted_dispersion_identity}
\end{align}
Since the interaction \(V_{\boldsymbol{\mu}}^{\mathrm{ees}}\) is
independent of \(K\), these identities imply
\begin{align}
H_{\boldsymbol{\mu}}^{\mathrm{ees}}(K)-E_-(K)
={}&
H_{\boldsymbol{\mu}}^{\mathrm{ees}}(\mathbf0)-E_-(\mathbf0)
\nonumber\\
&-
\bigl(1-\kappa(K)\bigr)
H_0^{\mathrm{ees}}(\mathbf0),
\label{eq:lower_shifted_operator_identity}
\\
E_+(K)-H_{\boldsymbol{\mu}}^{\mathrm{ees}}(K)
={}&
E_+(\mathbf0)-H_{\boldsymbol{\mu}}^{\mathrm{ees}}(\mathbf0)
\nonumber\\
&-
\bigl(1-\kappa(K)\bigr)
\bigl(
E_+(\mathbf0)-H_0^{\mathrm{ees}}(\mathbf0)
\bigr).
\label{eq:upper_shifted_operator_identity}
\end{align}
Equivalently,
\begin{equation}
\label{eq:unified_shifted_operator_identity}
T_\sigma(K)
=
T_\sigma(\mathbf0)
-
\bigl(1-\kappa(K)\bigr)F_\sigma,
\qquad
\sigma\in\{-,+\}.
\end{equation}

Since \(F_\sigma\geq0\),
\(T_\sigma(K)\leq T_\sigma(\mathbf0)\)
in the sense of quadratic forms. The min--max principle therefore
gives \eqref{eq:eigenvalue_monotonicity_K}.

To prove the strict estimate, fix \(K\in\mathbb T^2_{\mathrm{diag}}\setminus\{\mathbf0\}\)
and write \(\delta_K=1-\kappa(K)>0\). Let
\(\mathcal N_\sigma\) be the negative spectral subspace of
\(T_\sigma(\mathbf0)\). Its dimension is
\(\zeta=n_\sigma(H_{\boldsymbol{\mu}}^{\mathrm{ees}}(\mathbf0))\).
If \(E_\sigma(\mathbf0)\) is a threshold eigenvalue, choose a nonzero
\(\psi_\sigma\in\ker T_\sigma(\mathbf0)\). The form of \(T_\sigma(\mathbf0)\)
is nonpositive on \(\mathcal N_\sigma\oplus\mathbb C \psi_\sigma\).
Since \((F_\sigma f,f)>0\) for every nonzero \(f\), the form of
\(T_\sigma(K)\) is strictly negative on this subspace by
\eqref{eq:unified_shifted_operator_identity}. The min--max principle
gives \eqref{eq:strict_eigenvalue_monotonicity_K}.

Suppose now that \(E_\sigma(\mathbf0)\) is a virtual level. Work in
lattice coordinates and, for \(\sigma=+\), conjugate by multiplication by
\((-1)^{n_1+n_2}\). This multiplication preserves the symmetries of the
sector. In these coordinates \(F_\sigma\) becomes the operator \(L\)
given by
\[
(Lv)(n)=8v(n)-2\sum_{|s|_1=1}v(n+s),
\]
and \(T_\sigma(\mathbf0)\) becomes \(S=L+W_\sigma\), where \(W_-\) is
multiplication by \(\widehat v_{\boldsymbol{\mu}}\) and \(W_+\) by
\(-\widehat v_{\boldsymbol{\mu}}\); for \(\sigma=+\), substituting
\(\widehat f(n)=(-1)^{n_1+n_2}u(n)\) into
\eqref{eq:coordinate_threshold_equation} with \(E_+=16\) gives
\((L-\widehat v_{\boldsymbol{\mu}})u=0\). Let \(\mathcal N\) be the image of
\(\mathcal N_\sigma\) under this unitary change of coordinates. By
Theorem~\ref{thm:threshold_classification}\textup{(ii)}, every
virtual-level state is a multiple of the state \(f_\sigma\) of
Theorem~\ref{thm:generic_threshold_resonance}. Hence, by
Corollary~\ref{cor:coordinate_virtual_level} and
\eqref{eq:coordinate_threshold_equation}, the virtual level gives a
bounded symmetric sequence \(u=u_\infty+w\), where \(u_\infty\) is a
nonzero constant and \(w\in\ell^2(\mathbb Z^2)\), satisfying \(Su=0\)
pointwise.
The sequence \(u\) is nonconstant. Indeed, a nonzero constant solution
would require \(W_\sigma=0\), contrary to
\(\boldsymbol{\mu}\ne\mathbf0\).

Let \(R\ge2\), and define the radial cutoff
\[
\chi_R(n)=
\begin{cases}
1, & |n|\le R,\\[1mm]
\dfrac{\ln(R^2/|n|)}{\ln R}, & R<|n|<R^2,\\[1mm]
0, & |n|\ge R^2.
\end{cases}
\qquad u_R=\chi_Ru.
\]
Since \(\chi_R\) depends only on \(|n|\), the sequence \(u_R\) is
finitely supported and has the same symmetries as \(u\); hence it
belongs to the sector.
Write \(n\sim m\) for nearest neighbors, with each edge counted once
in sums over \(\{n,m\}\). For an edge meeting the cutoff annulus,
\[
|\chi_R(n)-\chi_R(m)|
\le \frac{C}{(1+|n|)\ln R}.
\]
The number of lattice points with \(j\le |n|<j+1\) is \(O(j+1)\).
Summation over the annulus enlarged by one lattice step gives
\begin{equation}
\label{eq:logarithmic_cutoff_energy}
\sum_{\{n,m\}:\,n\sim m}|\chi_R(n)-\chi_R(m)|^2=O((\ln R)^{-1}).
\end{equation}
Since \(W_\sigma\) commutes with \(\chi_R\) and \(Su=0\), one has
\(S u_R=[L,\chi_R]u\). The boundedness of \(u\), the finite number
of neighbors of each site and \eqref{eq:logarithmic_cutoff_energy}
give \(\|S u_R\|_2\to0\). In particular,
\((S u_R,v)\to0\) for each \(v\in\mathcal N\).
For the diagonal term, expansion over edges and the identity
\(\operatorname{Re}\sum_n (Su)(n)\overline{u(n)}\chi_R(n)^2=0\) give
\begin{equation}
\label{eq:logarithmic_cutoff_form}
(Su_R,u_R)=
2\sum_{\{n,m\}:\,n\sim m}
|\chi_R(n)-\chi_R(m)|^2
\operatorname{Re}\bigl(u(n)\overline{u(m)}\bigr)
\longrightarrow0.
\end{equation}

For a sequence \(v\), let \(\nabla v\) be its differences along the
nearest-neighbor edges, oriented in the two positive coordinate
directions. Then \((Lv,v)=2\|\nabla v\|_2^2\) for \(v\in\ell^2\).
Also \(\nabla u=\nabla w\) is square summable, and
\(\nabla u_R\to\nabla u\) in the edge \(\ell^2\) space. In the
discrete product rule, the term with \((\chi_R-1)\nabla u\) tends to
zero by dominated convergence, while the term with \(u\nabla\chi_R\)
tends to zero by \eqref{eq:logarithmic_cutoff_energy}. As \(u\) is
nonconstant, \(\|\nabla u\|_2>0\).

By \eqref{eq:unified_shifted_operator_identity}, \(T_\sigma(K)\)
becomes \(S-\delta_K L\). Its form pulled back to
\(\mathcal N\times\mathbb C\) by \((v,a)\mapsto v+a u_R\) converges
in matrix norm to the form
\[
(v,a)\longmapsto (Sv,v)-2\delta_K\|\nabla v+a\nabla u\|_2^2.
\]
Indeed, all matrix entries converge by the estimates for \(S u_R\)
and \(\nabla u_R\), and the coefficient space is finite-dimensional.
The limit is strictly negative for \(v\ne0\) since \(S\) is strictly
negative on \(\mathcal N\). For \(v=0\) and \(a\ne0\), it is strictly
negative since \(\delta_K>0\) and \(\|\nabla u\|_2>0\).
Thus the pulled-back form is negative definite for sufficiently large
\(R\), so the map \((v,a)\mapsto v+a u_R\) is injective and its image is a
\((\zeta+1)\)-dimensional negative subspace. The min--max principle
now yields \eqref{eq:strict_eigenvalue_monotonicity_K}.
\end{proof}

\begin{corollary}[Consequences for the discrete eigenvalue counts]
\label{cor:comparison_resonance}
Let \(\zeta\in\{0,1,2,3,4\}\), and set \(\Sigma_4^\pm=\varnothing\).
\begin{enumerate}
\item[\rm (i)]
If
\(\boldsymbol{\mu} \in \mathcal C_\zeta^\pm \cup \Sigma_\zeta^\pm\),
then
\(n_\pm \bigl(H_{\boldsymbol{\mu}}^{\mathrm{ees}}(K)\bigr) \geq\zeta\)
for every \(K\in\mathbb T^2_{\mathrm{diag}}\).

\item[\rm (ii)]
If
\(\boldsymbol{\mu} \in \Sigma_\zeta^\pm\setminus\{\mathbf0\}\),
then
\(n_\pm \bigl(H_{\boldsymbol{\mu}}^{\mathrm{ees}}(K)\bigr) \geq\zeta+1\)
for every \(K\in\mathbb T^2_{\mathrm{diag}}\setminus\{\mathbf0\}\).

\item[\rm (iii)]
Suppose that \(n_-\ge\zeta_-\) and \(n_+\ge\zeta_+\) are lower bounds
obtained from \({\rm (i)}\) or \({\rm (ii)}\), with
\(\zeta_-+\zeta_+=4\).
Then these lower bounds are exact for every nonzero
\(K\in\mathbb T^2_{\mathrm{diag}}\), because
\[
n_-
\bigl(H_{\boldsymbol{\mu}}^{\mathrm{ees}}(K)\bigr)
+
n_+
\bigl(H_{\boldsymbol{\mu}}^{\mathrm{ees}}(K)\bigr)
\leq
\operatorname{rank}V_{\boldsymbol{\mu}}^{\mathrm{ees}}
\leq4.
\]
\end{enumerate}
\end{corollary}

\begin{proof}
For (i), use \eqref{eq:eigenvalue_monotonicity_K} and the definitions of
the counting sets. In (ii), Theorem~\ref{thm:threshold_classification}
gives a threshold eigenvalue or a virtual level, so
\eqref{eq:strict_eigenvalue_monotonicity_K} applies. The rank bound
in (iii) follows from the min--max principle at the band edges for
\(K\in\mathbb T^2_{\mathrm{diag}}\).
\end{proof}

\begin{corollary}[Algebraic and spectral criticality]
\label{cor:spectral_criticality_equivalence}
For each \(\sigma\in\{-,+\}\), the set of couplings that are spectrally
critical at \(E_\sigma\) for \(H_{\boldsymbol{\mu}}^{\mathrm{ees}}(\mathbf0)\)
is \(\Gamma^\sigma\). Moreover, for every
\(\boldsymbol{\mu}\in\Gamma^\sigma\setminus\{\mathbf0\}\) and \(r>1\),
\[
n_\sigma\bigl(H_{r\boldsymbol{\mu}}^{\mathrm{ees}}(\mathbf0)\bigr)
\ge
n_\sigma\bigl(H_{\boldsymbol{\mu}}^{\mathrm{ees}}(\mathbf0)\bigr)+1 .
\]
\end{corollary}

\begin{proof}
Proposition~\ref{prop:spectral_criticality_necessary} gives one inclusion.
To prove the converse at a nonzero coupling, write
\(T_\sigma(K;\boldsymbol{\mu})\) for the shifted operator
in \eqref{eq:T_minus_K}--\eqref{eq:T_plus_K}, displaying its coupling
explicitly. By \eqref{eq:unified_shifted_operator_identity} and the
linearity of the interaction in \(\boldsymbol{\mu}\), for
\(K\in\mathbb T^2_{\mathrm{diag}}\) with \(\kappa(K)>0\) one has
\begin{equation}
\label{eq:scaling_identity}
T_\sigma(K;\boldsymbol{\mu})
=\kappa(K)T_\sigma(\mathbf0;\boldsymbol{\mu}/\kappa(K)).
\end{equation}
The two operators in this identity have the same number of negative
eigenvalues, so that
\begin{equation}
\label{eq:scaling_counts}
n_\sigma\bigl(H_{\boldsymbol{\mu}}^{\mathrm{ees}}(K)\bigr)
=n_\sigma\bigl(H_{\boldsymbol{\mu}/\kappa(K)}^{\mathrm{ees}}(\mathbf0)\bigr).
\end{equation}
Given \(r>1\), choose \(K=(k,k)\) with \(k=2\arccos(1/r)\).
Then \(K\in\mathbb T^2_{\mathrm{diag}}\setminus\{\mathbf0\}\),
\(\kappa(K)=1/r\), and \eqref{eq:scaling_counts} gives
\(n_\sigma\bigl(H_{r\boldsymbol{\mu}}^{\mathrm{ees}}(\mathbf0)\bigr)
=n_\sigma\bigl(H_{\boldsymbol{\mu}}^{\mathrm{ees}}(K)\bigr)\). At a nonzero point
of \(\Gamma^\sigma\), Theorem~\ref{thm:threshold_classification}
gives a virtual level or a threshold eigenvalue. The strict estimate
\eqref{eq:strict_eigenvalue_monotonicity_K} therefore proves the asserted
inequality. Letting \(r\downarrow1\) gives spectral criticality.

At the origin, \(Q^\sigma(\mathbf0)=0\) and \(Q_0^\sigma(\mathbf0)=1\).
By \eqref{eq:threshold_polynomials}, the curve
\(\boldsymbol{\mu}(t)=(t,0,0)\) is transverse to either surface there.
Proposition~\ref{prop:generic_transverse_crossing} gives spectral
criticality at the origin.
\end{proof}

The results of Sections~\ref{sec:threshold} and~\ref{sec:nonzero_quasimomentum}
give four descriptions of the critical surfaces away from the origin.

\begin{theorem}[Characterizations of the critical surfaces]
\label{thm:critical_characterization}
Let \(\sigma\in\{-,+\}\) and
\(\boldsymbol{\mu}\in\mathbb R^3\setminus\{\mathbf0\}\). The following
statements are equivalent.
\begin{enumerate}
\item[\rm (a)] \(\boldsymbol{\mu}\in\Gamma^\sigma\), that is,
\(Q^\sigma(\boldsymbol{\mu})=0\).
\item[\rm (b)] The threshold equation
\eqref{eq:threshold_distributional_equation} has a nonzero solution in
\(\mathcal B^{\mathrm{ees}}(\mathbb T^2)\); equivalently, \(E_\sigma\) is a
virtual level or a threshold eigenvalue of
\(H_{\boldsymbol{\mu}}^{\mathrm{ees}}(\mathbf0)\).
\item[\rm (c)] \(H_{\boldsymbol{\mu}}^{\mathrm{ees}}(\mathbf0)\) is
spectrally critical at \(E_\sigma\).
\item[\rm (d)] For every
\(K\in\mathbb T^2_{\mathrm{diag}}\setminus\{\mathbf0\}\),
\[
n_\sigma\bigl(H_{\boldsymbol{\mu}}^{\mathrm{ees}}(K)\bigr)
\ge
n_\sigma\bigl(H_{\boldsymbol{\mu}}^{\mathrm{ees}}(\mathbf0)\bigr)+1 .
\]
\end{enumerate}
By contrast, for every \(\boldsymbol{\mu}\neq\mathbf0\) the threshold
equation at \(E_\sigma\) has a solution in
\(\bigl(\bigcap_{s>1}H^{-s,\mathrm{ees}}(\mathbb T^2)\bigr)\setminus
H^{-1,\mathrm{ees}}(\mathbb T^2)\) by
Corollary~\ref{cor:sobolev_solutions}. The existence of such a solution
therefore imposes no condition on \(\boldsymbol{\mu}\).
\end{theorem}

\begin{proof}
The equivalence of (a) and (b) is the last assertion of
Proposition~\ref{prop:bordered_matrix}, and the equivalence of (a) and
(c) is Corollary~\ref{cor:spectral_criticality_equivalence}. If (a)
holds, Theorem~\ref{thm:threshold_classification} shows that \(E_\sigma\)
is a virtual level or a threshold eigenvalue, and
Theorem~\ref{thm:K_vs_0} gives (d).

Conversely, suppose that \(\boldsymbol{\mu}\notin\Gamma^\sigma\). By
Theorem~\ref{thm:global_eigenvalue_classification}, \(\boldsymbol{\mu}\)
lies in an open component \(\mathcal C_\zeta^\sigma\), on which
\(n_\sigma\bigl(H_{\boldsymbol{\nu}}^{\mathrm{ees}}(\mathbf0)\bigr)=\zeta\).
Choose \(r>1\) with \(r\boldsymbol{\mu}\in\mathcal C_\zeta^\sigma\), and
put \(K=(k,k)\) with \(k=2\arccos(1/r)\). Then
\(K\in\mathbb T^2_{\mathrm{diag}}\setminus\{\mathbf0\}\),
\(\kappa(K)=1/r\), and \eqref{eq:scaling_counts} gives
\(n_\sigma\bigl(H_{\boldsymbol{\mu}}^{\mathrm{ees}}(K)\bigr)
=n_\sigma\bigl(H_{r\boldsymbol{\mu}}^{\mathrm{ees}}(\mathbf0)\bigr)
=\zeta=n_\sigma\bigl(H_{\boldsymbol{\mu}}^{\mathrm{ees}}(\mathbf0)\bigr)\).
Thus (d) fails.
\end{proof}

\section{Simultaneous algebraic criticality at the two band edges}
\label{sec:intersection}

We now characterize the set
\begin{equation}
\label{eq:simultaneous_critical_set}
\Gamma^-\cap\Gamma^+
=
\left\{
\boldsymbol{\mu}\in\mathbb R^3:
Q^-(\boldsymbol{\mu})
=
Q^+(\boldsymbol{\mu})
=
0
\right\}.
\end{equation}
It consists of coupling parameters that are algebraically critical at
both band edges. For every nonzero point of this set, the actual threshold
type at each edge is determined separately by
Theorem~\ref{thm:threshold_classification}.

\subsection{Elimination of the first coupling parameter}

Taking the difference and the sum of
\(Q^-\) and \(Q^+\), we see that the simultaneous system
\(Q^-(\boldsymbol{\mu}) = Q^+(\boldsymbol{\mu}) = 0\)
is equivalent to the pair of affine equations
\begin{equation}
\label{sys:decoupled_main}
\begin{cases}
a_1(\mu_2,\mu_3)\mu_1
+
b_1(\mu_2,\mu_3)
=
0,
\\[1mm]
a_2(\mu_2,\mu_3)\mu_1
+
b_2(\mu_2,\mu_3)
=
0,
\end{cases}
\end{equation}
where
\begin{align}
a_1(\mu_2,\mu_3)
&=
1
+
\frac{40-12\pi}{3\pi}
\mu_2\mu_3
+
\frac{32-10\pi}{\pi}
\mu_3^2,
\label{eq:a1_definition}
\\
b_1(\mu_2,\mu_3)
&=
2\mu_2
+
4\mu_3
+
\frac{16-5\pi}{\pi}
\mu_2\mu_3^2,
\label{eq:b1_definition}
\\
a_2(\mu_2,\mu_3)
&=
\frac12\mu_2
+
\frac{80-21\pi}{3\pi}
\mu_3
+
\frac{16-5\pi}{4\pi}
\mu_2\mu_3^2,
\label{eq:a2_definition}
\\
b_2(\mu_2,\mu_3)
&=
\frac{160-48\pi}{3\pi}
\mu_2\mu_3
+
\frac{96-30\pi}{\pi}
\mu_3^2.
\label{eq:b2_definition}
\end{align}

Eliminating \(\mu_1\) from
\eqref{sys:decoupled_main} gives
\begin{equation}
\label{eq:projected_polynomial_definition}
F_{\mathrm{proj}}(\mu_2,\mu_3)
:=
a_2b_1-a_1b_2.
\end{equation}
A direct simplification yields
\begin{align}
F_{\mathrm{proj}}(\mu_2,\mu_3)
={}&
\mu_2^2
+
4\mu_2\mu_3
+
\frac{32+6\pi}{3\pi}\mu_3^2
\nonumber\\
&-
\alpha_1\mu_2^2\mu_3^2
-
\frac{10(16-5\pi)^2}{\pi^2}
\mu_2\mu_3^3
\nonumber\\
&-
\frac{12(16-5\pi)^2}{\pi^2}
\mu_3^4
+
\frac{(16-5\pi)^2}{4\pi^2}
\mu_2^2\mu_3^4,
\label{eq:projected_curve}
\end{align}
where
\begin{equation}
\label{eq:alpha1_corrected}
\alpha_1
=
\frac{
621\pi^2-3984\pi+6400
}{
9\pi^2
}.
\end{equation}

\begin{remark}[Compatibility after elimination]
\label{rem:resultant_qualification}

The equation
\[
F_{\mathrm{proj}}(\mu_2,\mu_3)=0
\]
is necessary for solvability of
\eqref{sys:decoupled_main}. It is also sufficient whenever
\(\bigl( a_1(\mu_2,\mu_3), a_2(\mu_2,\mu_3) \bigr) \neq (0,0)\).

If
\(a_1=a_2=0\),
then the elimination equation vanishes automatically, and one must
return to the original affine system. Thus the algebraic resultant
curve may contain projected points that do not lift to
\(\Gamma^-\cap\Gamma^+\). Such points do occur: eliminating \(\mu_2\)
from \(a_1=a_2=0\) gives the quadratic equation
\[
18(16-5\pi)^2t^2+\bigl(45\pi(16-5\pi)-4(40-12\pi)(80-21\pi)\bigr)t
+18\pi^2=0,
\qquad t=\mu_3^2,
\]
whose roots are \(t\approx2.100\) and \(t\approx55.10\). This gives four
points, and by Lemma~\ref{lem:no_exceptional_vertical_fibers} below
\((b_1,b_2)\neq(0,0)\) at each of them; near these points the lift
\(\mu_1^*\) below is unbounded. These numerical values are given only
for orientation.
\end{remark}

Define the admissible projected set by
\begin{equation}
\label{eq:admissible_projected_set}
\mathcal P_{\mathrm{adm}}
:=
\left\{
(\mu_2,\mu_3)\in\mathbb R^2:
\operatorname{rank}
\begin{pmatrix}
a_1\\
a_2
\end{pmatrix}
=
\operatorname{rank}
\begin{pmatrix}
a_1&-b_1\\
a_2&-b_2
\end{pmatrix}
\right\}.
\end{equation}
Equivalently,
\(\mathcal P_{\mathrm{adm}}\) consists of the points satisfying
\(F_{\mathrm{proj}}=0\), \((a_1,a_2)\neq(0,0)\),
together with any points for which
\(a_1=a_2=b_1=b_2=0\).

Whenever
\((a_1,a_2)\neq(0,0)\),
the lift to the full coupling space is unique:
\begin{equation}
\label{eq:piecewise_lifting_function}
\mu_1^*(\mu_2,\mu_3)
=
\begin{cases}
-\dfrac{b_1}{a_1},
&
a_1\neq0,
\\[3mm]
-\dfrac{b_2}{a_2},
&
a_1=0,\quad a_2\neq0.
\end{cases}
\end{equation}
In particular, if \(a_1\neq0\), then
\begin{equation}
\label{eq:mu1_expressed}
\mu_1^*(\mu_2,\mu_3)
=
-
\frac{
2\mu_2+4\mu_3+
\dfrac{16-5\pi}{\pi}\mu_2\mu_3^2
}{
1+
\dfrac{40-12\pi}{3\pi}\mu_2\mu_3+
\dfrac{32-10\pi}{\pi}\mu_3^2
}.
\end{equation}

\begin{lemma}[Absence of vertical components]
\label{lem:no_exceptional_vertical_fibers}

The system
\(a_1=a_2=b_1=b_2=0\)
has no real solution. Consequently, no full line parallel to the
\(\mu_1\)-axis is contained in
\(\Gamma^-\cap\Gamma^+\).
\end{lemma}

\begin{proof}

Suppose that
\(a_1=a_2=b_1=b_2=0\).
If
\(\mu_3=0\),
then
\(a_1=1\),
which is impossible. Hence
\(\mu_3\neq0\).

From
\(b_2=0\)
we obtain
\begin{equation}
\label{eq:mu2_vertical_fiber}
\mu_2
=
\frac{
9(5\pi-16)
}{
8(10-3\pi)
}
\mu_3.
\end{equation}
Substituting \eqref{eq:mu2_vertical_fiber} into
\(b_1=0\) determines \(\mu_3^2\). Using this relation in \(a_1\)
gives
\(a_1=16(3\pi-10)/(9(5\pi-16))\).
Since
\(3\pi-10\neq0\), \(5\pi-16\neq0\),
we have
\(a_1\neq0\),
a contradiction.
\end{proof}

The preceding lemma shows that every admissible projected point has
\((a_1,a_2)\neq(0,0)\).
Thus every admissible point has a unique lift.

\begin{theorem}[Exact characterization of simultaneous algebraic criticality]
\label{thm:exact_intersection}

The simultaneous lower- and upper-threshold algebraic critical set is the graph
\begin{equation}
\label{eq:exact_intersection}
\Gamma^-\cap\Gamma^+
=
\left\{
\bigl(
\mu_1^*(\mu_2,\mu_3),
\mu_2,\mu_3
\bigr):
(\mu_2,\mu_3)\in
\mathcal P_{\mathrm{adm}}
\right\},
\end{equation}
where \(\mu_1^*\) is given by
\eqref{eq:piecewise_lifting_function}.
\end{theorem}

\begin{proof}

For fixed \((\mu_2,\mu_3)\),
system~\eqref{sys:decoupled_main} consists of two affine equations in
the single unknown \(\mu_1\). The rank condition in
\eqref{eq:admissible_projected_set} is therefore necessary and
sufficient for solvability.

By Lemma~\ref{lem:no_exceptional_vertical_fibers}, the case
\(a_1=a_2=b_1=b_2=0\)
does not occur. Hence every admissible projected point satisfies
\((a_1,a_2)\neq(0,0)\),
and the solution for \(\mu_1\) is unique. It is given by
\eqref{eq:piecewise_lifting_function}. This proves
\eqref{eq:exact_intersection}.
\end{proof}

\begin{remark}[Explicit branches]
\label{rem:projected_branches}
By \eqref{eq:projected_curve}, \(F_{\mathrm{proj}}\) is quadratic in
\(\mu_2\), with coefficients that are polynomials of degree at most four
in \(\mu_3\). Solving for \(\mu_2\) gives explicit branches of the
projected curve, and Theorem~\ref{thm:exact_intersection} lifts each
admissible point uniquely. The global geometry of this set is not
needed for the threshold classification.
\end{remark}

\subsection{Spectral restrictions and simultaneous threshold states}

Recall the critical subsets with fixed eigenvalue count
\[
\Sigma_i^-
=
\left\{
\boldsymbol{\mu}\in\Gamma^-:
n_-\bigl(
H_{\boldsymbol{\mu}}^{\mathrm{ees}}(\mathbf0)
\bigr)
=
i
\right\},
\qquad
i=0,1,2,3,
\]
and
\[
\Sigma_j^+
=
\left\{
\boldsymbol{\mu}\in\Gamma^+:
n_+\bigl(
H_{\boldsymbol{\mu}}^{\mathrm{ees}}(\mathbf0)
\bigr)
=
j
\right\},
\qquad
j=0,1,2,3.
\]
By Theorem~\ref{thm:global_eigenvalue_classification},
\(\Sigma_i^-=\Gamma_{i+1}^-\) and \(\Sigma_j^+=\Gamma_{j+1}^+\).

\begin{proposition}[Restriction on simultaneous eigenvalue counts]
\label{prop:admissible_indices}

Suppose that
\(\boldsymbol{\mu} \in \Sigma_i^-\cap\Sigma_j^+\).
Then
\begin{equation}
\label{eq:simultaneous_index_restriction}
i+j\leq2.
\end{equation}
\end{proposition}

\begin{proof}
If \(\boldsymbol{\mu}=\mathbf0\), then \(i=j=0\). Otherwise,
Theorem~\ref{thm:threshold_classification} gives a threshold eigenvalue
or a virtual level at each edge. Fix
\(K\in\mathbb T^2_{\mathrm{diag}}\setminus\{\mathbf0\}\).
By Theorem~\ref{thm:K_vs_0},
\(n_- \bigl( H_{\boldsymbol{\mu}}^{\mathrm{ees}}(K) \bigr) \geq i+1\),
and
\(n_+ \bigl( H_{\boldsymbol{\mu}}^{\mathrm{ees}}(K) \bigr) \geq j+1\).
On the other hand,
\[
n_-
\bigl(
H_{\boldsymbol{\mu}}^{\mathrm{ees}}(K)
\bigr)
+
n_+
\bigl(
H_{\boldsymbol{\mu}}^{\mathrm{ees}}(K)
\bigr)
\leq
\operatorname{rank}
V_{\boldsymbol{\mu}}^{\mathrm{ees}}
\leq4.
\]
Therefore,
\(i+j+2\leq4\),
which proves
\(i+j\leq2\).
\end{proof}

\begin{lemma}[Mixed threshold points]
\label{lem:mixed_threshold_points}
Put \(A_*:=A_-(-\mu_{3,*})\), \(B_*:=B_-(-\mu_{3,*})\) and
\(G_*:=B_*+\beta_*A_*\). Then \(A_*>0\) and \(G_*>4A_*\). Consequently,
the equation
\begin{equation}
\label{eq:mixed_quadratic}
A_*y^2-G_*y+G_*=0
\end{equation}
has two distinct positive roots \(y_1<y_2\), and
\begin{equation}
\label{eq:mixed_points}
\mathcal E^-\cap\Gamma^+=\{\boldsymbol{\mu}^{(1)},\boldsymbol{\mu}^{(2)}\},
\qquad
\boldsymbol{\mu}^{(k)}
:=\Bigl(\frac{8}{y_k}-4,\;y_k-\beta_*,\;\mu_{3,*}\Bigr),
\end{equation}
while \(\mathcal E^+\cap\Gamma^-=\{-\boldsymbol{\mu}^{(1)},-\boldsymbol{\mu}^{(2)}\}\).
The two pairs lie in the disjoint planes
\(\mu_3=\mu_{3,*}\) and \(\mu_3=-\mu_{3,*}\), respectively.
Moreover, \(\mu^{(1)}_1+\mu^{(2)}_1=0\).
\end{lemma}

\begin{proof}
Let \(\boldsymbol{\mu}\in\mathcal E^-\). By \eqref{eq:lower_exceptional_set},
\(\mu_3=\mu_{3,*}\), and \(y:=\mu_2+\beta_*\) satisfies \(y\neq0\) and
\(\mu_1+4=8/y\); hence \(4-\mu_1=8(y-1)/y\). By
Corollary~\ref{cor:threshold_polynomial_symmetry} and
\eqref{eq:Q_minus_affine_exceptional},
\(Q^+(\boldsymbol{\mu})=Q^-(-\boldsymbol{\mu})
=(4-\mu_1)(B_*-A_*\mu_2)-8A_*\). Since
\(B_*-A_*\mu_2=G_*-A_*y\), we obtain
\[
Q^+(\boldsymbol{\mu})
=\frac8y\bigl[(y-1)(G_*-A_*y)-A_*y\bigr]
=-\frac8y\bigl(A_*y^2-G_*y+G_*\bigr).
\]
Conversely, for every nonzero root \(y\) of \eqref{eq:mixed_quadratic},
the point \((8/y-4,\,y-\beta_*,\,\mu_{3,*})\) lies in \(\mathcal E^-\) by
\eqref{eq:lower_exceptional_set}, and \(Q^+\) vanishes there by the same
computation. Hence \(\boldsymbol{\mu}\mapsto\mu_2+\beta_*\) is a bijection
of \(\mathcal E^-\cap\Gamma^+\) onto the set of nonzero real roots of
\eqref{eq:mixed_quadratic}.

We now determine the signs. With \(D=27\pi-86\) and
\(q=39\pi^2-232\pi+344\) as in Lemma~\ref{lem:exceptional_plane_values},
substitution of \(s=-\mu_{3,*}=-3\pi/D\) into
\eqref{eq:A_minus_exceptional} and \eqref{eq:B_minus_exceptional} gives
\[
\begin{aligned}
4D^2A_*&=2D^2-4(40-12\pi)D+9\pi(16-5\pi)=2709\pi^2-17592\pi+28552,\\
D^2B_*&=D^2-(80-21\pi)D+9\pi(32-10\pi)=1206\pi^2-8322\pi+14276 .
\end{aligned}
\]
By \eqref{eq:beta_exceptional},
\(q(\beta_*-4)=8(12\pi^2-65\pi+86)-4q=-4(15\pi^2-102\pi+172)\). Hence
\[
D^2q\,(G_*-4A_*)
=q\,D^2B_*-(15\pi^2-102\pi+172)\,4D^2A_*
=\pi\,h(\pi),
\]
where a direct expansion gives
\(h(x)=6399x^3-64152x^2+213720x-236672\).

We use only \(3.14<\pi<3.15\). The quadratic polynomial
\(2709x^2-17592x+28552\) is decreasing for \(x<3.2\), so its value at
\(\pi\) exceeds its value \(17.2525\) at \(x=3.15\); thus \(A_*>0\). Since
\(h''(x)=38394x-128304<0\) for \(x<3.3\), the cubic \(h\) is concave on
\([3.14,3.15]\), and therefore
\(h(\pi)\ge\min\{h(3.14),h(3.15)\}=\min\{3.303256,\,4.124125\}>0\).
As \(q>0\) by Lemma~\ref{lem:exceptional_plane_values}, it follows that
\(G_*-4A_*>0\). In particular \(G_*>0\), the discriminant
\(G_*(G_*-4A_*)\) of \eqref{eq:mixed_quadratic} is positive, and the
two roots have the positive sum and product \(G_*/A_*\). This proves
\eqref{eq:mixed_points}. The equality of sum and product gives
\(1/y_1+1/y_2=1\), that is, \(\mu^{(1)}_1+\mu^{(2)}_1=0\). Finally,
\(\mathcal E^+=-\mathcal E^-\) and \(\Gamma^-=-\Gamma^+\) by
Corollary~\ref{cor:threshold_polynomial_symmetry}, so that
\(\mathcal E^+\cap\Gamma^-=-(\mathcal E^-\cap\Gamma^+)\).
\end{proof}

Numerically,
\[
\boldsymbol{\mu}^{(1)}\approx(3.763,\,-27.457,\,-8.007),
\qquad
\boldsymbol{\mu}^{(2)}\approx(-3.763,\,5.266,\,-8.007);
\]
these values are given only for orientation and are not used in the
proofs.

\begin{corollary}[Threshold types under simultaneous algebraic criticality]
\label{cor:simultaneous_threshold_resonances}
Let \(\boldsymbol{\mu}\in(\Gamma^-\cap\Gamma^+)\setminus\{\mathbf0\}\).
For \(H_{\boldsymbol{\mu}}^{\mathrm{ees}}(\mathbf0)\), precisely one of
the following alternatives holds:
\begin{enumerate}
\item[\rm (i)] If \(Q_0^-Q_0^+\neq0\), both edges are threshold
resonances, and neither is a threshold eigenvalue.
\item[\rm (ii)] If \(Q_0^\sigma=0\) for one sign \(\sigma\), then
\(E_\sigma\) is a simple threshold eigenvalue and the opposite edge is
a threshold resonance.
\end{enumerate}
At each edge the solution space in \(\mathcal B^{\mathrm{ees}}\) is
one-dimensional. Threshold eigenvalues cannot occur at both edges for
the same coupling vector. Alternative \textup{(ii)} occurs exactly at the
four points \(\pm\boldsymbol{\mu}^{(1)}\), \(\pm\boldsymbol{\mu}^{(2)}\)
of Lemma~\ref{lem:mixed_threshold_points}: with \(\sigma=-\) at
\(\boldsymbol{\mu}^{(k)}\) and with \(\sigma=+\) at
\(-\boldsymbol{\mu}^{(k)}\).
\end{corollary}
\begin{proof}
By \eqref{eq:exceptional_sets_disjoint}, the equalities
\(Q_0^-=Q_0^+=0\) cannot hold on \(\Gamma^-\cap\Gamma^+\).
The two alternatives and their multiplicities now follow from
Theorem~\ref{thm:threshold_classification}. Since
\(\boldsymbol{\mu}\in\Gamma^-\cap\Gamma^+\), one has
\(Q_0^\sigma(\boldsymbol{\mu})=0\) if and only if
\(\boldsymbol{\mu}\in\mathcal E^\sigma\). Hence alternative
\textup{(ii)} occurs with \(\sigma=-\) exactly on
\(\mathcal E^-\cap\Gamma^+\) and with \(\sigma=+\) exactly on
\(\mathcal E^+\cap\Gamma^-\). These sets are determined in
Lemma~\ref{lem:mixed_threshold_points}, and their points lie in
\((\Gamma^-\cap\Gamma^+)\setminus\{\mathbf0\}\), because
\(\mathcal E^\sigma\subset\Gamma^\sigma\) and \(\mu_{3,*}\neq0\).
\end{proof}

\section*{Conclusion}
\phantomsection
\addcontentsline{toc}{section}{Conclusion}

For the even--even, coordinate-exchange-symmetric part of the
zero-total-quasi-momentum two-boson Hamiltonian, we obtained a complete
classification of threshold solutions in the bounded-coefficient
space \(\mathcal B^{\mathrm{ees}}\). Away from \(\Gamma^\sigma\) there
is no nonzero solution. At each nonzero critical coupling the solution
space is one-dimensional. It is spanned by a virtual-level state
when \(Q_0^\sigma\neq0\), and by an \(L^2\) eigenfunction of a simple
threshold eigenvalue when \(Q_0^\sigma=0\). The correspondence
with \(\ker N_\sigma\) explains how the logarithmic resolvent
singularity, the finite threshold matrix and the threshold charge
combine to determine the state.
In the larger Sobolev class of
Corollary~\ref{cor:sobolev_solutions}, the eigenfunction at an exceptional
edge is accompanied by a logarithmically growing solution, and the two
span the full two-dimensional solution space.

The lower and upper exceptional sets are explicit hyperbolas in
disjoint parallel planes. At a nonzero coupling that is critical at both
edges, there are either two resonances or a simple threshold eigenvalue
and a resonance at the opposite edge. The mixed configuration occurs at
exactly four couplings, given by the roots of an explicit quadratic
equation and central reflection. The full simultaneous critical set is
characterized by the projected resultant equation and its
compatibility condition; every admissible projected point has a
unique lift.

Along the symmetry diagonals in quasi-momentum space, each off-band
eigenvalue count is bounded below by its value at \(K=\mathbf0\). At every
nonzero point on those diagonals the count increases by at least one on
each side whose edge at \(K=\mathbf0\) is a threshold eigenvalue or a
virtual level. Scaling the couplings along rays gives a corresponding
increase at \(K=\mathbf0\) and identifies \(\Gamma^\sigma\) with the
spectrally critical set. Theorem~\ref{thm:critical_characterization}
combines these facts: away from the origin, a bounded threshold solution,
spectral criticality and a strict gain at every nonzero quasi-momentum on
the diagonals each occur exactly on \(\Gamma^\sigma\), while the Sobolev
class contains a solution at every nonzero coupling. At a nonzero coupling that is critical at both
edges, the total off-band eigenvalue count at \(K=\mathbf0\) is at most
two. The analysis of threshold states in this paper concerns
the \(\mathrm{ees}\) sector at \(K=\mathbf0\), and the comparison for this
sector concerns \(K\in\mathbb T^2_{\mathrm{diag}}\).

\section*{Acknowledgments}
We thank an anonymous referee of an earlier version of this manuscript
for the on-site example in Remark~\ref{rem:sobolev_not_sufficient}, for
the cofactor argument in Lemma~\ref{lem:exceptional_rank}, and for
questions that led to Theorem~\ref{thm:critical_characterization}.

\section*{Declarations}

\paragraph{Funding.}
This research was supported by the Ministry of Higher Education,
Science and Innovation of the Republic of Uzbekistan under Grant
No.~FL-9524115052.

\paragraph{Competing interests.}
The authors declare that they have no competing interests relevant to the
content of this article.

\paragraph{Data availability.}
No datasets were generated or analyzed during the current study.

\paragraph{Author contributions.}
Both authors contributed to the mathematical analysis, preparation, and
revision of the manuscript. Both authors read and approved the final
manuscript.

\paragraph{Use of generative AI\@.}
Generative AI tools were used to assist with language editing,
the organization and presentation of the text, and the review of
selected mathematical arguments. The authors are responsible for the
final mathematical statements, proofs, and conclusions.

\end{document}